\documentclass[a4paper,10pt]{amsart}
\usepackage{tabularx}
\usepackage{amsmath}
\usepackage{graphicx}
\usepackage{geometry}
\usepackage{physics,amsfonts,amssymb,mathrsfs,cancel}
\usepackage[scr=boondox,
            ]
           {mathalpha}
\usepackage[dvipsnames]{xcolor}
\usepackage[color=gray!30]{todonotes}
\usepackage{comment}
\usepackage{amssymb}
\usepackage[final]{hyperref}
\usepackage{simplewick}
\hypersetup{
	colorlinks=true,
	linkcolor=blue,
	citecolor=blue,
	filecolor=magenta,
	urlcolor=blue
}
\usepackage{amsmath,amsthm,amssymb,scrextend}
\usepackage{fancyhdr}
\usepackage{enumitem}
\usepackage{mathtools}
\usepackage{dsfont}
\usepackage{tikz}

\newcommand{\pp}{\partial}
\newcommand{\ogamma}{\mathring{\gamma}{}}

\newcommand{\epN}{\varepsilon_{\mathscr N}}
\newcommand{\epC}{\varepsilon_{\mathscr C}}
\newcommand{\X}{\mathbb{X}}
\newcommand{\Ray}{\mathcal{R}}
\newcommand{\D}{\mathcal{D}}
\newcommand{\C}{\mathcal{C}}
\newcommand{\Lie}{\mathcal{L}}

\usepackage[backend=biber, giveninits=true, style=alphabetic, sorting=nyt,isbn=false, maxalphanames=5,url=false,doi=false, maxbibnames=99]{biblatex}
\newcommand{\K}{\mathcal{K}}
\newcommand{\Kz}{\mathcal{K}_\ast}
\newcommand{\Ps}{\mathcal{P}}
\newcommand{\Gs}{\mathcal{G}^{\mathrm{sh}}}
\newcommand{\gs}{\mathfrak{g}^{\mathrm{sh}}}
\newcommand{\II}{\mathbb{I}}
\newcommand{\LL}{\mathbb{L}}
\newcommand{\Cm}{\mathscr{C}^-}
\newcommand{\Cp}{\mathscr{C}^+}

\newcommand{\Fk}{\mathcal{F}_k}
\newcommand{\Dc}{\mathscr{D}}
\newcommand{\Tc}{\mathscr{T}}
\newcommand{\Diff}{\mathrm{Diff}}
\newcommand{\diff}{\mathfrak{diff}}
\newcommand{\SDiff}{\mathrm{SDiff}}
\newcommand{\lb}{\bar\ell}
\newcommand{\dens}{\mathrm{Dens}}
\newcommand{\parhead}[1]{\smallskip\noindent\textbf{#1}\ }

\usepackage{thmtools}
\allowdisplaybreaks

\declaretheoremstyle[
  spaceabove=5pt, spacebelow=5pt,
  headfont=\bfseries,
  notefont=\normalfont, notebraces={(}{)},
  bodyfont=\normalfont,
  postheadspace=1em,
  qed=$\Diamond$
]{pluto}
    \declaretheorem[style=pluto,name=Definition,    numberwithin=section]{definition}

    \declaretheorem[style=pluto,name=Proposition/Definition,    sibling=definition]{propdef}

    \declaretheorem[style=pluto,name=Assumption,
    ]{assumption}

\declaretheoremstyle[
  spaceabove=5pt, spacebelow=5pt,
  headfont=\itshape,
  notefont=\normalfont, notebraces={(}{)},
  bodyfont=\normalfont,
  postheadspace=1em,
  qed=$\Diamond$
]{pluto2}
    \declaretheorem[style=pluto,name=Remark,    sibling=definition]{remark}

\newtheorem*{example*}{Example}

\declaretheoremstyle[
  spaceabove=5pt, spacebelow=5pt,
  headfont=\bfseries,
  notefont=\normalfont, notebraces={(}{)},
  bodyfont=\itshape,
  postheadspace=1em,
]{pluto3}
    \declaretheorem[style=pluto3,name=Theorem,    sibling=definition]{theorem}
    \declaretheorem[style=pluto3,name=Lemma,    sibling=definition]{lemma}
    \declaretheorem[style=pluto3,name=Corollary,    sibling=definition]{corollary}
    \declaretheorem[style=pluto3,name=Proposition,    sibling=definition]{proposition}
    \declaretheorem[style=pluto3,name=Theorem,  numbered=no]{theorem*}
    \declaretheorem[style=pluto3,name=Main Theorem]{maintheorem}

\usetikzlibrary{patterns}

\title[Null GR Phase Space]{Reduction and superselection of General Relativity on a null surface with boundary}

\author{Oleksandra Hrytseniak}
\address{Department of Physics and Astronomy, University of Waterloo,
200 University Avenue West, Waterloo, Ontario, Canada N2L 3G1}
\address{Perimeter Institute for Theoretical Physics, 31 Caroline St. N., Waterloo, ON N2L 2Y5, Canada}
\email{ohrytseniak@perimeterinstitute.ca}

\author{Luca Mrini}
\address{Department of Mathematics, University of Vienna, Oskar-Morgenstern-Platz 1, 1090 Vienna, Austria}
\email{luca.mrini@univie.ac.at}

\author{Aldo Riello}
\address{Perimeter Institute for Theoretical Physics, 31 Caroline St. N., Waterloo, ON N2L 2Y5, Canada}
\address{Department of Applied Mathematics, University of Waterloo, Waterloo, Ontario, Canada}
\email{ariello@perimeterinstitute.ca}

\author{Michele Schiavina}
\address{Department of Mathematics, University of Pavia, Via Ferrata 5, 27100 Pavia, Italy}
\address{INFN Sezione di Pavia, via Bassi 6, 27100 Pavia, Italy}
\email{michele.schiavina@unipv.it}

\begin{document}

\begin{abstract}
We compute the fully reduced phase space of General Relativity on null hypersurfaces with boundary using the Kijowski--Tulczyjew (KT) procedure and Hamiltonian reduction by stages. {We find that, for the main choices of corner terms for the codimension $1$ presymplectic form considered in the literature (Dirichlet, Iyer--Wald and ADM-compatible) the resulting KT symplectic spaces of kinematical codimension $1$ configurations are equivariantly symplectomorphic up to an identification of the respective flux groups.} The resulting symplectic space admits a Hamiltonian action, setting up Hamiltonian reduction by stages of the Raychaudhuri and the Damour constraints, including reduction by the action of residual corner Carrollian boosts.  {The first-stage reduced space is weakly symplectic. Under regularity assumptions, the fully reduced phase space is given the structure of a partial Poisson manifold, whose admissible leaves are weakly symplectic and are labelled, at each of the two corners, by coadjoint orbits of the flux group $\mathrm{Diff}(S^2)\ltimes C^\infty(S^2)$ of corner diffeomorphisms and Carrollian boosts.}  Finally, we provide a description of reduction in terms of Hamiltonian Lie algebroids.
\end{abstract}

\maketitle

\section*{Acknowledgements}
This is a preliminary version  we are quickly rendering available due to the growing pressure of AI-assisted contributions in the field. A fully revised version 2 will be available soon.

The results contained in this manuscript are all human made, with the exception of the formalisation of Sections \ref{sec:memory} and \ref{sec:groupoids}, Lemmata \ref{lem:ray-bvp} and \ref{lem:slice}, and Proposition~\ref{prop:nondeg}, which are AI-assisted results. Proposition \ref{prop:torsor} was structured using AI, and it is based on an earlier version of the results found by us. The results in Section \ref{sec:proof-ambiguities} have been proven by us, and summarised by AI.

O.H. is supported by a NSERC Discovery grant awarded to Maïté Dupuis.

L.M. acknowledges that this research was funded in whole or in part by the Austrian Science Fund (FWF) [10.55776/EFP6]. For open access purposes, the author has applied a CC BY public copyright license to any author-accepted manuscript version arising from this submission.

A.R. acknowledge the support of the Natural Sciences and Engineering
Research Council of Canada (NSERC) through the Discovery Grant 110$\_$2025$\_$2026$\_$Q1$\_$2141.

M.S. would like to thank INDAM, Instituto Nazionale di Alta Matematica, and its Mathematical Physics research group GNFM.

L.M. and M.S. thank PI for hospitality at different stages of this project. Research at Perimeter Institute is supported in part by the Government of Canada through the Department of Innovation, Science and Economic Development and by the Province of Ontario through the Ministry of Colleges, Universities, Research Excellence and Security.

\setcounter{tocdepth}{2}
\tableofcontents

\section{Introduction}\label{sec:intro}

Null hypersurfaces play a distinguished role in General Relativity (GR).
In recent years, the canonical structure of GR on null hypersurfaces has been reconsidered from several viewpoints: the Carrollian geometry of null hypersurfaces \cite{BekaertMorand2015,Ciambelli2019PRD}, the null Brown--York stress tensor and its conservation laws \cite{chandrasekaran_brown-york_2022,HopfmullerFreidel2018}, the canonical structure of the Raychaudhuri constraint and its ``dressing time'' \cite{ciambelli2023nullraychaudhuricanonicalstructure}, and the role of corner terms in the symplectic potential \cite{freidel_edge_2020,oliveri_boundary_2020,speziale_ggi_2026}. The role of null hypersurfaces in the problem of quantisation of the theory in finite regions has also gained significant attention recently (see e.g. \cite{ciambelli2026quantizationgravitynullhypersurfaces} and references therein).

In this paper we compute the \emph{fully reduced} phase space of vacuum GR (in the Einstein--Hilbert formulation) on a null hypersurface $\mathscr N\simeq[0,1]\times S^2$ bounded by two spacelike cuts $\mathscr C^\pm$, following systematically the programme developed by two of the authors for gauge theories with corners \cite{Riello_SciPost, Riello_Schiavina_general,Riello_Schiavina_null}. The reduction proceeds in three steps:
\begin{enumerate}[label=(\roman*)]
    \item \emph{Presymplectic reduction.} The Kijowski--Tulczyjew (KT) construction \cite{KijowskiTulczyjew1979} assigns to $\mathscr N$ a space $\K$ of kinematical codimension-$1$ data together with a closed $2$-form $\Omega$ derived from the variational bicomplex. On $\mathscr N$ the form $\Omega$ is degenerate, and its presymplectic reduction is the KT symplectic space.
    \item \emph{Constraint reduction.} The Einstein equations pulled back to $\mathscr N$ yield the Raychaudhuri and Damour constraints. They generate the identity component of the group of diffeomorphisms of $\mathscr N$ that are trivial at $\partial\mathscr N$, and symplectic reduction with respect to this action is expected to yield a symplectic space carrying a residual Hamiltonian action of a \emph{flux group} supported at the corner.
    \item \emph{Flux superselection.} The momentum map of the residual corner symmetries is the \emph{flux map}, {and, where the residual action is free and the second stage is regular (cf.\ Assumption~\ref{hyp:regular}), the fully reduced phase space carries a Poisson algebra of observables whose Hamiltonian vector fields are tangent to the \emph{superselection sectors}. These are weakly symplectic, and are labelled by coadjoint orbits of the flux group in the image of the flux map.}
\end{enumerate}
This is Hamiltonian reduction by stages \cite{MarsdenEtAl2007} applied to a normal subgroup of gauge transformations that exists due to the presence of corners, following \cite{Riello_Schiavina_general}. It is interesting to note that, while the approach of \cite{Riello_Schiavina_general} is obstructed for General Relativity on spacelike hypersurfaces, due to the KT phase space (which coincides with the ADM phase space on spacelike surfaces) not being a Hamiltonian space,\footnote{There is no group action acting on the ADM symplectic phase space such that the Hamiltonian constraint is the zero level set of a momentum map \cite{BSW}.} this obstruction is not present on null surfaces, leading to the results we present here.

\subsubsection*{Summary of results}
The kinematical data on $\mathscr N$ consist of a ruled Carrollian structure $(h_{ab},\ell^a,k_a)$ --- a degenerate metric, a null generator and an Ehresmann connection --- together with two pieces of extrinsic data, the inaffinity scalar $\kappa$ and the H\'aj\'i\v{c}ek $1$-form $\pi_a$. We prove (Theorem~\ref{thm:kernel}) that the kernel of the presymplectic form is generated by the action of the semidirect product of \emph{Carrollian boosts}\footnote{Note that these are sometimes called \emph{rescalings}, e.g. in \cite{CiambelliFreidelLeigh2026}.} $(\ell,k)\mapsto(e^\alpha\ell,e^{-\alpha}k)$ that are trivial at $\partial\mathscr N$, and \emph{Carrollian shifts} $k\mapsto k+\xi$.

We show that gauge-fixing the boost action by the ``\emph{dressing-time}'' condition $\kappa+\tfrac12\theta=0$ (see \cite{ciambelli2023nullraychaudhuricanonicalstructure}), as well as the shift action by the conditions  $k=\dd\mathcal U$ and $\mathcal U|_{\mathscr C^\mp}=0,1$, is equivalent to performing presymplectic reduction, and we find that the resulting KT symplectic space is
\[
\Ps = \Kz\times C^\infty(\partial\mathscr N),\qquad \Omega_\Ps = \Omega|_{\Kz} - \oint_{\partial\mathscr N}\delta\epC\wedge\delta a,
\]
where $\Kz=\{\mu=0,\ k=d\mathcal{U},\ \mathcal U|_{\mathscr C^\mp}=0,1\}$ is the gauge-fixed field space, $\epC$ is the area form of the cuts, and the \emph{edge mode} $a\in C^\infty(\partial\mathscr N)$ records the residual Carrollian boosts at the corners (Theorem~\ref{thm:KTspace}). These are not in the kernel of the presymplectic form, but rather act on $\Ps$ by translations of $a$, and are generated by the area $\epC$. Note that the edge mode arises as a phase space degree of freedom as a byproduct of reduction.

As mentioned, the KT presymplectic form is a priori ambiguous: the presymplectic potential of the form $\Omega$ coming from the variational problem is only defined up to corner terms. We consider the main choices of primitive studied in the literature: the ``Dirichlet'' potential, also studied by Chandrasekaran, Flanagan, Shehzad and Speranza in \cite{chandrasekaran_brown-york_2022}, the Iyer--Wald potential \cite{IyerWald1994}, obtained following the Anderson homotopy prescription\footnote{This was also detailed in \cite{freidel_edge_2020}.} (\cite{Anderson1989,SchiavinaSchnitzer}), and the ``ADM-compatible'' potential, defined by the requirement that the null potential glues to the ADM potentials on two spacelike caps without leftover corner terms (c.f.\ Proposition~\ref{prop:capped}). These three choices differ by corner terms summarised by
\[
\Delta_c\Omega \doteq -c\oint\delta\epC\wedge\delta\lambda, \qquad c=0,\ \frac12,\ 1
\]
where $\lambda\equiv \lambda_\nu\doteq \log\nu(\ell)$ is the rapidity of the null generator relative to a conormal of the corner (Lemma~\ref{lem:EHcorner-lambda}). {For the ADM-compatible choice, $\lambda$ is instead the rapidity of the caps' normal, an independent corner variable (Section~\ref{sec:ADMchoice}).} In this context, we prove:

\begin{maintheorem}[Corner ambiguities (see Theorem~\ref{thm:ambiguities})]\label{thm:A} 
Consider the Dirichlet choice of corner terms on $\K$; the Iyer--Wald choice on $\K$, with fixed ambient rigging; and the ADM-compatible choice on the extended space $\K\times C^\infty(\partial\mathscr N)$, in which the rapidity $\lambda$ of the caps' normal at the corners is an independent variable. The respective KT symplectic spaces of null GR on $\mathscr N$ are all symplectomorphic to $(\Ps,\Omega_\Ps)$, and the symplectomorphisms are equivariant with respect to the respective flux groups.
\end{maintheorem}

For the Dirichlet and ADM-compatible choices, the symplectomorphism intertwines the actions of corner diffeomorphisms and corner boosts.\footnote{Up to renaming $c\mapsto -c$.} For the Iyer--Wald choice, it intertwines them up to an automorphism that rescales the corner boosts by $2$ and twists the diffeomorphisms by a conormal cocycle; this changes the subgroup generated by the constraints, but identifies the flux groups. Freezing the normal of the caps instead gives a different KT space, without edge mode (Theorem~\ref{thm:ambiguities}(iii)). The result is therefore not a statement about arbitrary corner terms on a fixed field space.

\begin{remark}[Edge-modes interpretation]
What changes from one choice to the other is only the \emph{interpretation} of the edge mode, which in our language is a corner-supported field emerging from a choice of chart for the reduced space, and of the corner Carrollian boosts. Crucially, edge modes are not added by hand, but are rather a byproduct of reduction (see also \cite{Riello_Schiavina_general,Riello_Schiavina_null}). With the Dirichlet choice, corner Carrollian boosts of $\ell$ are residual ``gauge'' transformations (often people say that they turn ``physical'') and generated by the area (the residual momentum map, a.k.a.\ charge). With the ADM choice, boosts  of $\ell$ are eliminated at the presymplectic stage also at the corners (in common lingo, they are ``pure gauge''), and the residual abelian corner symmetry acts instead by relative boosts  between the null generator and the unit normal of the spacelike caps (it is still generated by the area). The edge-mode/reduced variable naturally emerging in the ADM choice is precisely the rapidity of the cap's normal, relative to the gauge-fixed generator. If this normal is frozen instead of being regarded as a corner degree of freedom, the edge mode disappears altogether (Remark~\ref{rmk:frozen-normal}). Note that, among the various choices, the ADM-compatible one automatically solves the problem of \emph{gluing} the null hypersurface to spacelike ``base'' and ``cap'' hypersurfaces closing a truncated light cone (Proposition~\ref{prop:capped}). Main Theorem~\ref{thm:A}, however, allows us to perform all computations in the technically simplest presentation, and to translate the results.
\end{remark}

In $\K$ one can formulate the Raychaudhuri and Damour constraints, $\Ray=\D_a=0$, coming from the vanishing of the vertical and horizontal components of the divergence $C_a=D_b\Tc_a{}^b$ of the null Brown--York tensor with respect to the Ehresmann connection $k$. While $\Ray$ and $\D_a$ are not separately invariant along the kernel of $\Omega$, the densitised constraint $\epN C_a$ is (Proposition~\ref{prop:constraints-kernel}), so that the constraint surface and the smeared constraints descend to the symplectic reduction $\Ps$, defining a first-class constraint set (a coisotropic submanifold of $\Ps$). This should be compared with the description of the reduced phase space of Palatini--Cartan theory on null hypersurfaces \cite{CanepaCattaneoTecchiolli}, where second class constraints are found.

Diffeomorphisms of $\mathscr N$ tangent to its boundary---denoted $\Diff_\parallel(\mathscr N)$---act in a Hamiltonian, equivariant fashion, and together with the corner Carrollian boosts they define a Hamiltonian action of $(X,c)\in\Diff_\parallel(\mathscr N)\ltimes C^\infty(\partial\mathscr N)$ on $\Ps$ with on-shell momentum map (see Theorem~\ref{thm:fluxmap} for the precise statement)
\[
J_{(X,c)} \approx -\oint_{\partial\mathscr N}\epC\Big((\pi_a-\pp_a a)X^a + c\Big).
\]
{Here and throughout, $\oint_{\partial\mathscr N}\doteq\int_{\Cp}-\int_{\Cm}$ (Stokes orientation).} The flux of corner diffeomorphisms (i.e. the $\Diff_\parallel(\mathscr N)$-component of the momentum map $J$) is the \emph{dressed} H\'aj\'i\v{c}ek form $\pi - da$, and the presence of the edge mode is crucial for the equivariance of the flux map.

The first-stage reduced phase space is a finite-distance analogue of the (extended) Ashtekar--Streubel phase space \cite{AshtekarStreubel1981}, whose bulk symplectic structure
\[
\Omega_{AS}=\tfrac12\int_{\mathscr N}\delta(\epN\sigma^{ab})\wedge\delta h_{ab}
\]
is non-linear and non-local due to the Raychaudhuri constraint, coupled to an edge-mode sector of cotangent type (Theorem~\ref{thm:firststage}). The superselection sectors are labelled by coadjoint orbits of $\Diff(S^2)\ltimes C^\infty(S^2)$ at each corner (Section~\ref{sec:secondstage}). By Moser's theorem these are labelled by the total area of the corner together with a coadjoint orbit of the group of area-preserving diffeomorphisms. {For a simple Morse vorticity $\dd\pi/\epC$ of the H\'aj\'i\v{c}ek form, the latter are classified by its measured Reeb graph,} as in ideal hydrodynamics \cite{ArnoldKhesin,izosimov2016coadjointorbitssymplecticdiffeomorphisms,izosimov2017classification}; for the ``hydrodynamical group'' $\Diff(S^2)\ltimes C^\infty(S^2)$ itself, the resulting classification of its positive-area coadjoint orbits is due to \cite[Secs.~3--4]{DonnellyFreidelMoosavianSperanza}. We discuss the relation of these labels to the constraints: the Damour constraint propagates the H\'aj\'i\v{c}ek form along $\mathscr N$ and {gives rise to a balance law for the angular momentum aspect $\epC\pi$ at the two corners, a finite-distance analogue of angular momentum memory (the corner fluxes, dressed by the boost edge modes, differ from it by an edge-mode term), whereas} {the Raychaudhuri constraint is a second-order equation for the area element: at fixed admissible conformal data, and with the corner expansions unrestricted, the two positive corner area densities can be prescribed independently, while prescribing a corner expansion adds a condition relating them.}

\begin{maintheorem}[Superselection structure]\label{thm:B}
Let $\mathscr N$ satisfy Assumption~\ref{ass:topology}, and assume that the two-point boundary value problem for the Raychaudhuri equation 
\eqref{eq:ray-transport} is uniquely solvable with positive solutions.\footnote{This requires that there be no conjugate points and no caustics.} Let
\[
\mathcal G_\partial=\bigtimes_{\pm}\Diff(\mathscr C^\pm)\ltimes C^\infty(\mathscr C^\pm)
\]
be the group of corner diffeomorphisms and corner Carrollian boosts. Then:
\begin{enumerate}[label=(\roman*)]
\item Reducing the KT space $(\Ps,\Omega_\Ps)$ by the Raychaudhuri and Damour constraints:
{One finds a closed $2$-form $\underline\Omega$ of Equation~\eqref{eq:Omega1}, which is weakly non-degenerate (Proposition~\ref{prop:nondeg}), so that $\underline\C$ is a weakly symplectic manifold.} The group $\mathcal G_\partial$ acts on $\underline{\C}$ in a Hamiltonian way, with equivariant (flux) momentum map
\[
\langle\underline{h},(X,c)\rangle=-\oint_{\partial\mathscr N}\Big(\epC\,(\pi_a-\pp_a a)X^a+\epC\, c\Big).
\]
At each corner, its components are given by the dressed H\'aj\'i\v{c}ek form and the area form:
\[
(P,E)=\big(\epC(\pi-\dd a),\epC\big)\in \big(\Omega^1(\mathscr C)\otimes\dens(\mathscr C)\big)\times\dens(\mathscr C) 
\]
{so that $\underline h$ takes values in the regular (smooth) part of the dual,
\[
\mathfrak g_{\partial,\mathrm{reg}}^*\doteq\bigoplus_\pm\big(\Omega^1(\mathscr C^\pm)\otimes\dens(\mathscr C^\pm)\big)\times\dens(\mathscr C^\pm)\subset\mathfrak g_\partial^*=\bigoplus_\pm\big(\diff(\mathscr C^\pm)\ltimes C^\infty(\mathscr C^\pm)\big)^*.
\]}
\item {Let $\mathcal U\subset\underline\C$ be an open $\mathcal G_\partial$-invariant subset satisfying the regularity Assumption~\ref{hyp:regular}. Then the $\mathcal G_\partial$-invariant admissible functions define a Poisson algebra on $\mathcal U/\mathcal G_\partial$ (Proposition~\ref{prop:secondstage}). Its Hamiltonian vector fields are tangent to the flux superselection sectors, which are weakly symplectic and are given by the reduced spaces}
\[
\underline{\mathcal{S}}_{\mathcal{O}^\pm}\doteq \underline{h}^{-1}(\mathcal O^+\times\mathcal O^-)/\mathcal G_\partial,
\]
labelled by pairs of coadjoint orbits $\mathcal O^\pm$ of $\Diff(\mathscr C^\pm)\ltimes C^\infty(\mathscr C^\pm)$ that meet the image of $\underline{h}$. Each sector carries the two local radiative degrees of freedom of the conformal class of $h$. {Configurations with symmetries, such as $u$-independent rotationally symmetric data, have non-trivial stabilisers in $\mathcal G_\partial$.\footnote{There one expects, as in finite dimensions, a stratified reduced space, but this requires slice theorems that we do not establish \cite{SjamaarLerman1991,DiezRudolph2024}.}}
\item A coadjoint orbit through $(P,E)$ with $E>0$ is labelled by the total area $\mathrm{Ar}(\mathscr C)=\int_{\mathscr C}\epC$ together with the coadjoint orbit, under area-preserving diffeomorphisms $\SDiff(\mathscr C,\epC)$, of the vorticity
\[
F_\pi=\frac{\dd\pi}{\epC},\qquad \int_{\mathscr C}F_\pi\,\epC=0 .
\]
For a simple Morse vorticity, the orbit is determined by the measured Reeb graph $\Gamma(F_\pi)$, which also encodes $\mathrm{Ar}(\mathscr C)$. {This is the classification of \cite[Secs.~3--4]{DonnellyFreidelMoosavianSperanza}, based on \cite{izosimov2016coadjointorbitssymplecticdiffeomorphisms,izosimov2017classification}.}
\item The Damour equation 
\eqref{eq:damour-transport} {gives a balance law for representatives of the fluxes (cf.\ Section~\ref{sec:memory}):} for every horizontal $X$ with $\Lie_\ell X=0$,
\[
\int_{\Cp}\epC\,\pi_aX^a-\int_{\Cm}\epC\,\pi_aX^a=-\int_{\mathscr N}\epN\,X^a(D_b-\pi_b)\sigma_a{}^b .
\]
\end{enumerate}
{The momentum map of the diagonal ($u$-independent) corner diffeomorphism generated by $X$ is 
\[
\langle\underline h,X\rangle=\int_{\mathscr N}\epN\,X^a(D_b-\pi_b)\sigma_a{}^b+\oint_{\partial\mathscr N}\epC\,X[a]. 
\]
The edge-mode term vanishes on the slice $a^\pm=0$ of Proposition~\ref{prop:sector}.}
The same holds verbatim for the ADM-compatible choice of corner terms, with $a$ replaced by the rapidity $\hat\lambda$ of the caps' normal relative to the dressed generator  (Proposition~\ref{prop:ADMkernel}).

\end{maintheorem}

\begin{remark}[Area is superselected without memory]
    Note that, differently from the Damour equation, the Raychaudhuri equation is second order in the area density. {Hence, at fixed admissible conformal data, and with the corner expansions unrestricted, the two positive corner area densities $E^\pm=\epC|_{\mathscr C^\pm}$ can be prescribed independently (Lemma~\ref{lem:ray-bvp}). Prescribing a corner expansion adds a condition relating them. The densities $E^\pm$ are representatives: the invariant labels after corner diffeomorphisms are the total areas $\mathrm{Ar}(\mathscr C^\pm)$, together with the orbit data of Main Theorem~\ref{thm:B}(iii).} See the in-depth discussion in Section \ref{sec:memory}.
\end{remark}

The boost--shift parameters must be horizontal with respect to the null direction $\ker h^\flat$, which is itself a dynamical field. Hence boosts  and shifts do not form a single group acting on $\K$, but a bundle of groups $\Gs\to\mathsf{Null}(\mathscr N)$ over the space of null metrics, and the natural home for field-dependent gauge parameters is a Lie groupoid over $\K$. One can extend this idea to include diffeomorphisms in the form of a Lie groupoid over $\K$. The following summarizes the results in Section \ref{sec:groupoids}.

\begin{maintheorem}[Gauge groupoids and algebroids]\label{thm:C}
{Let $\mathscr N$ satisfy Assumption~\ref{ass:topology}.
\begin{enumerate}[label=(\roman*)]
\item Boosts, shifts and diffeomorphisms of $\mathscr N$ tangent to $\partial\mathscr N$ form a Lie groupoid\footnote{This is also the action groupoid of $\Gs\rtimes\Diff_\parallel(\mathscr N)\rightrightarrows\mathsf{Null}(\mathscr N)$.}
\[
\mathbb G\rightrightarrows\K,
\]
Its boost--shift part $\Gs\ltimes\K$ has trivial isotropy and is the submersion groupoid $\K\times_{\Kz}\K$ of the dressing map $\check V:\K\to\Kz$. Its corner-trivial part $\Gs_0\ltimes\K$, made of the boosts  that vanish at $\partial\mathscr N$, is the submersion groupoid $\K\times_\Ps\K$ of the presymplectic reduction map $\pi_\Ps\colon \K\to \mathcal{P}$.
\item The Lie algebroid\footnote{The notation $\mathrm{pr}^*\gs_\bullet$ denotes the pullback bundle along $\mathrm{pr}\colon \K\to\mathsf{Null}(\mathscr{N})$ of the vector bundle $\gs_\bullet\to \mathsf{Null}(\mathscr{N})$.} $\mathcal A_{\mathrm{tot}}=\mathrm{pr}^*\gs_\bullet\oplus\big(\K\times\diff_\parallel(\mathscr N)\big)$ of $\mathbb G$, whose sections are field-dependent gauge parameters $(\alpha,\xi,X)$, is a Hamiltonian Lie algebroid over $(\K,\Omega)$ in the sense of \cite{BlohmannWeinstein} (Definition~\ref{def:hamalgebroid}), for a natural connection and with momentum section
\[
\langle\mu,(\alpha,\xi,X)\rangle=\C[X]-\oint_{\partial\mathscr N}\iota_{X\cdot\Tc}\,\epN-\oint_{\partial\mathscr N}\epC\,\alpha.
\]
\item The subalgebroid of $\mathcal A_{\mathrm{tot}}$ given by corner-trivial infinitesimal Carrollian boosts and shifts generates exactly $\ker\Omega$ and annihilates $\mu$. There is a morphism of groupoids from $\mathbb G$ onto the group\footnote{As a groupoid over a point.}
\[
\mathcal G=\Diff_\parallel(\mathscr N)\ltimes C^\infty(\partial\mathscr N),
\]
with kernel $\Gs_0\ltimes\K$. The action of $\mathbb G$ descends along $\pi_\Ps$ to a Hamiltonian action of $\mathcal G$ on $(\Ps,\Omega_\Ps)$, whose equivariant momentum map is the flux map $J_\Ps$ of Theorem~\ref{thm:fluxmap}, and $\mu$ descends to $J_\Ps$.
\end{enumerate}}
\end{maintheorem}

\begin{remark}
    {The passage from a groupoid on $\K$ to a group action on the presymplectic reduction $\mathcal{P}$ should be understood as follows. The groupoid is needed because the space of shift parameters, $\Omega^1_h(\mathscr N)$, depends on the null direction, which is dynamical. The anchors of the corner-trivial sections span $\ker\dd\pi_\Ps$, so their field dependence is invisible after reduction. This does not mean that every field-dependent section descends to $\Ps$: the anchor of $(\alpha,\xi,X)$ projects at $\varphi$ to the generator of $\big(X(\varphi),\alpha(\varphi)|_{\partial\mathscr N}\big)$ at $\pi_\Ps(\varphi)$ (Theorem~\ref{thm:cornertrivial}), which in general depends on the representative $\varphi$. A sufficient condition for descent is that $(X,\alpha|_{\partial\mathscr N})$ be basic, i.e.\ constant along the fibres of $\pi_\Ps$; field-independent parameters give the action of $\mathcal G$.} 
\end{remark}

\subsubsection*{Comparison to the literature}

Several ingredients of this programme have been studied before. Free initial
data for vacuum general relativity on two null hypersurfaces intersecting on a
spacelike $2$-surface go back to Sachs \cite{Sachs1962}, and Rendall showed that
the corresponding characteristic initial value problem is well posed
\cite{Rendall1990}. Canonical formulations on null hypersurfaces in terms of
constrained data were developed in
\cite{Torre1986,GoldbergRobinsonSoteriou1992,GoldbergSoteriou1995,Epp1995,dInvernoLambertVickers2006},
and the brackets of part of the free data were obtained in
\cite{GambiniRestuccia1978,GoldbergSoteriou1995}. The complete symplectic form
and Poisson brackets of the free data on such a double null sheet were first
obtained by Reisenberger
\cite{Reisenberger2007,Reisenberger2008,Reisenberger2013,Reisenberger2018}. In
doing so he identified the correct phase space, including degrees of freedom
supported on the corner where the two null branches meet, and he pointed out that
one pair of them is contained only implicitly in Sachs' formulation
\cite{Reisenberger2007}. Among his corner data, the area density is canonically
conjugate to a boost variable measuring the relative normalisation of the two
null normals \cite{Reisenberger2008,Reisenberger2018} (cf.\ the corner terms of
the gravitational action at non-smooth boundaries \cite{Hayward1993}, extended to
joints involving null segments in \cite{LMPS2016}, and the
conjugacy between horizon area and opening angle found by Carlip and Teitelboim
\cite{CarlipTeitelboim1995}). He also showed that diffeomorphisms that do not
vanish at the boundary of the initial-data surface are not gauge. He kept the
corresponding data, namely the positions of the endpoints of the generators on
the far boundary of each branch, in the phase space together with their
conjugates, and anticipated that they carry quasi-local charges such as linear
and angular momentum \cite{Reisenberger2018}. In our setting, a single null
segment with two corners, the analogous corner data are the boost edge modes
$a^\pm$, conjugate to the corner areas (Theorems~\ref{thm:KTspace} and~\ref{thm:firststage}), and the
$\Diff(\mathscr C^+)$ edge mode, conjugate to the flux of corner diffeomorphisms
(Theorem~\ref{thm:firststage}). The approach also differs: Reisenberger works
directly with free, i.e.\ unconstrained, data, whereas we derive the reduced
phase space from the kinematical one by Hamiltonian reduction by stages, which
makes the corner symmetries and the superselection structure manifest.

On a single null segment, the kinematical (presymplectic) phase space, with its
spin-$0$, spin-$1$ and spin-$2$ sectors, was analysed by Hopfm\"uller and Freidel
\cite{HopfmullerFreidel2017}, and null surfaces with corners were studied by
Wieland \cite{Wieland2017,Wieland2021,Wieland2024}. Ciambelli, Freidel and Leigh
studied the canonical structure of the Raychaudhuri constraint and introduced the
dressing time \cite{ciambelli2023nullraychaudhuricanonicalstructure}, which we use
to fix the boost frame of the null generator. More recently they constructed the
bulk kinematical Poisson structure on a caustic-free null segment before imposing
the Raychaudhuri and Damour constraints, and showed that shifts of the Ehresmann
connection\footnote{{Note: there is a terminology mismatch between us and \cite{CiambelliFreidelLeigh2026}, since what we call boost is there called a rescaling, and what we call shift is there called a boost.}} are pure gauge
\cite{CiambelliFreidelLeigh2026}. We recover the latter statement as part of
Theorem~\ref{thm:kernel}. However, none of these works carry out the reduction
by the constraints in the presence of corners as generally and systematically as
we do here, nor do they perform the second-stage reduction by the flux group.

Symmetries and charges of null boundaries and causal diamonds were studied in
\cite{ChandrasekaranFlanaganPrabhu2018,ChandrasekaranPrabhu2019,chandrasekaran_brown-york_2022}, while
the presymplectic potential of \cite{chandrasekaran_brown-york_2022} is the
Dirichlet choice that we adopt outside Section~\ref{sec:proof-ambiguities}. The
symmetry algebras of
\cite{ChandrasekaranFlanaganPrabhu2018,ChandrasekaranPrabhu2019} also contain, as
supertranslations, vertical diffeomorphisms that move the corners; these are not
part of our gauge group. The boundary phase space of a generic null boundary,
together with null-surface expansion and spin memories, was constructed in
\cite{Adami2021}. General gravitational charges on null hypersurfaces, for a
one-parameter family of covariant symplectic potentials, were studied in
\cite{OdakRignonBretSpeziale2023}. At the same time, the phase space of two
intersecting null surfaces was constructed within the covariant phase space
formalism in \cite{ChandrasekaranFlanagan2024}, where the relative boost angle
between the two surfaces again appears as an edge mode conjugate to the area. On
a single segment there is no second null normal. In the ADM-compatible
presentation of Section~\ref{sec:proof-ambiguities}, its role is played by the
unit normal of the spacelike caps, and the edge mode is the rapidity of that
normal relative to the dressed generator. Both
\cite{OdakRignonBretSpeziale2023} and \cite{ChandrasekaranFlanagan2024} stress
that the charges depend on a choice of polarisation, closely related to the
choice of corner terms in the presymplectic potential. Main
Theorem~\ref{thm:A} shows that, for the main choices considered in the
literature, the resulting KT spaces are nevertheless equivariantly
symplectomorphic.

The flux group that we find at each corner,
$\Diff(S^2)\ltimes C^\infty(S^2)$, is the ``hydrodynamical group'' whose
coadjoint orbits were studied in \cite{DonnellyFreidelMoosavianSperanza}, building
on earlier work on coadjoint orbits of diffeomorphism groups in ideal
hydrodynamics \cite{ArnoldKhesin,izosimov2016coadjointorbitssymplecticdiffeomorphisms}.
A semidirect product of $\Diff(S^2)$ with an abelian group of functions on the
sphere also appears as the generalised BMS group at null infinity
\cite{CampigliaLaddha2014}. There, however, the abelian factor consists of
supertranslations, which move the cuts, whereas here it consists of corner
Carrollian\footnote{Or, relative boosts with respect to a timelike normal in the ADM-compatible choice} boosts, which do not.

Finally, we mention that a study of the reduced phase space for Palatini--Cartan theory on null hypersurfaces in a similar spirit has been studied in \cite{CanepaCattaneoTecchiolli}, and an extension to corner data has been presented in \cite{CanepaCattaneo} (see also \cite{cattaneo2026reduceddiracstructuregeneral}).

The main contributions of this paper are the following:
\begin{enumerate}
    \item We compute the kernel of the presymplectic form coming from the
    variation of the Einstein--Hilbert action,\footnote{To resolve the ambiguity related to a choice of primitive, we study the ``Dirichlet choice'', but see point (4) below for a disambiguation of the choice of corner terms.} integrated on a null segment with two corners, and the resulting KT space $\Ps$, with boost edge modes at both corners canonically conjugate to the corner areas (Theorems~\ref{thm:kernel} and~\ref{thm:KTspace}); moreover, we show that said kernel characterises the space of ruled Carrollian structures, which form a torsor over the group of Carrollian boosts and shifts (at a given $h\in\mathsf{Null}(\mathscr{N})$, Proposition \ref{prop:torsor});
    \item We show that the diffeomorphisms of $\mathscr N$ tangent to the corners, together with the corner Carrollian boosts left over by presymplectic reduction, act on the KT space in a Hamiltonian way (with a caveat related to point (5) below), with an equivariant momentum map that splits into the smeared Raychaudhuri and Damour constraints and a corner flux (Theorem~\ref{thm:fluxmap}). The flux consists of the corner area, which generates the corner boosts, and of the H\'aj\'i\v{c}ek form dressed by the boost edge mode, which generates the corner diffeomorphisms. While these corner charges are known \cite{HopfmullerFreidel2018,chandrasekaran_brown-york_2022,DonnellyFreidelMoosavianSperanza}, the dressing is what makes the flux map equivariant and identifies it with the coadjoint action of the hydrodynamical group studied in \cite{DonnellyFreidelMoosavianSperanza};
    \item We perform reduction by stages, first by the constraint group and then
    by the flux group \cite{Riello_Schiavina_general}, presenting explicit reduced forms. The first-stage reduced
    space is a finite-distance analogue of the (extended) Ashtekar--Streubel
    phase space \cite{AshtekarStreubel1981}, coupled to boost and
    $\Diff(\mathscr{C}^+)$ edge modes, and we prove that its symplectic form is weakly
    non-degenerate.\footnote{Symplectic reduction on Fr\'echet manifolds is in
    general obstructed by closedness requirements \cite{DiezRudolph2024}.} {Under explicitly stated regularity assumptions for the second stage (Assumption~\ref{hyp:regular}), the superselection sectors (Main Theorem \ref{thm:B}) are weakly symplectic, and are labelled by pairs of coadjoint orbits of the hydrodynamical group that jointly meet the image of the flux map (Theorem~\ref{thm:firststage}, Propositions~\ref{prop:nondeg}, \ref{prop:secondstage} and~\ref{prop:sector});}
    \item We compare the Dirichlet \cite{chandrasekaran_brown-york_2022},
    Iyer--Wald \cite{IyerWald1994} and ADM-compatible corner prescriptions,
    which arise from the $d$-exact ambiguity of the presymplectic potential, and {show that, with the qualifications of Main Theorem~\ref{thm:A}, they lead to equivariantly symplectomorphic Hamiltonian spaces (Section \ref{sec:proof-ambiguities});}
    \item We formulate the entire reduction procedure in terms of Lie groupoids and Hamiltonian Lie algebroids \cite{BlohmannWeinstein} (Main Theorem~\ref{thm:C}, Section \ref{sec:groupoids}).
\end{enumerate}

{\parhead{Spaces at a glance.} The main spaces of the construction are the following. Hats denote dressed fields: $\hat\varphi=\check V(\varphi)\in\Kz$, and $\hat\ell=\ell/\ell[\mathcal U_\varphi]$ is the dressed generator (Definition~\ref{def:dressingmap}).
\begin{center}
\small
\begin{tabularx}{\linewidth}{@{}lXl@{}}
$\K$ & kinematical space $(h,\ell,k,\kappa,\pi)$, presymplectic form $\Omega$ & Def.~\ref{def:K}\\
$\Kz\subset\K$ & gauge slice: $\mu=0$, $k=\dd\mathcal U$, $\mathcal U|_{\mathscr C^\mp}=0,1$ & Eq.~\eqref{eq:Kz}\\
$\Ps=\Kz\times C^\infty(\partial\mathscr N)$ & KT symplectic space; $\pi_\Ps(\varphi)=(\hat\varphi,a)$ & Thm.~\ref{thm:KTspace}\\
$\C_\Ps\subset\Ps$ & constraint surface $\Ray=\D_a=0$ & Sec.~\ref{sec:firststage}\\
$\C_*=\C_\Ps\cap\mathcal S_*$ & gauge-fixed constraint surface, $\hat\ell=\ell_*$ & Thm.~\ref{thm:firststage}\\
$\underline\C\simeq\C_*\times\Diff(\Cp)$ & first-stage reduced space, weakly symplectic & Prop.~\ref{prop:nondeg}\\
$\underline{\underline\C}=\underline\C/\mathcal G_\partial$ & fully reduced space, on a regular subset & Prop.~\ref{prop:secondstage}\\
$\underline{\mathcal S}_{\mathcal O^\pm}$ & superselection sectors & Prop.~\ref{prop:sector}
\end{tabularx}
\end{center}
}

\section{Background}\label{sec:background}

\subsection{The reduced phase space for local field theory}\label{sec:reductionframework}

We briefly recall the framework of \cite{Riello_Schiavina_general,Riello_Schiavina_null}, adapted to the present situation, and fix conventions (see also \cite{RielloSchiavina-homotopy} for a recent review).

Let $L$ be a local Lagrangian on a manifold (in our case a 4d Lorentzian spacetime) $\mathscr M$, i.e.\ a form of bidegree $(n,0)$ on the jet space of fields, $n=\dim\mathscr M$. Its variation defines the Euler--Lagrange form and a presymplectic potential current $\theta_L$ of bidegree $(n-1,1)$,
\[
\delta L = EL + \dd\theta_L ,
\]
where $\theta_L$ is only defined up to $\dd$-exact terms, see Section~\ref{sec:corner-ambiguities}. Given a codimension-$1$ submanifold $\Sigma\hookrightarrow\mathscr M$, possibly with boundary, the \emph{Kijowski--Tulczyjew} (KT) construction \cite{KijowskiTulczyjew1979} produces a space of kinematical data on $\Sigma$ out of pullbacks of fields and of finitely many of their transverse jets, together with a one-form $\vartheta_\Sigma=\int_\Sigma\iota_\Sigma^*\theta_L+(\text{corner terms})$ and the closed two-form $\Omega_\Sigma=\delta\vartheta_\Sigma$, which is in general degenerate. Assuming that its kernel $\ker\Omega_\Sigma$ is a regular distribution\footnote{It is involutive by Cartan calculus.} with a smooth leaf space,\footnote{Note that this is a genuine assumption, as there are examples where this fails.} the \emph{KT symplectic space} is the foliation quotient $\mathcal{P}\doteq \mathcal F_\Sigma/\ker\Omega_\Sigma$, endowed with the reduced symplectic form $\Omega_\mathcal{P}$ induced by $\Omega_\Sigma$.

Our convention for a momentum map $J$ with infinitesimal action $\rho$ is
\begin{equation}\label{eq:momentummap-convention}
\II_{\rho(\xi)}\Omega = \delta \langle J,\xi\rangle\qquad\forall\xi\in\mathfrak g,
\end{equation}
and $J$ is \emph{equivariant} if
\begin{equation}\label{eq:equivariance-convention}
\Omega\big(\rho(\xi),\rho(\eta)\big) = \langle J,[\xi,\eta]\rangle \qquad\forall\xi,\eta\in\mathfrak g.
\end{equation}

The gauge theory is said to be \textit{Hamiltonian} (w.r.t. the submanifold $\Sigma\hookrightarrow \mathscr{M}$) if $\mathcal{P}$ admits a local Hamiltonian group action $\mathcal{G} \circlearrowright \mathcal{P}$ with a local momentum map \cite{Riello_Schiavina_general} whose zero level set is contained in the restriction $\C$ of the solutions of the field equations $EL=0$ in $\mathscr{M}$ to $\Sigma$. This is the constraint set, and in our case it is given by the configurations that satisfy Raychaudhuri and Damour constraints. When this is the case, the local momentum map $H$ splits into a \emph{constraint} part $H_\circ$, which is a bulk integral of the (pulled back) equations of motion smeared with the gauge parameter $\xi\in\mathfrak{G}=\mathrm{Lie}(\mathcal{G})$---and a \emph{flux} part $h$, which is a corner integral:
\[
\langle H,\xi\rangle = \langle H_\circ,\xi\rangle + \langle h,\xi\rangle.
\]
Then, there exists a normal subgroup\footnote{Often, but not always, this is given by gauge transformations that are trivial at the corner.} $\mathcal{G}_\circ\subset\mathcal G$ with the property that the induced momentum map $H_\circ$ vanishes exactly at $\C$, i.e.\ $\C=H_\circ^{-1}(0)$. Hamiltonian reduction by stages \cite{Riello_Schiavina_general,MarsdenEtAl2007} then proceeds as follows:
\begin{itemize}
    \item \emph{first stage:} the constraint-reduced space $\underline{\mathcal C}\doteq \mathcal C/\mathcal{G}_\circ$ is (weakly) symplectic, provided the orbits of $\mathcal G_\circ$ are symplectically closed (Remark~\ref{rmk:closedness}), and carries a residual Hamiltonian action of the \emph{flux group} $\mathcal G_\partial\doteq \mathcal G/\mathcal{G}_\circ$, whose momentum map is the flux map $\underline{h}:\underline{\mathcal C}\to\mathfrak g_\partial^*$;
    \item {\emph{second stage:} on the locus where $\mathcal G_\partial$ acts freely, and under the regularity conditions of Assumption~\ref{hyp:regular}, the fully reduced space $\underline{\underline{\mathcal C}}\doteq \underline{\mathcal C}/\mathcal G_\partial\simeq \C/\mathcal{G}$ carries the Poisson algebra of $\mathcal G_\partial$-invariant admissible functions (Proposition~\ref{prop:secondstage}). Its Hamiltonian vector fields are tangent to the \emph{flux superselection sectors} $\underline{h}^{-1}(\mathcal O)/\mathcal G_\partial$, labelled by the coadjoint orbits $\mathcal O\subset\mathfrak g_\partial^*$ in the image of the flux map, which carry weakly symplectic forms. In infinite dimensions these are not automatic consequences of the first stage: weak non-degeneracy gives injectivity, but not surjectivity, of $\Omega^\flat$, so that not every smooth function has a Hamiltonian vector field.}
\end{itemize}

\subsection{Presymplectic geometry of null GR}\label{sec:nullGRgeometry}

\subsubsection{Geometric setup for null GR - intrinsic data}\label{nullgeo}

See Appendix~\ref{app:reference} for a consolidated reference of all relevant definitions, notation, and formulas. We first describe the \emph{intrinsic} geometry of a null hypersurface, and then the \emph{extrinsic} data induced by an embedding into a Lorentzian manifold.

\begin{definition}[Ruled Carrollian manifold \cite{BekaertMorand2015,Ciambelli2019PRD}]\label{ruledcar}
    A null manifold $(\mathscr{N}, h)$ is a manifold $\mathscr{N}$ equipped with a degenerate metric $h\in\mathsf{Null}(\mathscr{N})$ of signature $(0,+ \dots +)$, such that\footnote{More general situations are possible, but we will not consider them here.} $\mathscr{p}:\mathscr{N} \to \mathscr{S}$ {is a fibre bundle with one-dimensional fibres (an interval bundle under Assumption~\ref{ass:topology}) whose vertical distribution} is given by the null vectors, i.e. $\ker(\dd\mathscr{p}) = \ker(h^\flat)$. Let $\ell$ be a fixed nowhere vanishing null vector field, $\ell\in\ker h^\flat$, and $k$ a 1-form satisfying $\langle k,\ell\rangle=1$.

    Then, the triple $(h,\ell,k)$ is a \emph{ruled Carrollian structure} on $\mathscr{N}$, and $(\mathscr{N},h,\ell,k)$ is a \emph{ruled Carrollian manifold}. A choice of section $\varsigma$ of $\mathscr{p}$ defines an embedded 2-dimensional surface, called a cut, $\mathscr{C}_\varsigma\simeq \mathscr{S}$.
\end{definition}

We will restrict our attention to $3$-dimensional null manifolds embedded in a $4$-dimensional ambient globally-hyperbolic Lorentzian manifold $(\mathscr{M}, g)$ by a map $\iota_\mathscr{N}:\mathscr{N}\hookrightarrow\mathscr{M}$. Abstract index notation on $\mathscr{M}$ will run through Greek letters $\mu,\nu,\dots$, on the embedded 3-dimensional null hypersurface $\mathscr{N}$ through lower-case Latin letters $a,b,\dots$, and on a cut $\mathscr{S}$ through capital Latin letters $A,B,\dots$. Starting from the metric $g$ on $\mathscr{M}$ we induce a null metric $h$ on $\mathscr{N}$ and a Riemannian metric $q$ on a cut, so that in abstract index notation we write $g_{\mu\nu}$, $h_{ab}$ and $q_{AB}$. We will always denote by $\iota_\bullet$ the natural embedding map of a submanifold into an ambient manifold.

\begin{assumption}\label{ass:topology}
Throughout, $\mathscr N$ is compact with boundary, $\mathscr S\simeq S^2$, and $\partial\mathscr N=\mathscr C^-\sqcup\mathscr C^+$ is the disjoint union of two cuts. Every fibre of $\mathscr p$ (null generator) is a segment that meets $\mathscr C^-$ and $\mathscr C^+$ exactly once, at its two endpoints. In particular, $\mathscr N\simeq[0,1]\times S^2$ and $H^1(\mathscr N)=0$. The generator $\ell$ is oriented from $\mathscr C^-$ to $\mathscr C^+$.
\end{assumption}

\begin{definition}
    Let $(\mathscr{N},h,\ell,k)$ be a ruled Carrollian manifold. The \emph{vertical distribution} and the \emph{space of vertical $1$-forms} are
    \[
    V\mathscr{N}\doteq \mathrm{span}(\ell)\subset T\mathscr{N}, \qquad \Omega_{k}^1(\mathscr{N}) \doteq  \mathrm{span}(k).
    \]
    Interpreting $k$ as an Ehresmann connection on the bundle $\mathscr{p}:\mathscr{N}\to\mathscr{S}$, we call
    \[
    H^{(k)}\mathscr{N}\doteq \ker(k)\subset T\mathscr{N}, \qquad \Omega^\bullet_H(\mathscr{N}) \doteq  \mathrm{ann}_{\Omega^\bullet(\mathscr{N})}(\ell)
    \]
    respectively the \emph{horizontal distribution} and the \emph{space of horizontal forms}. The decomposition of tensors along the horizontal and vertical subspaces is the \emph{vertizontal decomposition} with respect to $k$.
\end{definition}

Note that horizontal forms do not depend on $k$, while horizontal vectors do. The \emph{vertical projector} is $\mathbf{v}\doteq  k\otimes\ell$ and the \emph{horizontal projector} is
\begin{align}
\mathbf{q}\doteq  \mathrm{id} - k\otimes \ell, \qquad q_a{}^b \doteq  \delta_a{}^b - k_a \ell^b.
\end{align}
There is a unique symmetric contravariant tensor $\widetilde{h}\equiv h^{ab}$ such that
\begin{align} \label{hupper}
    \mathbf{q}=h\cdot \widetilde{h}\equiv h_{ab}h^{bc}= q_a{}^c \quad\text{and}\quad \iota_k\widetilde{h}\equiv h^{ab}k_b= 0.
\end{align}
Explicitly,
\[
h^{(k)}\doteq h + k\otimes k,\qquad h^{(k)}_{ab}=h_{ab}+k_ak_b
\]
is a Riemannian metric on $\mathscr N$ and $h^{ab}=(h+k\otimes k)^{-1\,ab}-\ell^a\ell^b$.

The Ehresmann connection $k$ has \emph{curvature}
\begin{align}
    \Fk \doteq  \dd k + b\wedge  k  \in \Omega^2_H(\mathscr{N}),
    \qquad\text{where}\qquad
    b \doteq  \mathcal{L}_\ell k \in \Omega^1_H(\mathscr{N}).
\end{align}
Following \cite{chandrasekaran_brown-york_2022}, we call $b$ the ``boost form''.\footnote{In \cite{Ciambelli2019PRD} the forms $b$ and $\Fk$ are respectively called the ``acceleration'' and ``Carrollian torsion''.} Both $b$ and $\Fk$ are horizontal: $\iota_\ell b=\ell[k(\ell)]=0$ and $\iota_\ell\Fk=\iota_\ell\dd k-b=0$.

\begin{remark}[Flat $k$]\label{rmk:flatk}
{If $k$ is flat, $\Fk=0$, then $k\wedge\dd k=0$, so that the horizontal distribution $H^{(k)}\mathscr{N}$ is integrable and defines a foliation of $\mathscr{N}$. Its leaves are transverse to the generators, hence locally sections of $\mathscr p$. If moreover $b=0$, then $\dd k=0$ and, by Assumption~\ref{ass:topology}, $k=\dd\mathcal U$ for a function $\mathcal U:\mathscr N\to\mathbb R$ with $\ell[\mathcal U]=1$, whose level sets are the leaves. These need not be global cuts.\footnote{For example, on $\mathscr N=[0,1]\times S^2$ with $\ell=\pp_u$ and $k=\dd u+\dd f$, for a non-constant $f\in C^\infty(S^2)$, one has $k(\ell)=1$, $b=0$ and $\Fk=0$, but a leaf $\{u+f=t\}$ can reach $\partial\mathscr N$ before projecting onto the whole of $\mathscr S$} If, however, $\mathcal U|_{\Cm}=0$ and $\mathcal U|_{\Cp}=1$, as in Lemma~\ref{lem:K0}, then $\mathcal U$ increases from $0$ to $1$ along every generator, so that each level set $\mathscr{C}^{(k)}_u \doteq  \mathcal U^{-1}(u)$, $u\in[0,1]$, meets every generator exactly once. It is then a global cut, with induced Riemannian metric $q(u)$.}
\end{remark}

On the horizontal bundle $H^{(k)}\mathscr{N}$, the metric $h$ is positive definite. Let $\{e^I\}_{I=1,2}$ be a local horizontal coframe such that
\begin{align}
    h_{ab} = \delta_{IJ}e^I_a e^J_b,
\end{align}
and let $\{\ell^a, e^a_1, e^a_2\}$ be the frame dual to the coframe $\{k_a, e_a^1, e_a^2\}$, so that $e^a_I e_a^J = \delta_I{}^J$, $k_ae^a_I=0$, $e_a^I\ell^a=0$, and
\begin{align}
    h^{ab} = \delta^{IJ}e^a_Ie^b_J,\qquad e_a^I e^b_I = q_a{}^b.
\end{align}
Such coframes exist locally since the restriction of $h$ to $H^{(k)}\mathscr N$ is positive definite. They need not exist globally on $\mathscr S\simeq S^2$, but the forms below are $SO(2)$-invariant and hence globally well-defined once an orientation is chosen.

\begin{definition}[Integration measures]\label{def:volumeforms}
    The \emph{null volume form} and the \emph{cut area form} are
    \[
    \varepsilon_\mathscr{N} \doteq  k\wedge \varepsilon_\mathscr{C},\qquad
    \varepsilon_{\mathscr{C}}\doteq \frac12 \epsilon_{IJ} e^I \wedge e^J .
    \]
    Equivalently, $\epN$ is the Riemannian volume form of $h^{(k)}=h + k\otimes k$, for which $(k,e^1,e^2)$ is an orthonormal coframe, and $\epC=\iota_\ell\epN$.
\end{definition}

 Note that $\epC$ is a $2$-form on $\mathscr N$ which is horizontal, $\iota_\ell\epC=0$; its pullback to any cut is the Riemannian area form of the cut. If $k$ is flat, $\epC$ pulls back to the area form of the leaves $\mathscr C^{(k)}_u$, which in foliation-adapted coordinates reads $\sqrt q\,\dd^2x$.

\begin{definition}[Deformation tensor]
Let $(\mathscr{N},h,\ell,k)$ be a ruled Carrollian manifold. The associated \emph{deformation tensor} is
\begin{align}
    \Theta \doteq  \frac12 \mathcal{L}_\ell h.
\end{align}
The tensor $\Theta$ is horizontal, $2\Theta_{ab}\ell^b = \mathcal{L}_\ell (h_{ab}\ell^b) = 0$. Its trace and trace-free parts are the \emph{expansion} $\theta$ and the \emph{shear} $\sigma$,
\begin{align}
\theta = \Tr_{\widetilde{h}}\Theta \doteq  h^{ab}\Theta_{ab},\qquad    \Theta = \frac12 \theta h + \sigma.\label{deformation-theta-decomposition}
\end{align}
\end{definition}
One has the identities
\begin{equation}\label{eq:epsilon-identities}
\iota_\ell\epN=\epC,\qquad \Lie_\ell\epN=\theta\epN,\qquad \Lie_\ell\epC=\theta\epC,\qquad \dd(F\epC)=(\Lie_\ell F+\theta F)\epN ,
\end{equation}
where $\theta$ is the expansion and $F$ is any function on $\mathscr N$, possibly valued in field-space forms. The deformation tensor depends on $\ell$ only through the ruling: for any function $f$,
\[
\Lie_{f\ell}h=f\Lie_\ell h+2\,\dd f\odot\iota_\ell h=f\Lie_\ell h, \qquad \Theta[f\ell]=f\,\Theta[\ell].
\]
In particular, the vanishing of the expansion and the vanishing of the shear are each intrinsic properties of $(\mathscr N,h)$, independent of the choice of null generator $\ell$.

\subsubsection{Geometric setup for null GR - extrinsic data}\label{sec:extrinsicdata} So far all data we defined were \emph{intrinsic} to $\mathscr N$. We now consider the \emph{extrinsic} viewpoint, in which $\mathscr N\hookrightarrow\mathscr M$ is a null hypersurface with normal $1$-form $\ell_\mu$, such that $\ell^\mu=g^{\mu\nu}\ell_\nu$ is tangent to $\mathscr N$.  This is needed both to derive the (pre)symplectic potential from the action functional on $\mathscr{M}$ and to define an affine connection on $\mathscr N$, which in null geometry is \emph{extra} data: it is not determined by $h$, it depends on a choice of rigging, and it is not generally metric compatible. Indeed consider the following.

\begin{remark}[Expansion- and shear-free hypersurfaces {\cite[Sec.~7.2]{gourgoulhon_31_2006}}]\label{null connection}
If $(\mathscr N,h)$ is expansion- and shear-free, $\Theta=0$, then the ambient Levi-Civita connection $\nabla$ induces a unique torsion-free connection $D$ on $\mathscr N$, defined by $D_uv=\nabla_uv$ for $u,v$ tangent to $\mathscr N$ (this is tangent to $\mathscr N$ since $\ell_\nu\nabla_uv^\nu=-\Theta(u,v)=0$). It does satisfy $Dh=0$, but $D$ is fixed by $\nabla$ and not by $h$ alone. Non-expanding horizons \cite[Sec.~7.1]{gourgoulhon_31_2006} are expansion- and shear-free, and so is null infinity in a suitable conformal frame. For our purposes $\Theta=0$ is too strong a condition (it eliminates the radiative degrees of freedom), and we will not use this case further.
\end{remark}

If $(\mathscr{N},h)$ is not expansion- and shear-free, one can still define an affine connection $D$ induced by $\nabla$; however $D$ depends on the choice of a \emph{rigging} vector $\lb^\mu$, i.e.\ a null vector field along $\mathscr N$ with $\lb^\mu\ell_\mu=1$, and in general $Dh \neq0$. The connection $D$ is due to Mars and Senovilla \cite{MarsSenovilla1993}, who called it the \emph{rigged connection}. See also {\cite[Sec 7.2]{gourgoulhon_31_2006}}.

\begin{propdef}[Rigged connection \cite{MarsSenovilla1993}]\label{propdef:rigged}
    Let $\mathscr{N}\hookrightarrow\mathscr M$ be an embedded null hypersurface with normal $\ell_\mu$. A null rigging vector  $\lb^\mu$ induces the Ehresmann connection $k_a \doteq  \iota_{\mathscr{N}}^*(g_{\mu\nu}\lb^\nu)$ and the projector $\Pi^\nu{}_\rho \doteq  \delta^\nu{}_\rho - \lb^\nu \ell_\rho$ from $T_\mathscr{N}\mathscr{M}$ to $T\mathscr{N}$.
    Then, one can define an affine \emph{torsion-free}\footnote{See the discussion at the end of Appendix A of \cite{chandrasekaran_brown-york_2022}: torsion-freeness follows from $\ell_\mu$ being a normal to $\mathscr N$ (hence hypersurface orthogonal), irrespective of the choice of rigging.} connection $D$ on $\mathscr{N}$ by means of the following formulas: for all vector fields $v,u$ and 1-forms $\alpha$ on $\mathscr{N}$,
    \begin{align}
        D_u v \doteq \Pi( \nabla_u v) \quad\text{and}\quad D\alpha \doteq \iota_{\mathscr{N}}^* \nabla(\Pi^*\alpha).
    \end{align}
    Moreover, one has the identities\footnote{To compare with \cite[Eq 7.23]{gourgoulhon_31_2006}, note that $(\lb,\ell)_{|\text{here}} = (-k,\ell)_{|\text{there}}$ so that $\lb_\mu\ell^\mu{}_{|\text{here}} = 1$ rather than $-1$ as in \cite[Eq 4.41]{gourgoulhon_31_2006}. Similarly, to compare with \cite{chandrasekaran_brown-york_2022}, note that $(k,\ell)_{|\text{here}} = (-\ell,n)_{|\text{there}}$; however, our definitions of all geometric objects contain minus signs that end up compensating for this discrepancy. E.g. $\omega_{|\text{here}} = \rho_{|\text{there}}$ etc. \label{fnt:ChandraDictionary}}
    \begin{gather}
    D_u v = \Pi^\rho{}_\nu (u^\mu \nabla_\mu v^\nu)\partial_\rho  = \big(u^\mu \nabla_\mu v^\nu + \Theta_{ab}u^a v^b \lb^\nu\big)\partial_\nu,\label{eq:Duv}\\
    D_ah_{bc} =- 2\Theta_{a(b} k_{c)}.\label{eq:Dh}
\end{gather}

\end{propdef}

Since $\Theta_{ab}$ is horizontal, contracting Equation \eqref{eq:Dh} with $\ell^c$ one obtains
\begin{align}
    \Theta_{ab} = h_{cb} D_{a}\ell^c = h_{c(b} D_{a)}\ell^c.\label{ThetaintoDl}
\end{align}
Having considered $D_a h_{bc}$ and the horizontal part of $D_a\ell^b$ (with respect to its vector index), to characterise $D$ completely we still need the vertical component of $D_a\ell^b$ as well as $D_ak_b$.

\begin{definition}[Rotation, Inaffinity and H\'aj\'i\v{c}ek form]
The \emph{rotation} 1-form in the vertizontal decomposition is
\[
\omega \doteq \langle k,D\ell\rangle,\quad \omega_a = k_b D_a \ell^b =: \kappa k_a + \pi_a, \qquad \pi_a \ell^a =0,
\]
where the \emph{inaffinity} is $\kappa = \iota_\ell \omega = k_b D_\ell \ell^b$ and the \emph{H\'aj\'i\v{c}ek 1-form} is the horizontal part $\pi$.
\end{definition}

\begin{remark}[$\kappa$ and $\pi$ as extrinsic data]\label{rmk:extrinsic}
    The specification of a ruled Carrollian structure $(h,\ell,k)$ on $\mathscr{N}$ is not sufficient to fix the inaffinity and the H\'aj\'i\v{c}ek 1-form of $D$: they are extrinsic data. An equivalent definition of $\omega$ can be given using the Weingarten map \cite[Sec. 5.2]{gourgoulhon_31_2006}.
\end{remark}

Summarising, the vertizontal decomposition of $D_a \ell^b$ is
\begin{align}\label{divell}
    D_a \ell^b =\Theta_{ac}h^{cb} + \pi_a \ell^b + \kappa k_a \ell^b,
    \qquad D_a\ell^a = \theta+\kappa.
\end{align}
Finally, we decompose $D_ak_b$:
\begin{align}
    D_a k_b = \underbrace{q_a{}^{a'}q_b{}^{b'} D_{a'}k_{b'}}_I + \underbrace{q_a{}^{a'}k_b \ell^{b'} D_{a'}k_{b'}}_{II}+ \underbrace{k_a \ell^{a'}q_b{}^{b'} D_{a'}k_{b'}}_{III} + \underbrace{k_a k_b \ell^{a'}\ell^{b'}D_{a'}k_{b'}}_{IV},
\end{align}
where
\begin{align}\label{eq:I-IV}
\begin{cases}
    I = \frac12 (\Fk)_{ab} + \frac12 \Xi_{ab} ,\\
    II = - k_b \pi_a,\\
    III = k_a q_b{}^{c}D_\ell k_c = k_a q_{b}{}^c (\mathcal{L}_\ell k_c - k_d D_c \ell^d) = k_a  (b_b - \pi_b),\\
    IV = - \kappa k_a k_b,
\end{cases}
\end{align}
for $\Xi_{ab}$ symmetric and $\Fk = \frac12 (\Fk)_{ab}\dd y^a\wedge \dd y^b$. Combining, we obtain the vertizontal decomposition of $D_a k_b$ \cite[Eq.~A.8]{chandrasekaran_brown-york_2022}:\footnote{Generalising \cite[Eq 5.86]{gourgoulhon_31_2006}.}
\begin{align}
D_a k_b = \frac12 (\Fk)_{ab} + k_a  b_b + \frac12 \Xi_{ab} - 2k_{(a}\pi_{b)} - \kappa k_a k_b.
\end{align}
Notice that $\Xi_{ab}$ is the horizontal part of $2\iota_{\mathscr{N}}^*(\nabla_{(\mu}\lb_{\nu)}) = \iota_{\mathscr{N}}^*(\mathcal{L}_{\lb}g_{\mu\nu})$. Item (III) gives in particular
\begin{equation} \label{Dlk}
    D_\ell k_a = b_a - \omega_a = (b_a - \pi_a) -\kappa k_a.
\end{equation}

\begin{remark}
    Given a ruled Carrollian structure $(h_{ab},\ell^a,k_a)$ on $\mathscr{N}$, the rigged connection $D_a$ is uniquely specified by the data $(\kappa, \pi_a, \Xi_{ab})$ \cite[App. A]{chandrasekaran_brown-york_2022}. We will see that the symplectic structure of null GR is insensitive to $\Xi_{ab}$, which never appears in what follows.
\end{remark}

We will need the following identities \cite[Eqs.~(3.19)--(3.22)]{chandrasekaran_brown-york_2022}. For any vector field $v$ on $\mathscr N$,
\[
\Lie_v\epN=D_v\epN+(D_av^a)\epN,
\]
as for any volume form and torsion-free connection.\footnote{Evaluating on vector fields $X_1,\ldots,X_n$ and using $[v,X_i]=D_vX_i-D_{X_i}v$, one finds $(\mathcal L_v\epN-D_v\epN)(X_1,\ldots,X_n)=\sum_i\epN(X_1,\ldots,D_{X_i}v,\ldots,X_n)=\operatorname{tr}(Dv)\,\epN(X_1,\ldots,X_n)$.} Moreover $D_a\epN=-\omega_a\epN$, where, by Cartan's formula,
\begin{equation}\label{eq:divergence-identity}
    \epN\, D_av^a = \dd(\iota_v\epN)+\omega_av^a\epN .
\end{equation}

\subsubsection{Carrollian boosts and shifts.} There are two natural transformations of a ruled Carrollian structure that preserve the null metric $h$ and the ruling. The first is the \emph{boost}
\begin{align}
\label{eq:boost}
(\ell^a,k_b) \mapsto (e^{\alpha}\ell^a,e^{-{\alpha}}k_b),
\end{align}
for a function ${\alpha}$ on $\mathscr N$. A tensor $T$ has \textit{boost weight} $s$ if it transforms as $T \mapsto e^{s{\alpha}} T$. By definition $s(\ell)=1$, $s(k)=-1$, while $s(h)=0$ and $s(\Theta)=1$. The second is the \emph{shift} of the Ehresmann connection,
\begin{equation}\label{eq:shift}
(\ell^a,k_b)\mapsto(\ell^a,k_b+\xi_b),\qquad \xi\in\Omega^1_H(\mathscr N),
\end{equation}
which changes the horizontal distribution but not the ruling. Carrollian boosts  and shifts combine into a semidirect product, studied in Section~\ref{sec:boostshift}, which 
will turn out to generate the kernel of the presymplectic form of null GR.

\begin{remark}
Boosts have a transparent extrinsic interpretation: the change of the data induced by a change of rigging, $(\ell_\mu,\lb^\mu)\mapsto(e^\alpha\ell_\mu,e^{-\alpha}(\lb^\mu+w^\mu))$ at fixed ambient metric, with $w$ tangent to $\mathscr N$ and fixed by $g(w,\cdot)|_{T\mathscr N}=\xi$ and the nullity of the new rigging.
\end{remark}

The rigged connection depends on the rigging only through the projector $\Pi^\nu{}_\rho=\delta^\nu{}_\rho-\lb^\nu\ell_\rho$.  Boosts leave $\Pi$ invariant, so $D$ is boost invariant. Under shifts, $\Pi$ changes by $-w^\nu\ell_\rho$, and since $\ell_\mu\nabla_uv^\mu=-\Theta(u,v)$ for $u,v$ tangent to $\mathscr N$, this gives $D_uv\mapsto D_uv+\Theta(u,v)w$. In particular, since $\Theta(\cdot,\ell)=0$, shifts do not change $D\ell$, while boosts do not change the connection but rescale its argument: $D(e^\alpha\ell)=e^\alpha(D\ell+\dd\alpha\otimes\ell)$. Hence the rotation $1$-form $\omega_a=k_bD_a\ell^b$ changes only through the transformation of $\ell$ and $k$. Under boosts, $\omega_a\mapsto\omega_a+\pp_a\alpha$, so $\omega$ is a boost connection. Under shifts, $\omega_a\mapsto\omega_a+\xi_bD_a\ell^b=\omega_a+\Theta_a{}^b\xi_b$, by Equation~\eqref{divell} and $\xi(\ell)=0$; the combined transformation is given in Section~\ref{sec:boostshift}.

 Another object that transforms affinely under boosts is the (horizontal) boost form, $b_a\mapsto b_a+q_a{}^b\pp_b\alpha$. Therefore, the quantity
\begin{align}
q_a{}^b D_\ell k_b = b_a - \pi_a
\end{align}
is boost invariant (cf.\ Equation \eqref{eq:I-IV}(III)).

For future use we introduce the horizontal, boost-covariant derivative of a horizontal tensor $T^{c\dots}_{b\dots}$ of boost weight $s$,
\begin{align}
    \Dc_a T^{c\dots}_{b\dots} \doteq  q_a{}^e (q_b{}^{b'} q_{c'}{}^c\cdots )D_e T^{c'\dots}_{b'\dots}- s\, b_a T^{c\dots}_{b\dots}.\label{lkboost}
\end{align}
The complete list of transformation laws under boosts  is reported in Appendix~\ref{app:reference}.

\subsubsection{Presymplectic kinematical data}\label{sec:symplecticdata}

The KT construction applied to the Einstein--Hilbert Lagrangian and to the null hypersurface $\mathscr N$ (Section~\ref{sec:corner-ambiguities}) produces a presymplectic potential that depends only on the following data.

\begin{definition}[Kinematical field space]\label{def:K}
The \emph{kinematical field space} $\K$ of null GR on $\mathscr N$ is the space of quintuples
\[
\varphi=(h_{ab},\ell^a,k_a,\kappa,\pi_a)
\]
where $(h,\ell,k)$ is a ruled Carrollian structure on $\mathscr N$ with $\ell$ future oriented as in Assumption~\ref{ass:topology}, $\kappa\in C^\infty(\mathscr N)$ and $\pi\in\Omega^1_H(\mathscr N)$, i.e.\ $\iota_\ell\pi=0$. In particular,
\[
    h_{ab}\ell^b=0 \quad\text{and}\quad \ell^ak_a=1.
\]
\end{definition}

In the extrinsic picture, $\kappa$ and $\pi$ are the inaffinity and H\'aj\'i\v{c}ek form of the rigged connection. By Remark~\ref{rmk:extrinsic} they are not determined by the ruled Carrollian structure, and we treat them as independent coordinates on $\K$. In the coordinates Equation \eqref{eq:coords} of Appendix \ref{app:reference}, $\K$ is parametrised by the $11$ functions $(q_{AB},U^A,V_A,\alpha,\kappa,\pi_A)$.

Observe that the components of $(h,\ell,k)$ are \emph{not} independent, since we have the constraints $h_{ab}\ell^b=0$ and $\ell^ak_a=1$.
We thus define a basis of (non-exact) field-space $1$-forms via the vertizontal decomposition of $(\delta \ell, \delta k, \delta h)$:
\begin{align}
    \delta \ell^a  = A \ell^a + \beta^a ,\qquad
    \delta k_a  = -A k_a + \rho_a,\qquad
    \delta h_{ab}  = \gamma_{ab} -2 k_{(a} \beta_{b)}, \label{deltaell}
\end{align}
where
\[
A\doteq k_a \delta \ell^a,\quad \beta^a \doteq  q_b{}^{a}\delta \ell^b,\quad \beta_a \doteq  h_{ab}\beta^b,\quad \rho_a \doteq  q_a{}^b \delta k_b, \quad \gamma_{ab}\doteq q_a{}^cq_b{}^d\delta h_{cd},
\]
and $\gamma_{ab}$ is horizontal. The coefficients of $k$ in $\delta k$ and of $k\odot\beta$ in $\delta h$ are fixed by $\delta(k_a\ell^a)=0$ and $\delta(h_{ab}\ell^b)=0$. Since these quantities are related by geometrical constraints, we will need to compute their constrained variations. This will be done in Appendix \ref{app:reference} (see e.g. Lemma \ref{lem:variations}).

Choosing the Dirichlet prescription to solve the corner ambiguities \cite{chandrasekaran_brown-york_2022}, the presymplectic data of GR at $\mathscr N\hookrightarrow\mathscr M$ is

\begin{definition}\label{def:KTpresymplecticform}
    The (Dirichlet) KT presymplectic kinematical space is $\K$ with the presymplectic form
    \[
    \Omega\doteq \delta\vartheta ,
    \]
    where
    \begin{align}\label{theta}
    \vartheta = \int_\mathscr{N}\varepsilon_\mathscr{N}\left( \frac12 \tau^{ab}\delta h_{ab} - \tau_a \delta \ell^a\right)
    \quad\text{where}\quad
    \begin{cases}
        \tau_a \doteq  \pi_a - \theta k_a, \\
        \tau_a{}^b \doteq   \sigma_a{}^b - \mu\, q_a{}^b ,\qquad \mu\doteq \kappa + \frac12 \theta,
    \end{cases}
    \end{align}
    and $\tau^{ab} \doteq  h^{ac}\tau_c{}^b$.
\end{definition}

Using the horizontality of $\tau^{ab}$ and $\pi_a\ell^a=0$, it can be rewritten as
\begin{align}\label{eq:null-vartheta-constrained}
\vartheta=\int_{\mathscr N}\varepsilon_\mathscr N
  \Bigl[\tfrac12\sigma^{ab}\gamma_{ab}
  -\tfrac12\mu\,\gamma
  -\pi_a\beta^a+\theta A\Bigr].
\end{align}

\begin{remark}
Although Equation \eqref{theta} is reminiscent of the canonical potential on a cotangent bundle $T^*\{(h_{ab},\ell^c)\}$, this intuition is spoiled not only by the fact that $h$ and $\ell$ are not independent, but also by the fact that not all the components of $(\tau_a,\tau^{ab})$ are independent of $(h,\ell)$: e.g.\ the trace-free part of $\tau^{ab}$ is the shear, a function of $h$ and $\ell$. Thus, the Darboux pairs cannot be read off from Equation \eqref{theta}.
\end{remark}

The interest of the above notation comes from the fact that $(\tau_a,\tau_a{}^b)$ are the vertizontal components of the mixed tensor
\begin{align}\label{eq:BYtensor}
    \Tc_a{}^b
    \doteq  D_a \ell^b - \delta_a{}^b D_c \ell^c
    = \tau_a{}^b + \tau_a \ell^b,
\end{align}
which, up to normalisation and sign conventions, is the null Brown--York stress tensor of \cite{chandrasekaran_brown-york_2022}. As emphasised in \cite[Eq.~(3.35)]{chandrasekaran_brown-york_2022}, $\Tc_a{}^b$ does not depend on the choice of rigging, despite the apparent rigging dependence of its components. In terms of the \emph{shape operator} and its trace
\[
W^b{}_a\doteq D_a\ell^b=\Theta_{ac}h^{cb}+\omega_a\ell^b, \qquad W=\theta+\kappa,
\]
we have
\[
\Tc_a{}^b=W^b{}_a-W\delta_a{}^b,
\]
in analogy with the ADM momentum $K_{ij}-Kg_{ij}$. Also analogously to the ADM scenario, the tensor $\Tc_a{}^b$ is conserved on solutions of the vacuum Einstein equations,
\begin{align}
    D_b \Tc_a{}^b \approx 0 .
\end{align}
This is (the pullback of) a projection of the Einstein equations along $\mathscr N$, and is therefore a set of constraints on the kinematical space $\K$. Its vertical and horizontal components are, respectively, the Raychaudhuri and the Damour constraints, discussed in Section~\ref{sec:constraints}.

Explicitly, in terms of the independent variations, one has (see Proposition \ref{prop:Omega} of Appendix \ref{app:kernel} for a proof):

\begin{proposition}
The presymplectic form decomposes as $\Omega=\Omega^{[2]}+\Omega^{[1]}+\Omega^{[0,\mathrm I]}+\Omega^{[0,\mathrm{II}]}$, where
\begin{align}
    \Omega^{[2]} & = \frac14\int_\mathscr{N} \varepsilon_\mathscr{N}  \left(\mathcal{L}_\ell \ogamma_{a}{}^b  + \gamma \sigma_a{}^b + 2(\Dc_a\beta^b)^{TF} \right) \wedge \ogamma_b{}^a\\
    \Omega^{[1]} & = - \int_\mathscr{N} \varepsilon_\mathscr{N} \left(  \delta\pi_a +\frac12 \gamma\pi_a  -\Theta_a{}^b \rho_b +\kappa \rho_a
    \right)\wedge\beta^a \\
    \Omega^{[0,\text{I}]} & =  -\frac18\int_\mathscr{N} \varepsilon_\mathscr{N} \left(4\delta\kappa+ \mathcal{L}_\ell \gamma  + 2\Dc_a\beta^a\right) \wedge \gamma\\
    \Omega^{[0,\text{II}]} & = \frac12 \int_\mathscr{N} \varepsilon_\mathscr{N} \left(-\kappa\gamma + \mathcal{L}_\ell \gamma +  \gamma \theta + 2\Dc_a\beta^a\right)  \wedge A.
\end{align}
Here $(\Dc_a\beta^b)^{TF}$ denotes the trace-free part, and $\Theta_a{}^b\doteq \Theta_{ac}h^{cb}$. The decomposition holds at the level of the integrands.
\end{proposition}

The kernel of $\Omega$ is computed in Section~\ref{sec:presymplectic} (Theorem~\ref{thm:kernel}). The potential $\vartheta$, and hence $\Omega$, is one of several choices found in the literature, which differ by corner terms. We compare them in Section~\ref{sec:proof-ambiguities}, and we prove Main Theorem~\ref{thm:A}, which shows that the Dirichlet, Iyer--Wald and ADM-compatible choices of corner terms yield equivariantly symplectomorphic KT phase spaces, with the qualifications stated there.

\section{Presymplectic reduction: the KT symplectic space}\label{sec:presymplectic}

In this section we determine the kernel of $\Omega$ and construct the KT symplectic space. Here and in Sections~\ref{sec:constraints}--\ref{sec:secondstage} we work with the presymplectic form $\Omega=\delta\vartheta$ of Definition~\ref{def:KTpresymplecticform}, i.e.\ with the Dirichlet choice of corner terms. The other choices, and in particular the ADM-compatible one, are discussed in Section~\ref{sec:proof-ambiguities}.

\subsection{Boosts and shifts}\label{sec:boostshift}

Recall that $\mathsf{Null}(\mathscr N)$ denotes the space of null metrics on $\mathscr N$ satisfying the assumptions of Definition~\ref{ruledcar}, and let
\[
\mathrm{pr}:\K\to\mathsf{Null}(\mathscr N),\qquad (h,\ell,k,\kappa,\pi)\mapsto h,
\]
be the projection onto the null metric. For $h_0\in\mathsf{Null}(\mathscr N)$, we denote by
\[
\K_{h_0}\doteq \mathrm{pr}^{-1}(h_0)=\{(h_0,\ell,k,\kappa,\pi)\in\K\}
\]
the space of configurations with fixed null metric $h_0$. Since $\ker h_0^\flat=\mathrm{span}(\ell_0)$, the null metric determines  $\ell$ up to a scale and hence the space of horizontal $1$-forms $\Omega^1_{h_0}(\mathscr N)\doteq \{\xi\in\Omega^1(\mathscr N):\ \iota_v\xi=0\ \ \forall v\in\ker h_0^\flat\}$, which coincides with the space $\Omega^1_H(\mathscr N)$ of Section~\ref{nullgeo} for any ruled Carrollian structure with null metric $h_0$.

\begin{definition}[Boost--shift group]\label{def:Gshift}
For a null metric $h$, let the boost-shift group be
\[
\mathcal{G}^{\mathrm{sh}}_h \doteq  C^\infty(\mathscr N)\ltimes\Omega^1_h(\mathscr N),\qquad (\alpha_1,\xi_1)\cdot(\alpha_2,\xi_2) \doteq  (\alpha_1+\alpha_2,\ \xi_1+e^{\alpha_1}\xi_2),
\]
with identity $(0,0)$ and inverse $(\alpha,\xi)^{-1}=(-\alpha,-e^{-\alpha}\xi)$. Its Lie algebra is
\[
\gs_h=C^\infty(\mathscr N)\ltimes\Omega^1_h(\mathscr N), \qquad [(\alpha_1,\xi_1),(\alpha_2,\xi_2)]=(0,\ \alpha_1\xi_2-\alpha_2\xi_1).
\]
The \emph{relative} subgroup is the normal subgroup $\Gs_{h,0}\doteq \{(\alpha,\xi)\in\Gs_h:\ \alpha|_{\partial\mathscr N}=0\}$, with Lie algebra $\gs_{h,0}$, so that $\Gs_h/\Gs_{h,0}\simeq C^\infty(\partial\mathscr N)$ is abelian. When $h$ is understood, and for the corresponding bundles over $\mathsf{Null}(\mathscr N)$, we drop the subscript $h$ and write $\Gs$, $\gs$, $\Gs_0$ and $\gs_0$.
\end{definition}

For $h\in\mathsf{Null}(\mathscr N)$, let
\[
\mathsf{Carr}_h(\mathscr N)\doteq \big\{(\ell,k)\in\Gamma(\ker h^\flat)\times \Omega^1(\mathscr{N}):\ \text{$0\not=\ell$ is future pointing and}\ k(\ell)=1\big\}
\]
be the space of ruled Carrollian structures\footnote{We denote by $\ell\not=0$ the nonvanishing condition.} with null metric $h$, so that
\[
\K_h=\{(h,\ell,k,\kappa,\pi):(\ell,k)\in\mathsf{Carr}_h(\mathscr N),\ \kappa\in C^\infty(\mathscr N),\ \pi\in\Omega^1_h(\mathscr N)\}.
\]
\begin{remark}[Notation]
    It will be convenient to denote, given a field configuration $\varphi = (h,\ell,k,\kappa,\pi)\in \K$ the value of the surjective submersion $\mathrm{pr}\colon \K\to \mathsf{Null}(\mathscr{N})$:
    \[
     h(\varphi) \equiv \mathrm{pr}(\varphi) = h.
    \]
\end{remark}

The following structural result characterises the space of ruled Carrollian structures for $h$ as a $\Gs_h$-torsor, i.e.\ a (homogeneous) space with a free and transitive action of the structure group.

\begin{proposition}\label{prop:torsor}
Let $h\in\mathsf{Null}(\mathscr N)$.
\begin{enumerate}[label=(\roman*)]
\item There is a free and transitive right action of $\Gs_h$ on $\mathsf{Carr}_h(\mathscr N)$
\begin{align*}
    \Gs_h \times \mathsf{Carr}_h(\mathscr N) &\to \mathsf{Carr}_h(\mathscr N),\\
    \left((\ell,k),(\alpha,\xi)\right)&\mapsto (\ell,k)\triangleleft(\alpha,\xi)\doteq\big(e^\alpha\ell,\ e^{-\alpha}(k+\xi)\big)
\end{align*}
In particular, for any two $(\ell,k),(\ell',k')\in\mathsf{Carr}_h(\mathscr N)$ there is a unique $(\alpha,\xi)\in\Gs_h$ with $(\ell',k')=(\ell,k)\triangleleft(\alpha,\xi)$, namely
\[
\alpha=\log\frac{\ell'}{\ell},\qquad \xi=e^{\alpha}k'-k,
\]
where $\ell'/\ell$ denotes the positive function $f$ such that $\ell'=f\ell$.
\item
The map $\Gs_h \times \K_h \to \K_h$ given by
\begin{equation}\label{eq:shift-action}
\varphi\ \mapsto\ \varphi^{(\alpha,\xi)} \doteq
\Big(h,\ e^\alpha\ell,\ e^{-\alpha}(k  + \xi),\ e^\alpha( \kappa+ {\Lie_\ell\alpha} ),\ \pi +\Theta\cdot \xi - \kappa\, \xi + q\cdot \dd\alpha - \xi\, {\Lie_\ell\alpha}\Big),
\end{equation}
defines a \emph{free} right action of $\Gs_h$ on $\K_h$, and the corresponding infinitesimal action of $(\alpha,\xi)\in\gs_h$ is the vector field $\X=\boldsymbol{\rho}(\alpha,\xi)$ with
\begin{gather}\label{eq:infinitesimal-action}
A(\X)=\alpha,\quad \beta^a(\X)=0,\quad \rho_a(\X)=\xi_a,\quad \gamma_{ab}(\X)=0,\\
\X(\kappa)=(\Lie_\ell+\kappa)\alpha,\quad \X(\pi_a)=(\Theta_a{}^b-\kappa q_a{}^b)\xi_b+q_a{}^b\pp_b\alpha,\notag
\end{gather}
i.e.\ $\X(h)=0$, $\X(\ell)=\alpha\ell$ and $\X(k)=-\alpha k+\xi$.

Moreover, for any fixed $(\ell_0,k_0)\in\mathsf{Carr}_h(\mathscr N)$, every $\Gs_h$-orbit in $\K_h$ meets the subset $\{(h,\ell_0,k_0,\kappa,\pi)\in \K_h\}$ in exactly one point.
\item Given an auxiliary Riemannian metric $g_0$ on $\mathscr N$, let $\ell_h$ be the future-pointing $g_0$-unit vector field in $\ker h^\flat$ and $k_h\doteq g_0(\ell_h,\cdot\,)$. Then $(\ell_h,k_h)\in\mathsf{Carr}_h(\mathscr N)$, and
\[
\Gs_h\to\mathsf{Carr}_h(\mathscr N),\qquad (\alpha,\xi)\mapsto(\ell_h,k_h)\triangleleft(\alpha,\xi),
\]
is an equivariant bijection for every $h\in\mathsf{Null}(\mathscr N)$.
\end{enumerate}
\end{proposition}

\begin{proof}
(i) The map is well defined: $e^\alpha\ell$ is a future-pointing section of $\ker h^\flat$, and
\[
e^{-\alpha}(k+\xi)(e^\alpha\ell)=k(\ell)+\xi(\ell)=1
\]
since any horizontal one-form $\xi\in\Omega^1_h(\mathscr N)$ annihilates $\ell$, and the fact that it defines a right action is straightforward.

To check that the action is free we observe that if $(e^\alpha\ell,e^{-\alpha}(k+\xi))=(\ell,k)$, then $e^\alpha=1$, since $\ell$ vanishes nowhere, and then $\xi=0$.

Now, any element of $\ker h^\flat$ must be $\ell'=f\ell$ for a nowhere vanishing smooth function $f$. Both fields point into $\mathscr N$ along $\Cm$, so $f>0$ on $\Cm$, and hence $f>0$ everywhere because $\mathscr N$ is connected. Set $\alpha\doteq \log f$ and $\xi\doteq e^\alpha k'-k$. Then
\[
\xi(\ell)=k'(e^\alpha\ell)-k(\ell)=k'(\ell')-1=0,
\]
so that $(\alpha,\xi)\in\Gs_h$, and $(\ell,k)\triangleleft(\alpha,\xi)=(\ell',k')$.

(ii) The transformed fields satisfy the defining relations of $\K$:
\[
h(e^\alpha\ell)=0,\qquad e^{-\alpha}(k+\xi)(e^\alpha\ell)=1, \qquad \pi^{(\alpha,\xi)}(\ell)=0
\]
since $\Theta_a{}^b\ell^a=0$, $\xi(\ell)=0$ and $q_a{}^b\ell^a=0$.

For the composition, let $\varphi'=\varphi^{g_1}$. Then $k''=e^{-\alpha_2}(e^{-\alpha_1}(k+\xi_1)+\xi_2)=e^{-(\alpha_1+\alpha_2)}(k+\xi_1+e^{\alpha_1}\xi_2)$, and $\kappa''=e^{\alpha_1+\alpha_2}(\kappa+\Lie_\ell(\alpha_1+\alpha_2))$. For $\pi$ we use $\Theta'_{ab}=e^{\alpha_1}\Theta_{ab}$, $h'^{ab}=h^{ab}$ modulo terms proportional to $\ell$, $q'_a{}^b=q_a{}^b-\xi_{1a}\ell^b$ and ${\Lie_{\ell'}\alpha_2}=e^{\alpha_1}{\Lie_\ell\alpha_2}$, to find
\begin{align*}
\pi''&=\pi+\Theta\cdot\xi_1-\kappa\xi_1+q\cdot\dd\alpha_1-\xi_1{\Lie_\ell\alpha_1}+e^{\alpha_1}\Theta\cdot\xi_2\\
&-e^{\alpha_1}(\kappa+{\Lie_\ell\alpha_1})\xi_2+q\cdot\dd\alpha_2-\xi_1{\Lie_\ell\alpha_2}-e^{\alpha_1}\xi_2{\Lie_\ell\alpha_2},
\end{align*}
which coincides with $\pi^{g_1\cdot g_2}$ since $g_1\cdot g_2=(\alpha_1+\alpha_2,\xi_1+e^{\alpha_1}\xi_2)$. The infinitesimal formulas follow by differentiation.

Since the action preserves $h$ and acts on the components $(\ell,k)$ as in (i), it is free by (i). Given $\varphi\in\K_h$, let $g\in\Gs_h$ be the unique element with $(\ell,k)\triangleleft g=(\ell_0,k_0)$, which exists by (i). Then $\varphi^g$ lies in the given subset. If $\varphi^{g'}$ also does, then $(\ell,k)\triangleleft g'=(\ell_0,k_0)$, and $g'=g$ by freeness.

(iii) The form $g_0$ restricts to a positive definite metric on the line bundle $\ker h^\flat$, so $\ell_h$ is well defined and nowhere vanishing, and $k_h(\ell_h)=g_0(\ell_h,\ell_h)=1$. The last statement then follows from (i).
\end{proof}

\begin{remark}[The Lie groupoid of Carrollian shifts]
It is easy to gather that $\mathsf{Null}(\mathscr N)$ is an open subset of a Fr\'echet manifold. Pointwise, $\ell_h$ and $k_h$ are smooth (indeed algebraic) functions of $h$, and using standard results on manifolds of sections \cite{Hamilton1982,KrieglMichor1997}, one can show that the groups $\Gs_h$ form a smooth, locally trivial bundle of Lie groups $\Gs\to\mathsf{Null}(\mathscr N)$, and that $h\mapsto(\ell_h,k_h)$ is a smooth global section of the corresponding principal $\Gs$-bundle of Carrollian structures. Hence, the fact that the null direction $\ker h^\flat$ varies with the null metric, and thus the condition $\iota_\ell\xi=0$ is field dependent, tells us that the global object encoding the above torsor structure is the \emph{Fr\'echet Lie groupoid}
\[
\Gs\ltimes\K \rightrightarrows \K, \qquad \Gs\ltimes\K\doteq \K\times_{\mathsf{Null}(\mathscr{N})}\Gs ,
\]
whose arrows are the pairs $(\varphi,g)$ with $g\in\Gs_{\mathrm{pr}(\varphi)}$, with source and target maps
\[
s(\varphi,g) = \varphi, \qquad t(\varphi,g) = \varphi^g.
\]
Its Lie algebroid is
\[
\mathcal A\doteq \K\times_{\mathsf{Null}(\mathscr{N})}\gs_\bullet=\mathrm{pr}^*\gs_\bullet ,
\]
where $\gs_\bullet\to\mathsf{Null}(\mathscr N)$ denotes the bundle of Lie algebras with fibres $\gs_h$.
We will discuss this interpretation in greater detail in Section \ref{sec:groupoids}.
\end{remark}

\begin{lemma}\label{lem:transformations}
Under $\varphi\mapsto\varphi^{(\alpha,\xi)}$, with $\xi^a\doteq h^{ab}\xi_b$ and $|\xi|^2\doteq \xi_a\xi^a$, the derived quantities transform as
\begin{gather*}
\theta\mapsto e^\alpha\theta,\quad
\sigma_{ab}\mapsto e^\alpha\sigma_{ab},\quad
\mu\mapsto e^\alpha(\mu+{\Lie_\ell\alpha}),\quad
\epN\mapsto e^{-\alpha}\epN,\quad
\epC\mapsto\epC,\\
h^{ab}\mapsto h^{ab}-2\xi^{(a}\ell^{b)}+|\xi|^2\ell^a\ell^b,\quad
q_a{}^b\mapsto q_a{}^b-\xi_a\ell^b,\quad
b\mapsto b+q\cdot\dd\alpha+e^{\alpha}\Lie_\ell(e^{-\alpha}\xi),\\
\Tc_a{}^b\mapsto e^\alpha\big(\Tc_a{}^b+\pp_a\alpha\,\ell^b-\delta_a{}^b{\Lie_\ell\alpha}\big).
\end{gather*}
In particular $\Tc_a{}^b$ is invariant under shifts, and $\ell^a\mapsto e^\alpha\ell^a$ implies that the ruling, the expansion- and shear-free condition, and the horizontal forms are invariant.
\end{lemma}
\begin{proof}
Most formulas are immediate. For $h^{ab}$, one checks the defining relations Equation \eqref{hupper} with $q'_a{}^c=\delta_a{}^c-(k+\xi)_a\ell^c$. For $b$, use $\Lie_{e^\alpha\ell}(e^{-\alpha}\omega)=-{\Lie_\ell\alpha}\omega+\Lie_\ell\omega+\omega(\ell)\dd\alpha$ with $\omega=k+\xi$. For $\Tc$, the infinitesimal version $\boldsymbol{\rho}(\Tc_a{}^b)=\alpha\Tc_a{}^b+\pp_a\alpha\,\ell^b-\delta_a{}^b{\Lie_\ell\alpha}$ is derived in Appendix~\ref{app:constraints}; it is independent of $\xi$ and integrates to the stated formula.
\end{proof}

\subsection{The kernel of the presymplectic form}\label{sec:kernel}

The following transformation law is the key identity of this section. We state it for \emph{field-dependent} group elements $g:\K\to\Gs$, $\varphi\mapsto g(\varphi)\in\Gs_{h(\varphi)}$, and write $\check g(\varphi)\doteq \varphi^{g(\varphi)}$. The proof is given in Appendix~\ref{app:dressing}.

\begin{proposition}[Transformation of the potential]\label{prop:dressing}
Let $g=(\alpha,\xi):\K\to\Gs$ be smooth. Then
\begin{equation}\label{eq:theta-dressing}
\check g^*\vartheta = \vartheta + \oint_{\partial\mathscr N}\epC\,\delta\alpha - \delta\int_{\mathscr N}\epN\,{\Lie_\ell\alpha},
\qquad\text{hence}\qquad
\check g^*\Omega = \Omega + \oint_{\partial\mathscr N}\delta\epC\wedge\delta\alpha .
\end{equation}
In particular, $\vartheta$ is invariant under field-dependent shifts.
\end{proposition}

Note that, for field-independent $g$, Equation \eqref{eq:theta-dressing} gives $\check g^*\Omega=\Omega$; differentiating along $g_s=\exp(s\zeta)$, $\zeta=(\alpha,\xi)$, and using $\II_{\rho(\zeta)}\vartheta=\int_{\mathscr N}\epN\theta\alpha$ (by Equation \eqref{eq:null-vartheta-constrained} and Equation \eqref{eq:infinitesimal-action}) together with $\epN({\Lie_\ell\alpha}+\theta\alpha)=\dd(\epC\alpha)$, we obtain:

\begin{corollary}\label{cor:boostcharge}
For all $\zeta=(\alpha,\xi)\in\gs_h$,
\[
\LL_{\rho(\zeta)}\vartheta=-\delta\int_{\mathscr N}\epN{\Lie_\ell\alpha},\qquad
\II_{\rho(\zeta)}\Omega = -\delta\oint_{\partial\mathscr N}\epC\,\alpha .
\]
Thus $\rho(\gs_0)\subset\ker\Omega$, and the corner Carrollian boosts are Hamiltonian with momentum map the area element generates boosts  at the corners.
\end{corollary}

That shifts of the Ehresmann connection are pure gauge was also shown in \cite{CiambelliFreidelLeigh2026}, where they are (unfortunately confusingly) called Carroll boosts. The converse to the inclusion $\rho(\gs_0)\subset\ker\Omega$ of Corollary~\ref{cor:boostcharge} is the content of the main result of this section, a proof of which is given in Appendix~\ref{app:kernel}.

\begin{theorem}[Kernel of $\Omega$]\label{thm:kernel}
Under Assumption~\ref{ass:topology}, for every $\varphi\in\K$,
\[
\ker\Omega_\varphi=\rho_\varphi(\gs_0) \equiv\{\rho_\varphi(\alpha,\xi)\ :\ (\alpha,\xi)\in\gs_{h(\varphi)},\ \alpha|_{\partial\mathscr N}=0\}.
\]
Equivalently, $\X\in T_\varphi\K$ is in the kernel of $\Omega$ if and only if
\begin{equation} \label{kernel conditions}
\begin{aligned}
&\beta^a(\X)=0,
\qquad
\gamma_{ab}(\X)=0
&& \text{in }\mathscr N,
\\
&q_a{}^b\X(\pi_b)
=
\left(\Theta_a{}^b-\kappa q_a{}^b\right)\rho_b(\X)
+
q_a{}^b\pp_b
\bigl(A(\X)\bigr)
&& \text{in }\mathscr N,
\\
&\X(\kappa)
=
(\mathcal \Lie_\ell +\kappa)
\bigl(A(\X)\bigr)
&& \text{in }\mathscr N,
\\
&A(\X)\big|_{\partial\mathscr N}=0
&& \text{on }\partial\mathscr N.
\end{aligned}
\end{equation}
In particular $\X(h)=0$ and $\X(\ell)=A(\X)\ell$, while $\rho_a(\X)$ is unrestricted, and $A(\X)$ is unrestricted in the bulk.
\end{theorem}

\begin{remark}[$k$ is \emph{almost} pure gauge]
Since $\X(k_a)=-A(\X)k_a+\rho_a(\X)$, but its $A(\X)$ component is arbitrary \emph{only} in the bulk, the Ehresmann connection is pure gauge along all (horizontal) $\rho$ directions, but it is pure gauge \emph{only in the bulk} concerning vertical directions spanned by $A$. The boost component at the corners becomes a degree of freedom in $\mathcal{P}$. A variation of $k$ along the kernel must be accompanied by the corresponding variations of $\pi$ and $\kappa$, which therefore do not individually descend to the KT symplectic space $\mathcal{P}$. Notice also that the kernel is insensitive to the extrinsic datum $\Xi_{ab}$, which does not appear even in the presymplectic space $\K$.
\end{remark}

\subsection{Integrating the kernel flow}\label{sec:kernelflow}

Since the kernel distribution is the image of the infinitesimal action $\rho$ of $\gs_0$, its leaves are the orbits of $\Gs_0$. It is nevertheless instructive to integrate directly the flow of a kernel vector field, since this shows how the group structure of Definition~\ref{def:Gshift} emerges. We denote $\X_A\equiv A(\X)$ and $\X_{\rho,a}\equiv\rho_a(\X)$.

\parhead{Boosts.} Let $\X_{\rho,a}=0$. The kernel conditions read
\begin{align*}
\partial_\tau k_a=-\X_A k_a,\quad
\partial_\tau\ell^a=\X_A \ell^a,\quad
\partial_\tau\kappa  = (\mathcal{L}_\ell+ \kappa) \X_A ,\quad
q_a{}^b\partial_\tau\pi_b = q_a{}^b\pp_b\X_A .
\end{align*}
Let $\alpha(\tau)=\int_{0}^\tau \X_A (\tau')\dd\tau'$, so that $\partial_\tau \alpha=\X_A$ and $\alpha(0)=0$. The first two equations are integrated by the factors $e^{\pm\alpha}$: $\partial_\tau(e^{\alpha} k_a)=0=\partial_\tau(e^{-\alpha}\ell^a)$, whence
\begin{align}
    \ell^a(\tau)=e^{\alpha(\tau)}\ell^a_0,\qquad
    k_a(\tau)=e^{-\alpha(\tau)}k_{0,a}.\label{ell-presymp-flow}
\end{align}
For $\kappa$, $\partial_\tau\kappa=(e^\alpha\ell_0[\cdot]+\kappa)\partial_\tau\alpha$; multiplying by $e^{-\alpha}$ gives $\partial_\tau(e^{-\alpha}\kappa)=\partial_\tau(\ell_0[\alpha])$, whence
\begin{equation}
    \kappa=e^\alpha\big(\kappa_0+\ell_0[\alpha]\big).\label{kappa-presymp-flow}
\end{equation}
For $\pi$, we notice that the projector $q_a{}^b=\delta_a{}^b-e^{-\alpha}k_{0,a}e^\alpha\ell_0^b=q_{0,a}{}^b$ is preserved along the flow, so that $q_a{}^b\partial_\tau\pi_b=\partial_\tau(q_a{}^b\pi_b)=\partial_\tau\pi_a$ and
\begin{equation}
\pi_a=\pi_{0,a}+q_{0,a}{}^b\pp_b\alpha .
\end{equation}

\parhead{Shifts.} Let $\X_A=0$ and $\zeta_a(\tau)=\int_{0}^\tau \X_{\rho,a}(\tau')\dd\tau'$. Then $\ell,\kappa,\Theta_{ab}$ are invariant and $k_a=k_{0,a}+\zeta_a$. Along the flow $q_a{}^b=q_{0,a}{}^b-\zeta_a\ell^b$ and $\Theta_a{}^b=\Theta_{0,a}{}^b-\zeta^c\Theta_{ac}\ell^b$, so that, $\zeta$ and $\dot\zeta$ being horizontal, the flow equation becomes $q_a{}^b\partial_\tau\pi_b=(\Theta_{0,a}{}^b-\kappa q_{0,a}{}^b)\dot\zeta_b$. Its left-hand side equals $\partial_\tau(q_a{}^b\pi_b)+\dot\zeta_a\ell^b\pi_b=\partial_\tau\pi_a$, whence
\begin{equation}
\pi_a=\pi_{0,a}+\big(\Theta_{0,a}{}^b-\kappa q_{0,a}{}^b\big)\zeta_b .
\end{equation}

\parhead{General flow.} For a general kernel vector field, introduce the \emph{boosted shift}
\begin{equation}
    \xi_a(\tau)=\int_{0}^\tau e^{\alpha(\tau')}\X_{\rho,a}(\tau')\dd\tau',
\end{equation} which stays horizontal along the flow since $\partial_\tau(q_a{}^b\xi_b)=e^\alpha q_a{}^b\X_{\rho,b}-\xi_a\ell^b\X_{\rho,b}=\dot\xi_a$. A computation along the lines of the two previous ones shows that the flow takes $\varphi_0$ to $\varphi_0^{(\alpha,\xi)}$, with $(\alpha,\xi)$ as above and the action Equation \eqref{eq:shift-action}. The term $-\xi\,\ell_0[\alpha]$ in the transformation of $\pi$ appears only for combined flows.

The decomposition $\X(k_a)=-\X_Ak_a+\X_{\rho,a}$ depends on the point of field space, which in turn depends on the trajectory. This non-linearity is resolved as follows. Since
\[
\dot\alpha=\X_A=-\ell^a\X(k_a)=-e^\alpha\ell_0^a\X(k_a),\qquad
\dot\xi_a=e^\alpha q_{a}{}^b\X(k_b)=e^\alpha q_{0,a}{}^b\X(k_b)+\xi_a\dot\alpha,
\]
the hatted shift $\hat\xi_a\doteq e^{-\alpha}\xi_a$ satisfies
\[
\frac{\dd}{\dd\tau}\begin{pmatrix} e^{-\alpha}\\ \hat\xi_a\end{pmatrix}=\begin{pmatrix} \ell_0^a\X(k_a)\\ q_{0,a}{}^b\X(k_b)\end{pmatrix}
\quad\iff\quad
\frac{\dd}{\dd\tau}\big(e^{-\alpha}k_{0,a}+\hat\xi_a\big)=\X(k_a),
\]
which is of course nothing but $\tfrac{\dd}{\dd\tau}k=\X(k)$. For a kernel vector field whose $k$-component $\X(k)$ is constant on field space, this integrates to
\begin{align}
\label{eq:alpha,xi=X}
\hat \xi_a(\tau) = \tau\, q_{0,a}{}^b \X(k_b)
\quad\text{and}\quad
e^{-\alpha(\tau)} = 1 + \tau\,\ell_0^a\X(k_a),
\end{align}
i.e.\ $k(\tau)=k_0+\tau\X(k)$ is a straight line, valid as long as $1+\tau\ell_0^a\X(k_a)>0$. To reach from $\varphi_0$ a configuration $\varphi_0^{(\alpha,\xi)}$ with prescribed $(\alpha,\xi)$ it thus suffices to flow for unit time along the field-space-constant vector field with $\X(k)=e^{-\alpha}k_0+\hat\xi-k_0$; this is in the kernel if and only if $\alpha|_{\partial\mathscr N}=0$.

\subsection{Gauge fixing boosts and shifts: dressing time and flat Ehresmann connection}\label{sec:gaugefixing}

We now construct a global slice for the action of the full group $\Gs$ (not only $\Gs_0$). Recall $\mu=\kappa+\tfrac12\theta$ and $b=\Lie_\ell k$. For $\varphi\in\K$, we write $\int_{[\ell]}k\in C^\infty(\mathscr S)$ for the function whose value at $y\in\mathscr S$ is the integral of $k$ along the fibre $\mathscr p^{-1}(y)$, from $\Cm$ to $\Cp$. It depends on $\ell$ only through its direction $[\ell]$, i.e.\ through the ruling and its orientation, since the integral of a $1$-form along an oriented curve does not depend on the parametrisation. It is positive, since $k(\ell)=1$.

\begin{proposition}[Gauge fixing]\label{prop:gaugefixing}
For every $\varphi\in\K$ there is a unique $V(\varphi)=(\alpha,\xi)\in\Gs_{h(\varphi)}$ such that $\varphi_1\doteq \varphi^{V(\varphi)}$ satisfies
\begin{align}
\label{eq:def-alphaxi}
\begin{cases}
\mu_1=0, \\ \int_{[\ell]} k_1=1 ,
\end{cases}
\qquad\text{and}\qquad
\begin{cases}
b_1=0,\\
\iota_{\Cm}^* k_1 =0 .
\end{cases}
\end{align}
The map $V:\K\to\Gs$ is smooth and satisfies $V(\varphi^g)=g^{-1}\cdot V(\varphi)$ for all $g\in\Gs$, as well as $V(\psi^*\varphi)=\psi^*V(\varphi)$ for every diffeomorphism $\psi$ of $\mathscr N$ preserving $\Cm$ and $\Cp$.
\end{proposition}
\begin{proof}
By Lemma~\ref{lem:transformations}, $\mu_1=e^\alpha(\mu+{\Lie_\ell\alpha})$ and $\int_{[\ell]}k_1=\int_{[\ell]}e^{-\alpha}k$, since $\xi(\ell)=0$ and $\ell_1\propto\ell$. Thus the first system involves only $\alpha$: the equation ${\Lie_\ell\alpha}=-\mu$ determines $\alpha$ along each generator up to an additive function $c$ constant along the generators, and $\int_{[\ell]}e^{-\alpha}k=e^{-c}\int_{[\ell]}e^{-\alpha_p}k$, for a particular solution $\alpha_p$, fixes $c$ uniquely because the integral is positive. Given $\alpha$, the second system reads
\[
0=b_1=b+q\cdot\dd\alpha+e^\alpha\Lie_\ell\hat\xi,\qquad
0=\iota_{\Cm}^*(e^{-\alpha}k+\hat\xi),\qquad \hat\xi\doteq e^{-\alpha}\xi,
\]
a linear transport equation along the generators (whose right-hand side is horizontal) with initial condition on $\Cm$; together with $\iota_\ell\hat\xi=0$, the initial condition determines $\hat\xi|_{\Cm}$, since $T\mathscr N|_{\Cm}=\mathrm{span}(\ell)\oplus T\Cm$. This proves existence and uniqueness. For $g\in\Gs$, $(\varphi^g)^{g^{-1}V(\varphi)}=\varphi^{V(\varphi)}$ satisfies the conditions, hence $V(\varphi^g)=g^{-1}V(\varphi)$ by uniqueness. The conditions are diffeomorphism covariant for diffeomorphisms preserving $\Cm$ and $\Cp$ (they map generators to generators), whence the last claim.
\end{proof}

\begin{lemma}\label{lem:K0}
If $\varphi_1$ satisfies Equation \eqref{eq:def-alphaxi}, then the curvature vanishes, $\Fk[k_1]=0$, and there is a unique function $\mathcal U$ on $\mathscr N$ such that
\begin{equation}\label{eq:K0}
\kappa_1 = -\frac12 \theta_1,\qquad k_1 = \dd\mathcal U,\qquad \mathcal U|_{\Cm}=0,\quad \mathcal U|_{\Cp}=1,\quad \ell_1[\mathcal U]=1 .
\end{equation}
Conversely, Equation \eqref{eq:K0} implies Equation \eqref{eq:def-alphaxi}.
\end{lemma}
\begin{proof}
Since $b_1=0$, $\Fk[k_1]=\dd k_1$ and $\Lie_{\ell_1}\Fk[k_1]=\dd b_1=0$. Moreover $\iota^*_{\Cm}\Fk[k_1]=\dd\iota^*_{\Cm}k_1=0$, and since $\Fk[k_1]$ is horizontal and $\Cm$ is transverse to $\ell_1$, this means $\Fk[k_1]|_{\Cm}=0$. As every generator meets $\Cm$, $\Fk[k_1]=\dd k_1=0$, and since $H^1(\mathscr N)=0$, $k_1=\dd\mathcal U$. Since $\iota^*_{\Cm}k_1=0$ and $\Cm$ is connected, $\mathcal U$ is constant on $\Cm$, and we fix this constant to zero. Then $\ell_1[\mathcal U]=k_1(\ell_1)=1$ and $1=\int_{[\ell]}\dd\mathcal U=\mathcal U|_{\Cp}-\mathcal U|_{\Cm}$. The converse is immediate.
\end{proof}

In other words, at the end of the flow we find ourselves on the submanifold
\begin{equation}\label{eq:Kz}
\Kz \doteq  \{ \varphi \in \K \ : \ \text{Equation } \eqref{eq:K0} \text{ holds for some }\mathcal U\},
\end{equation}
which is a global slice for the action of $\Gs$ on $\K$, and the dressing map $\check V:\K\to\Kz$, $\varphi\mapsto\varphi^{V(\varphi)}$, is $\Gs$-invariant: $\check V(\varphi^g)=\varphi^{g\cdot g^{-1}\cdot V(\varphi)}=\check V(\varphi)$. Note that on $\Kz$ the function $\mathcal U$ is determined by $\ell$ (it is the flow parameter of $\ell$ starting at $\Cm$, $\ell[\mathcal U]=1$; it need not be an affine parameter of the ambient null geodesics, since $\kappa=-\tfrac12\theta$ in general does not vanish), $k=\dd\mathcal U$ and $\kappa=-\tfrac12\theta$; the only constraint on $\ell$ is that its flow maps $\Cm$ to $\Cp$ in unit time. Hence $\Kz$ is parametrised by $(h_{ab},\ell^a,\pi_a)$ subject to this condition. In coordinates adapted to $\Cm$, $\Kz$ has $8$ local degrees of freedom $(q_{AB},U^A,\mathcal U,\pi_A)$, with $\mathcal U$ replacing $\alpha$.

\begin{remark}[Dressing time]
In the gauge $\mu=0$ the horizontal stress tensor reduces to the shear, $\tau_a{}^b=\sigma_a{}^b$, which simplifies several formulas below. The condition $\mu=0$ is the ``dressing time'' condition of \cite{ciambelli2023nullraychaudhuricanonicalstructure} (see also \cite{CiambelliFreidelLeigh2026}). At this stage it is a condition on the boost frame of $\ell$ rather than on a choice of time function; together with $k=\dd\mathcal U$ and $\ell[\mathcal U]=1$, however, it singles out the null time $\mathcal U$. In this gauge, the Raychaudhuri constraint becomes a null-time evolution equation for $\kappa=-\tfrac12\theta$, in harmony with the Damour constraint, which is a null-time evolution of $\pi_a=q_a{}^b\omega_b$.
\end{remark}

\begin{remark}[Locality]
The conditions Equation \eqref{eq:def-alphaxi} are local in the directions tangent to the cuts but non-local along the generators. Therefore the dressed fields $\check V(\varphi)$ are not local functionals of $\varphi$. They are, however, covariant under diffeomorphisms preserving $\Cm$ and $\Cp$ (Proposition~\ref{prop:gaugefixing}), and in particular under the diffeomorphisms tangent to $\partial\mathscr N$ considered in Section~\ref{sec:constraints}: e.g.\ $\mathcal U|_{\Cm}=0$ and $\mathcal U|_{\Cp}=1$ are invariant under such diffeomorphisms.
\end{remark}

\subsection{The dressing field and the KT symplectic space}\label{sec:KTspace}
A convenient way to describe quotients is through the \emph{dressing field method} \cite{Riello_Schiavina_null} (see also \cite{AttardFrancoisLazzariniMasson2018,BerghoferFrancois2024}). Suppose $\mathcal{H}$ is acting on a space $\mathcal{F}$. If $V:\mathcal F\to\mathcal H$ satisfies $V(\phi^h)=h^{-1}.V(\phi)$, then it is called a dressing field. The associated \emph{dressing map} $\check V:\phi\mapsto\phi^{V(\phi)}$ is $\mathcal H$-invariant, and its image is a global slice for the action. More generally, for any $h:\mathcal F\to\mathcal H$ we write $\check h:\phi\mapsto\phi^{h(\phi)}$.

The map $V:\K\to\Gs$ of Proposition~\ref{prop:gaugefixing} is a \emph{dressing field} for the boost--shift symmetry in the sense of \cite{Riello_Schiavina_null}, i.e.\ $V(\varphi^g)=g^{-1}\cdot V(\varphi)$, so that the dressing map $\check V$ is $\Gs$-invariant. However, only $\Gs_0$ is generated by the kernel of $\Omega$, and $V$ also fixes the boosts  at the corners. As in \cite[Sec.~5]{Riello_Schiavina_null}, this is accounted for by retaining the corner values of the dressing field as additional degrees of freedom.

\begin{theorem}[KT symplectic space]\label{thm:KTspace}
Let $V=(\alpha_V,\xi_V)$ be the dressing field of Proposition~\ref{prop:gaugefixing} and $\iota_0:\Kz\hookrightarrow\K$ the inclusion. Define
\[
\Ps\doteq \Kz\times C^\infty(\partial\mathscr N),\qquad
\pi_\Ps:\K\to\Ps,\quad \varphi\mapsto\big(\check V(\varphi),\ a(\varphi)\big),\quad a(\varphi)\doteq \alpha_V(\varphi)|_{\partial\mathscr N}.
\]
Then $\pi_\Ps$ is a surjective submersion whose fibres are the orbits of $\Gs_0$, i.e.\ the leaves of $\ker\Omega$, and
\begin{equation}\label{eq:OmegaP}
\Omega=\pi_\Ps^*\Omega_\Ps,\qquad
\Omega_\Ps \doteq  \iota_0^*\Omega - \oint_{\partial\mathscr N}\delta\epC\wedge\delta a .
\end{equation}
Hence $(\Ps,\Omega_\Ps)$ is (a model of) the KT symplectic space $\K/\ker\Omega$.
\end{theorem}
\begin{proof}
If $\varphi'=\varphi^g$ with $g\in\Gs_0$, then $\check V(\varphi')=\check V(\varphi)$ and $\alpha_V(\varphi')=\alpha_V(\varphi)-\alpha_g$, so that $a(\varphi')=a(\varphi)$. Conversely, if $\pi_\Ps(\varphi)=\pi_\Ps(\varphi')$, then $h(\varphi)=h(\varphi')$, $\varphi'=\varphi^{V(\varphi)\cdot V(\varphi')^{-1}}$, and the boost component of $V(\varphi)\cdot V(\varphi')^{-1}$ is $\alpha_V(\varphi)-\alpha_V(\varphi')$, which vanishes at $\partial\mathscr N$.

To prove surjectivity of $\pi_\mathcal{P}$, we observe that given any $(\hat\varphi,a)$, we can define $\tilde a$ to be any extension of $a$ to $\mathscr N$, so that $\varphi\doteq \hat\varphi^{(-\tilde a,0)}$ satisfies $V(\varphi)=(\tilde a,0)$ and $\pi_\Ps(\varphi)=(\hat\varphi,a)$. Finally, applying Proposition~\ref{prop:dressing} to $g=V$ gives $\check V^*\Omega=\Omega+\oint\delta\epC\wedge\delta\alpha_V$. Since $\check V=\iota_0\circ\mathrm{pr}_1\circ\pi_\Ps$ and $\epC$ is $\Gs$-invariant (Lemma~\ref{lem:transformations}), this is Equation \eqref{eq:OmegaP}.
\end{proof}

The quotient group $\Gs/\Gs_0\simeq C^\infty(\partial\mathscr N)$ of \emph{corner Carrollian boosts} acts on $\Ps$: by Proposition~\ref{prop:gaugefixing}, $\pi_\Ps(\varphi^g)=(\hat\varphi,a-\alpha_g|_{\partial\mathscr N})$. Hence $c\in C^\infty(\partial\mathscr N)$ acts by $a\mapsto a-c$ at fixed $\hat\varphi$, and
\begin{equation}\label{eq:cornerboost-mm}
\II_{\rho_\Ps(c)}\Omega_\Ps = -\delta\oint_{\partial\mathscr N}\epC\, c ,
\end{equation}
in agreement with Corollary~\ref{cor:boostcharge}: the corner Carrollian boosts are generated by the area forms of the corners. This is evident in $\Ps$, where they act by translations of the edge mode $a$. Since the conditions defining $V$ are geometric, $a$ inherits an action of diffeomorphisms preserving $\Cm$ and $\Cp$ as a scalar supported on $\partial\mathscr N$ (Section~\ref{sec:diffeosP}).

On $\Kz$, $\mathcal U$ is a function of the fields, determined by $\ell$, with $\delta\mathcal U|_{\partial\mathscr N}=0$. Differentiating $k=\dd\mathcal U$ and $\ell[\mathcal U]=1$ gives
\begin{equation}\label{eq:ArhoK0}
A=-\ell[\delta\mathcal U],\qquad \rho_a=q_a{}^b\pp_b\delta\mathcal U,
\end{equation}
which do not vanish in general. Moreover $\mu=0$ and $b=0$, so that $\Dc_a\beta^b=q_a{}^cq_d{}^bD_c\beta^d$.

\begin{proposition}\label{prop:OmegaK0}
Let $\iota_{\Kz}\colon \Kz \to \K$ be the submanifold immersion, then
\begin{align}
\iota_{\Kz}^*\vartheta &= \int_{\mathscr N}\epN\Big(\tfrac12\sigma^{ab}\delta h_{ab}-\pi_a\beta^a+\theta A\Big),\label{eq:thetaK0}\\
\iota_{\Kz}^*\Omega &= \Omega^{[2]} -\int_{\mathscr N}\epN\Big(\delta\pi_a+\tfrac12\gamma\pi_a-\sigma_a{}^b\rho_b-\theta\rho_a\Big)\wedge\beta^a\notag\\
&\quad+\tfrac12\int_{\mathscr N}\epN\Big(\Lie_\ell A\wedge\gamma+2\,\pp_aA\wedge\beta^a\Big)
+\oint_{\partial\mathscr N}\delta\epC\wedge A,\label{eq:OmegaK0}
\end{align}
with $A$ and $\rho$ as in Equation \eqref{eq:ArhoK0}, and
\[
\Omega^{[2]} = \frac14\int_\mathscr{N} \varepsilon_\mathscr{N}  \left(\mathcal{L}_\ell \ogamma_{a}{}^b  + \gamma \sigma_a{}^b + 2(\Dc_a\beta^b)^{TF} \right) \wedge \ogamma_b{}^a
\]
as in Proposition~\ref{prop:Omega}.
\end{proposition}
\begin{proof}
\eqref{eq:thetaK0} follows from Equation \eqref{eq:null-vartheta-constrained} with $\mu=0$ and $\sigma^{ab}\delta h_{ab}=\sigma^{ab}\gamma_{ab}$. For Equation \eqref{eq:OmegaK0}, on $\Kz$ we have $\delta\kappa=-\tfrac12\delta\theta=-\tfrac12(\tfrac12\Lie_\ell\gamma+A\theta+\Dc_a\beta^a)$ by Equation \eqref{eq:deltaTheta}, so that $4\delta\kappa+\Lie_\ell\gamma+2\Dc_a\beta^a=-2\theta A$ and
\[
\Omega^{[0,\mathrm I]}=\tfrac14\int_{\mathscr N}\epN\,\theta A\wedge\gamma .
\]
Adding the term $\tfrac12\int\epN(\Lie_\ell-\tfrac12\theta)A\wedge\gamma$ of Equation \eqref{eq:Omega0II-bis} gives $\tfrac12\int\epN\Lie_\ell A\wedge\gamma$. Finally, $-\Theta_a{}^b\rho_b+\kappa\rho_a=-\sigma_a{}^b\rho_b-\theta\rho_a$ when $\kappa=-\tfrac12\theta$.
\end{proof}

\begin{remark}[Counting]
In coordinates (Equation \eqref{eq:coords} of Appendix \ref{app:reference}), we went from $11$ local degrees of freedom
\begin{equation}
    (q_{AB},U^A,V_A,\alpha,\kappa,\pi_A)
\end{equation}
on $\K$, to $8$ local degrees of freedom
\begin{equation}
    (q_{AB},U^A,\mathcal U,\pi_A)
\end{equation}
on $\Kz$, plus the corner degrees of freedom $a^\pm$. Indeed, $\iota_0^*\Omega$ contains $2(\ogamma)+4(\pi_A,\beta^A)+1(\gamma)+1(\delta\mathcal U)=8$ independent bulk field variations, consistently with its non-degeneracy. The three constraints of Section~\ref{sec:constraints} generate the three diffeomorphisms tangent to $\mathscr N$; they remove $6$ of these $8$, leaving $2$ local degrees of freedom, as for the Ashtekar--Streubel phase space at null infinity \cite{AshtekarStreubel1981}.
\end{remark}

\section{Canonical constraints and the diffeomorphism action}\label{sec:constraints}

All computations of this section are performed on the kinematical space $\K$, before any gauge fixing of the Ehresmann connection. A priori, gauge fixing $k$ would force us to consider only the diffeomorphisms that preserve the gauge condition. However, the equivariance results below show that the gauge fixing of Section~\ref{sec:gaugefixing} does not break the diffeomorphism symmetry, which descends to $\Ps$.

\subsection{Raychaudhuri and Damour constraints}

The vacuum Raychaudhuri and Damour constraints \cite{ciambelli2023nullraychaudhuricanonicalstructure,HopfmullerFreidel2018} on $\K$ are
\begin{align}
    \Ray &\doteq  \Lie_\ell\theta +\tfrac12 \theta^2 - \kappa\theta + \sigma_a{}^b\sigma_b{}^a
    = -\ell^a D_b \Tc_a{}^b, \label{raychaudhuri} \\
    \D_a
 &\doteq  q_a{}^b(\Lie_\ell+\theta)\pi_b
   -\theta b_a+q_a{}^cD_b\tau_c{}^b -\pi_b \tau_a{}^b
    = q_a{}^c D_b \Tc_c{}^b. \label{damour}
\end{align}
The second equalities are identities. For Equation \eqref{raychaudhuri}: $\ell^a\Tc_a{}^b=\kappa\ell^b-(\theta+\kappa)\ell^b=-\theta\ell^b$, and $\Tc_a{}^bD_b\ell^a=\Theta_a{}^b\Theta_b{}^a+\kappa^2-(\theta+\kappa)^2$, so that $\ell^aD_b\Tc_a{}^b=D_b(-\theta\ell^b)-\Tc_a{}^bD_b\ell^a=-\Ray$. For Equation \eqref{damour} one expands $D_b(\tau_c\ell^b)$ using Equation \eqref{Dlk} and Equation \eqref{divell}. These are the projections of the ambient Ricci tensor, $\Ray=-R_{\ell\ell}$ and $\D_a\approx q_a{}^bR_{b\ell}$, and the vacuum Einstein equations imply
\begin{equation}
    \Ray \approx 0, \qquad \D_a \approx 0 .
\end{equation}
Equivalently, the covector
\[
C_a \doteq  D_b \Tc_a{}^b = - \Ray\, k_a + \D_a
\]
vanishes on-shell. Note that $\Ray$ only depends on $(h,\ell,\kappa)$, whereas $\D_a$ also depends on $k$ and $\pi$.

The local constraints are fields on $\mathscr{N}$, while their functional derivatives and Poisson brackets are distribution valued. We therefore work with the smeared constraint
\begin{align}\label{eq:smearedC}
    \C[\xi] \doteq  \int_\mathscr{N} \epN\, \xi^a C_a = -\int_\mathscr{N} \epN\, f\, \Ray + \int_\mathscr{N} \epN\, Y^a \D_a ,
    \qquad \xi^a = f\ell^a + Y^a,\quad k_aY^a = 0,
\end{align}
for a vector field $\xi$ on $\mathscr N$. The vertizontal decomposition of $\xi$ depends on the dynamical fields $\ell$ and $k$. We take $\xi$ to be field independent, $\delta\xi^a=0$, so that $f$ and $Y$ vary: writing $\eta^a\doteq q_b{}^a\delta Y^b$,
\[
\delta f = -fA+Y^a\rho_a,\qquad \eta^a=-f\beta^a,\qquad \delta Y^a=-\ell^aY^b\rho_b+\eta^a .
\]
The alternative convention, in which $f$ and $Y$ are field independent, is inconsistent on $\K$, since horizontality of $Y$ depends on the dynamical $k$; it becomes consistent only after $k$ has been fixed.

\subsection{Behaviour along the kernel}

\begin{proposition}\label{prop:constraints-kernel}
For every $\X\in\ker\Omega$,
\begin{gather*}
\X(\Ray)=2A(\X)\,\Ray,\qquad
\X(\D_a)=A(\X)\,\D_a+\rho_a(\X)\,\Ray,\\
\X(C_a)=A(\X)\,C_a,\qquad
\X(\epN C_a)=0 .
\end{gather*}
In particular, the kernel distribution is tangent to the constraint surface $\{\Ray=0=\D_a\}$, which is therefore a union of kernel leaves and descends to $\Ps$; and for field-independent $\xi$ the smeared constraint $\C[\xi]$ is constant along the kernel, hence a function on $\Ps$.
\end{proposition}

The proof, which involves the variation of the rigged connection along the kernel, is given in Appendix~\ref{app:constraints}, and it appeared in \cite{CiambelliFreidelLeigh2026} as well. Note that $\Ray$ and $\D_a$ are not separately invariant off-shell: along shifts, $\X(\D_a)$ contains $\rho_a\Ray$, so that the two constraints mix. Their variations vanish on the constraint surface, while the densitised covector $\epN C_a$ appearing in the Hamiltonian generator is invariant even off-shell. The field dependence of the split $\xi=f\ell+Y$ is responsible for the mixing. An alternative proof, based on the Hamiltonian flow equation, is given in Remark~\ref{rmk:altproof} below.

\subsection{Diffeomorphisms: Noether charges and equivariance}\label{sec:diffeos}

Let $\Diff_\parallel(\mathscr N)$ denote the group of orientation-preserving diffeomorphisms of $\mathscr N$ tangent to $\partial\mathscr N$ (i.e.\ preserving each of $\Cm$, $\Cp$), with Lie algebra $\diff_\parallel(\mathscr N)$ of vector fields tangent to $\partial\mathscr N$. It acts on $\K$ by pullback, with infinitesimal action $\rho(X)=\Lie_X$ on all fields:
\begin{equation}
    \rho(X) h_{ab}=X^cD_ch_{ab}+2h_{c(b}D_{a)}X^c,\qquad \rho(X) \ell^a=X^b D_b\ell^a-\ell^b D_bX^a,
\end{equation}
and similarly for $k,\kappa,\pi$, where we used that $D$ is torsion free. We say that $X$ is tangent to the corners: at $\partial\mathscr N$, $X$ is tangent to $\mathscr C^\pm$. With the gauge $k=\dd\mathcal U$ of Section~\ref{sec:gaugefixing}, being tangent to the corners is the same as being horizontal there.

\begin{proposition}[Noether charges]\label{prop:noether}
For every field-independent $X\in\diff_\parallel(\mathscr N)$,
\begin{equation}\label{eq:Hxi}
\LL_{\rho(X)}\vartheta=0,\qquad
\II_{\rho(X)}\vartheta=\oint_{\partial\mathscr N}\iota_{X\cdot\Tc}\,\epN-\C[X],
\end{equation}
where $(X\cdot\Tc)^a\doteq X^c\Tc_c{}^a$. Consequently, the action of $\Diff_\parallel(\mathscr N)$ on $(\K,\Omega)$ is Hamiltonian with equivariant momentum map
\begin{gather}\label{eq:JX}
\langle J,X\rangle \doteq  -\II_{\rho(X)}\vartheta = \C[X]-\oint_{\partial\mathscr N}\iota_{X\cdot\Tc}\,\epN ,\\
\II_{\rho(X)}\Omega=\delta\langle J,X\rangle,\qquad
\Omega(\rho(X),\rho(Y))=\langle J,[X,Y]\rangle .\notag
\end{gather}
If the cuts are $k$-horizontal, then on-shell $\langle J,X\rangle\approx-\oint_{\partial\mathscr N}\epC\,\pi_aX^a$.
\end{proposition}
\begin{proof}
The integrand of $\vartheta$ is a covariant function of the fields, and $\delta$ commutes with $\Lie_X$ for field-independent $X$; hence $\LL_{\rho(X)}\vartheta=\oint_{\partial\mathscr N}\iota_X(\cdots)$, which vanishes because $X$ is tangent to $\partial\mathscr N$ and the integrand is a top form. The computation of $\II_{\rho(X)}\vartheta$ is reported in Appendix~\ref{app:dif-gen}. The momentum map property and equivariance then follow from the general argument of Section~\ref{sec:reductionframework}. On-shell $\C[X]\approx0$; if the cut is $k$-horizontal, the pullback of $\iota_v\epN$ is $k(v)\epC$, and $k_a\Tc_c{}^aX^c=\tau_cX^c=\pi_cX^c$ since $k(X)=0$ at the corners.
\end{proof}

The bulk part of $J$ is thus the smeared constraint, while the flux of diffeomorphisms through the corner is given by the null Brown--York tensor contracted with the corner normal, i.e.\ (for horizontal cuts) by the \emph{angular momentum aspect} $\epC\pi_a$. This is self-consistent: the flux is the boundary value of the variable whose null evolution is described by the Damour constraint. Only the tangential components of $X$ at the corners appear in the flux, the transverse ones having to vanish there.

\begin{remark}[Field-dependent and non-tangent diffeomorphisms]
For general $X$, $\LL_{\rho(X)}\vartheta=\oint\iota_X(\epN(\tfrac12\tau^{ab}\delta h_{ab}-\tau_a\delta\ell^a))+H_{\delta X}$, where the last term is present only if $X$ is field dependent. Thus the simplest way to achieve integrability is to consider field-independent diffeomorphisms tangent to the corners. Field-dependent gauge parameters are naturally described by Lie algebroids, where momentum maps are generalised by momentum \emph{sections}, albeit with significant changes to the general theory \cite{Riello_Schiavina_general,BlohmannWeinstein,CiambelliLeigh2021,KlingerLeighPai2023}. For boosts, shifts and diffeomorphisms tangent to the corners, this is the content of Section~\ref{sec:groupoids}. It is possible that some of the diffeomorphisms discarded here also admit an interpretation in that framework.
\end{remark}

\begin{remark}[Alternative proof of Proposition~\ref{prop:constraints-kernel}]\label{rmk:altproof}
Let $X$ be compactly supported in the interior of $\mathscr N$ and $\X\in\ker\Omega$. Then $0=-\Omega(\X,\rho(X))=\Omega(\rho(X),\X)=\X(\langle J,X\rangle)=\X(\C[X])=\int\X(\epN C_a)X^a$, and since $X$ is arbitrary, $\X(\epN C_a)=0$. For $X$ tangent to the corners, the same argument applied to the corner term gives the consistency condition $\X(\oint\iota_{X\cdot\Tc}\epN)=0$. Indeed, using $\X(\epN)=-A(\X)\epN$ and $\X(\Tc_a{}^b)=A(\X)\Tc_a{}^b+\pp_aA(\X)\ell^b-\delta_a{}^b\ell[A(\X)]$,
\[
\X\big(\epN{}_{,b}\,\Tc_a{}^bX^a\big)=\epN{}_{,b}\big(X[A(\X)]\,\ell^b-\ell[A(\X)]\,X^b\big),
\]
whose pullback to $\partial\mathscr N$ equals $X[A(\X)]\epC$ (the second term vanishes since $X$ is tangent to the corner), which vanishes since $A(\X)|_{\partial\mathscr N}=0$ and $X$ is tangent to $\partial\mathscr N$. Note that we have not assumed that the cuts are $k$-horizontal.
\end{remark}

\begin{remark}[On-shell kernel]
Proving directly that the kernel of $\Omega$ restricted to the constraint surface is generated \emph{only} by the gauge transformations (boost--shifts and the diffeomorphisms trivial at the corners) is laborious, as it already is in Yang--Mills theory. It is equivalent to the weak non-degeneracy of the first-stage form of Equation~\eqref{eq:Omega1} (Remark~\ref{rmk:closedness}), which we prove in Proposition~\ref{prop:nondeg} by a direct computation along the generators.
\end{remark}

\subsection{Diffeomorphisms and corner Carrollian boosts on the KT space}\label{sec:diffeosP}

Since the gauge conditions of Equation \eqref{eq:def-alphaxi} are diffeomorphism covariant (Proposition~\ref{prop:gaugefixing}), applying a diffeomorphism and then reducing by the kernel is the same as first reducing and then applying the diffeomorphism. Concretely, $\Diff_\parallel(\mathscr N)$ acts on $\Ps=\Kz\times C^\infty(\partial\mathscr N)$ by $(\hat\varphi,a)\mapsto(\psi^*\hat\varphi,(\psi|_{\partial\mathscr N})^*a)$, and $\pi_\Ps$ is equivariant. Together with the corner Carrollian boosts, we obtain an action (on the KT phase space) of the semidirect product
\begin{gather*}
\mathcal G\doteq\Diff_\parallel(\mathscr N)\ltimes C^\infty(\partial\mathscr N),\qquad
\mathfrak g\doteq\diff_\parallel(\mathscr N)\ltimes C^\infty(\partial\mathscr N),\\
[(X,c),(Y,e)]=\big([X,Y],\ X[e]-Y[c]\big),
\end{gather*}
where diffeomorphisms act on corner boost parameters through their restriction to $\partial\mathscr N$. This is the gauge group $\mathcal G$ of Section~\ref{sec:reductionframework}; its normal subgroup $\mathcal G_\circ$ and its flux group $\mathcal G_\partial=\mathcal G/\mathcal G_\circ$ are identified in Sections~\ref{sec:firststage} and~\ref{sec:secondstage}.

\begin{theorem}[Momentum map on $\Ps$]\label{thm:fluxmap}
The action of $\mathcal G$ on $(\Ps,\Omega_\Ps)$ is Hamiltonian, with equivariant momentum map
\begin{equation}\label{eq:JP}
\langle J_\Ps,(X,c)\rangle = \C[X]-\oint_{\partial\mathscr N}\epC\Big((\pi_a-\pp_a a)X^a+c\Big),
\end{equation}
where all fields are the dressed ones, $\hat\varphi\in\Kz$. Equivalently, $\langle J_\Ps,(X,c)\rangle$ is the pullback of $\langle J,X\rangle-\oint\epC\,c$ along any section of $\pi_\Ps$.
\end{theorem}
\begin{proof}
For corner Carrollian boosts this is Equation \eqref{eq:cornerboost-mm}. For $X\in\diff_\parallel(\mathscr N)$, $\rho_\Ps(X)$ is tangent to $\Kz$, and $\II_{\rho_\Ps(X)}\iota_0^*\Omega=\iota_0^*\delta\langle J,X\rangle$ by Proposition~\ref{prop:noether}; on $\Kz$ the cuts are $k$-horizontal and $\iota_0^*\oint\iota_{X\cdot\Tc}\epN=\oint\epC\pi_aX^a$. Moreover, since $\rho_\Ps(X)a=X[a]$ and $\II_{\rho_\Ps(X)}\delta\epC=\Lie_X\epC=\dd\iota_X\epC$ on the cuts,
\[
-\II_{\rho_\Ps(X)}\oint\delta\epC\wedge\delta a=-\oint\big(\Lie_X\epC\,\delta a-\delta\epC\,X[a]\big)=\oint\big(\epC\,X[\delta a]+\delta\epC\,X[a]\big)=\delta\oint\epC\,X[a].
\]
This proves Equation \eqref{eq:JP}. For equivariance, let $P_a\doteq \epC(\pi_a-\pp_aa)$ and $E\doteq \epC$, which transform as $\rho(Y,e)P=\Lie_YP+E\,\dd e$ and $\rho(Y,e)E=\Lie_YE$ at the corners. Then, with $\int$ denoting $\oint_{\partial\mathscr N}$ and using $\int(\Lie_YP)(X)=-\int P([Y,X])$ and $\int(\Lie_YE)c=-\int E\,Y[c]$,
\begin{align*}
\Omega_\Ps\big(\rho(X,c),\rho(Y,e)\big)=\rho(Y,e)\langle J_\Ps,(X,c)\rangle
&\approx-\int\Big(P([X,Y])+E\big(X[e]-Y[c]\big)\Big)\\
&=\langle J_\Ps,[(X,c),(Y,e)]\rangle,
\end{align*}
on-shell; the bulk part is covered by Proposition~\ref{prop:noether}.
\end{proof}

\begin{remark}
The appearance of the edge mode $a$ in the flux of diffeomorphisms is crucial for equivariance: under corner Carrollian boosts $\pi$ is invariant on $\Ps$ while $a\mapsto a-c$, so that $P\mapsto P+E\,\dd c$. The flux of corner diffeomorphisms is the \emph{dressed} H\'aj\'i\v{c}ek form $\pi_a-\pp_aa$, which is invariant under the boosts  that act on both $\pi$ and $a$ in the unreduced space. Indeed, writing $H_X\doteq \II_{\rho(X)}\vartheta$ and using Lemma~\ref{lem:transformations} for $\Tc$ and $\epN$, one finds on $\K$ the exact identity $H_X=\check V^*H_X-\oint_{\partial\mathscr N}\epC\, X[\alpha_V]$, where $X[\alpha_V]$ only involves tangential derivatives of the dressing field at the corners.
\end{remark}

\section{First-stage reduction: the constraints}\label{sec:firststage}

We now reduce the KT space $(\Ps,\Omega_\Ps)$ by the constraints. By Theorem~\ref{thm:fluxmap}, the subgroup of $\mathcal G$ whose momentum map reduces to the smeared constraint consists of the diffeomorphisms whose generators vanish at $\partial\mathscr N$,
\[
\Diff_0(\mathscr N)\doteq \{\psi\in\Diff_\parallel(\mathscr N):\ \psi|_{\partial\mathscr N}=\mathrm{id}\},\qquad
\diff_0(\mathscr N)=\{X\in\diff_\parallel(\mathscr N):\ X|_{\partial\mathscr N}=0\}.
\]
The Hamiltonian vector fields of the constraints generate $\diff_0(\mathscr N)$. Hence, when their flow exist they are given by the action of the identity component of $\Diff_0(\mathscr N)_\circ$, which has: $\pi_0\Diff_0(\mathscr N)\simeq\mathbb Z/2$, generated by the sphere twist\footnote{In coordinates $(u,x)\in[0,1]\times S^2$ adapted to the generators, with $R_\theta$ the rotation by the angle $\theta$ about a fixed axis \cite{Hatcher1983}.} $\tau(u,x)=(u,R_{2\pi u}x)$. The twist preserves $\Omega_\Ps$ and the momentum map, and we include it in the gauge group, so that $\mathcal G_\circ\doteq\Diff_0(\mathscr N)$ is the normal subgroup of Section~\ref{sec:reductionframework} (see Remark~\ref{rmk:twist} for the alternative). To reduce by $\Diff_0(\mathscr N)$ we need to (1) solve the constraints, and (2) gauge fix the action of $\Diff_0(\mathscr N)$. We denote by $\C_\Ps\subset\Ps$ the constraint surface.

\subsection{The constraints as transport equations}

On $\Kz$ we have
\[
\mu=0, \qquad b=0, \qquad \tau_a{}^b=\sigma_a{}^b, \qquad \Lie_\ell q_a{}^b=-b_a\ell^b-k_a\Lie_\ell\ell^b=0.
\]
Moreover $\Lie_\ell\epN=\epN(D_a\ell^a-\omega_a\ell^a)=\theta\epN$.

\parhead{Damour.} The Damour equation is a linear evolution equation for $\pi_a$ along $\mathscr{N}$, in the same way as the Gauss constraint in null Yang--Mills theory is an evolution equation for the electric field \cite{Riello_Schiavina_null}:
\begin{equation}\label{eq:damour-transport}
\D_a = 0 \iff q_a{}^b (\Lie_\ell + \theta)\pi_b = - q_a{}^c (D_b - \pi_b) \sigma_c{}^b
\iff \Lie_\ell (\epN \pi_a) = - \epN\, q_a{}^c(D_b - \pi_b)\sigma_c{}^b ,
\end{equation}
where we used that $\Lie_\ell\pi$ is horizontal. It can be solved given $\pi_a$ at $\Cm$ (or at $\Cp$) together with $h_{ab}$ and $\ell^a$ throughout $\mathscr N$.

\parhead{Raychaudhuri.} In the dressing-time gauge,
\begin{align}\label{eq:ray-transport}
\Ray=0 \iff \Lie_\ell \theta = - \theta^2 - \sigma_a{}^b\sigma_b{}^a
&\iff \Lie_\ell (\epN\theta ) = - \epN\, \sigma_a{}^b\sigma_b{}^a \\
&\iff \Lie_\ell \Lie_\ell \epN = - \sigma_a{}^b\sigma_b{}^a\,\epN .
\end{align}
In coordinates $(u,x^A)$ adapted to $\ell$, i.e.\ with $u=\mathcal U$ and $x^A$ constant along the generators, one has $\ell=\pp_u$, $k=\dd u$ and $\epN=\sqrt q\,\dd u\,\dd^2x$, so that Equation \eqref{eq:ray-transport} reads
\[
\pp_u^2\sqrt q = -\sigma_A{}^B\sigma_B{}^A\,\sqrt q .
\]
Writing $q_{AB}=\sqrt q\,\tilde q_{AB}$ with $\det\tilde q=1$, the shear squared $\sigma_A{}^B\sigma_B{}^A=\tfrac14\Tr(\tilde q^{-1}\pp_u\tilde q)^2$ only depends on the conformal class $[q]$. Thus the Raychaudhuri equation is a \emph{linear second-order} differential equation for the area density, with coefficients determined by the conformal class. It can be solved in terms of the shear throughout $\mathscr{N}$ together with the initial value and derivative of $\sqrt{q}$ at $\Cm$. However, it is more natural here to regard its solutions as functions of the \emph{boundary} values $\epC|_{\Cm}$ and $\epC|_{\Cp}$, since these enter the corner part of the symplectic form explicitly.
{
\begin{lemma}[Two-point problem for the Raychaudhuri equation]\label{lem:ray-bvp}
Fix a generator (i.e. a null fibre), parametrised by the dressing time $u\in[0,1]$, and the conformal class along it, so that $m\doteq\sigma_A{}^B\sigma_B{}^A$ is a given continuous function of $u$. Consider
\begin{equation}\label{eq:ray-linear}
\varrho''+m\varrho=0\qquad\text{on }[0,1],
\end{equation}
which is Equation~\eqref{eq:ray-transport} for $\varrho=\sqrt q$. The following are equivalent:
\begin{enumerate}[label=(\alph*)]
\item \eqref{eq:ray-linear} has a solution that is positive on $[0,1]$;
\item no non-trivial solution of \eqref{eq:ray-linear} vanishes twice in $[0,1]$, i.e.\ $[0,1]$ contains no pair of conjugate points;
\item for all $\varrho^\pm>0$ there is a unique solution with $\varrho(0)=\varrho^-$ and $\varrho(1)=\varrho^+$, and it is positive on $[0,1]$.
\end{enumerate}
In this case the solution is $\varrho=\varrho^-z_-+\varrho^+z_+$, where $z_\pm$ are the solutions with $z_-(0)=1$, $z_-(1)=0$ and $z_+(0)=0$, $z_+(1)=1$. Moreover, the set of $m\in C^0([0,1])$ for which (a)--(c) hold is open. If (a)--(c) fail, the equation has no positive solution at all, and whenever a two-point problem has more than one solution, its solutions form an affine line.
\end{lemma}

\begin{proof}
(a)$\Rightarrow$(b). Let $\varrho>0$ and $z$ be solutions. Their Wronskian $W=\varrho z'-\varrho'z$ is constant, so $(z/\varrho)'=W/\varrho^2$, and $z/\varrho$ is either constant or strictly monotone. Hence a solution $z\not\equiv0$ vanishes at most once in $[0,1]$.

(b)$\Rightarrow$(c). Let $\hat z$ be the solution with $\hat z(0)=0$, $\hat z'(0)=1$. By (b), $\hat z$ has no zero in $(0,1]$, so $\hat z>0$ there, and $z_+\doteq\hat z/\hat z(1)$. Reflecting $u\mapsto1-u$ gives $z_->0$ on $[0,1)$. Then $\varrho=\varrho^-z_-+\varrho^+z_+$ is positive on $[0,1]$ and has the required boundary values. If $\tilde\varrho$ is another such solution, $\tilde\varrho-\varrho$ vanishes at $0$ and $1$, so $\tilde\varrho=\varrho$ by (b).

(c)$\Rightarrow$(a) is obvious. If two solutions of a two-point problem differ, their difference $z$ is a non-trivial solution vanishing at $0$ and $1$, the solutions are $\varrho+tz$, $t\in\mathbb R$, and (b) fails. Finally, by Sturm's separation theorem, (b) holds if and only if $\hat z>0$ on $(0,1]$. Since $\hat z(u)/u$ extends to a positive continuous function on $[0,1]$ that depends continuously on $m$, this condition is open.
\end{proof}}

On the constraint surface the area density is itself a positive solution, so by Lemma~\ref{lem:ray-bvp}, at fixed conformal class, the two-point problem along each generator has a unique solution for every choice of positive corner areas, and this solution is positive. 
Similarly, $\gamma=2\delta\log\sqrt q$ solves a linear differential equation, so that $\gamma$ is a non-local function not only of $\sigma_a{}^b$ but also of $\ogamma_a{}^b$. A similar comment holds for $\delta\pi_a$, but, as we will see, the consequences are less dramatic.

\subsection{Gauge fixing the constraint-generated diffeomorphisms}

An explicit gauge fixing of $\Diff_0(\mathscr N)$ is not very practical. It is much easier to gauge fix\footnote{This is legitimate because $\Diff_0(\mathscr N)$, being the kernel of the restriction map $\Diff^-(\mathscr N)\to\Diff(\Cp)$, is normal in $\Diff^-(\mathscr N)$. Hence $\C_\Ps/\Diff_0(\mathscr N)$ is a principal $\Diff(\Cp)$-bundle over $\C_\Ps/\Diff^-(\mathscr N)$, and a global slice for $\Diff^-(\mathscr N)$ trivialises it, giving $\C_\Ps/\Diff_0(\mathscr N)\simeq\C_*\times\Diff(\Cp)$. This another example of reduction by stages.} the larger group of diffeomorphisms that are trivial at $\Cm$ but not necessarily at $\Cp$
\begin{gather*}
\Diff^-(\mathscr N)\doteq \{\psi\in\Diff_\parallel(\mathscr N):\ \psi|_{\Cm}=\mathrm{id}\}\supset\Diff_0(\mathscr N),\\ \Diff^-(\mathscr N)/\Diff_0(\mathscr N)\simeq\Diff(\Cp).
\end{gather*}
The Lie algebra of $\Diff^-(\mathscr N)$ is $\diff^-(\mathscr N)\doteq\{X\in\diff_\parallel(\mathscr N):\ X|_{\Cm}=0\}$. Here and below, $\Diff(\mathscr C^\pm)$ denotes the group of orientation-preserving diffeomorphisms of $\mathscr C^\pm\simeq S^2$. It is connected, and each of its elements extends to an element of $\Diff_\parallel(\mathscr N)$ that is the identity near the other corner. As with the boosts  in Section~\ref{sec:KTspace}, this will have the effect that an extra corner term, with an edge mode valued in $\Diff(\Cp)$, appears in the reduced symplectic structure.

\begin{definition}[Functional connection]
On $\Ps$, define $\Upsilon\in\Omega^1(\Ps,\diff^-(\mathscr N))$ by
\[
\Upsilon^a = \Phi\, \ell^a + \mathcal{Y}^a ,\qquad
\Phi \doteq  k_a\Upsilon^a =  \delta \mathcal{U},\qquad
\mathcal{Y}^a \doteq  q_b{}^a\Upsilon^b,\quad
\begin{cases}
\Lie_\ell \mathcal{Y} ^a= - \beta^a & \text{in }\mathscr{N},\\
\mathcal{Y}=0     & \text{at }\Cm.
\end{cases}
\]
\end{definition}
Since $b=0$, $\Lie_\ell$ preserves horizontality, so the transport equation for $\mathcal Y$ is consistent. Since $\delta\mathcal U|_{\partial\mathscr N}=0$, $\Upsilon$ is tangent to $\partial\mathscr N$ and vanishes at $\Cm$, i.e.\ it is valued in $\diff^-(\mathscr N)$.

\begin{proposition}\label{prop:Upsilon}
$\Upsilon$ is a flat, $\Diff^-(\mathscr N)$-equivariant connection for the action of $\Diff^-(\mathscr N)$ on $\Ps$:
\begin{enumerate}[label=(\roman*)]
\item $\Upsilon(\rho(X))=X$ for all field-independent $X\in\diff^-(\mathscr N)$;
\item $\LL_{\rho(X)}\Upsilon=[X,\Upsilon]$;
\item the horizontal distribution $\ker\Upsilon$ is $\{\delta\ell=0\}$, and the horizontal differential $\delta_\Upsilon\doteq \delta-\LL_{\rho(\Upsilon)}$ satisfies $\delta_\Upsilon\ell=0$ and $\delta_\Upsilon\mathcal U=0$;
\item $\Upsilon$ is flat: $\delta\Upsilon-\tfrac12[\Upsilon\wedge\Upsilon]=0$, where $[\cdot\,,\cdot]$ is the Lie bracket of vector fields and $[\Upsilon\wedge\Upsilon](\X,\mathbb Y)=2[\Upsilon(\X),\Upsilon(\mathbb Y)]$.
\end{enumerate}
\end{proposition}
\begin{proof}
(i) Since $\mathcal U$ is determined covariantly by $\ell$, we have $\delta\mathcal U(\rho(X))=X[\mathcal U]=k(X)$. Moreover
\[
\Lie_\ell\mathcal Y(\rho(X))=-q\cdot\Lie_X\ell=q\cdot\Lie_\ell X=\Lie_\ell(q\cdot X),
\]
using $\Lie_\ell q=0$. Since both $\mathcal Y(\rho(X))$ and $q\cdot X$ vanish at $\Cm$, $\mathcal Y(\rho(X))=q\cdot X$, whence
\[
\Upsilon(\rho(X))=k(X)\ell+q\cdot X=X.
\]

(ii) The defining equations of $\Upsilon$ are diffeomorphism covariant, and the condition $\mathcal Y|_{\Cm}=0$ is invariant under diffeomorphisms that are trivial at $\Cm$.

(iii) Using $A=-\ell[\delta\mathcal U]$ on $\Kz$,
\[
\rho(\Upsilon)\ell=\Lie_\Upsilon\ell=-\Lie_\ell(\delta\mathcal U\,\ell+\mathcal Y)=A\ell+\beta,
\]
whence $\delta_\Upsilon\ell=\delta\ell-A\ell-\beta=0$. Similarly, $\delta_\Upsilon\mathcal U=\delta\mathcal U-\Upsilon[\mathcal U]=\delta\mathcal U-\Phi=0$. If $\Upsilon(\mathbb V)=0$ then $\delta\mathcal U(\mathbb V)=0$ and $\beta(\mathbb V)=0$, hence $A(\mathbb V)=0$ and $\delta\ell(\mathbb V)=0$. Conversely, if $\delta\ell(\mathbb V)=0$ then $\ell[\delta\mathcal U(\mathbb V)]=0$ and $\Lie_\ell\mathcal Y(\mathbb V)=0$, and the initial conditions at $\Cm$ give $\Upsilon(\mathbb V)=0$.

(iv) The horizontal distribution $\{\delta\ell=0\}$ is integrable, with leaves $\{\ell=\mathrm{const}\}$. For an equivariant connection, the curvature is $\delta\Upsilon$ evaluated on horizontal projections, which vanishes by (iii) and Frobenius. The sign of the quadratic term is fixed by evaluating on fundamental vector fields: $\delta\Upsilon(\rho(X),\rho(Y))=-\Upsilon([\rho(X),\rho(Y)])=\Upsilon(\rho([X,Y]))=[X,Y]$.
\end{proof}

{Flatness can be made global and explicit. Fix a reference generator $\ell_*$ whose flow maps $\Cm$ to $\Cp$ in unit time, and let $\mathcal S_*\doteq \{(\hat\varphi,a)\in\Ps:\ \hat\ell=\ell_*\}$.}

\begin{lemma}\label{lem:slice}
{For every $(\hat\varphi,a)\in\Ps$ there is a unique $\psi\in\Diff^-(\mathscr N)$ such that $\psi_*\ell_*=\hat\ell$. Hence $\mathcal S_*$ is a global slice for the (free) action of $\Diff^-(\mathscr N)$ on $\Ps$, and its translates are the leaves of $\ker\Upsilon$.}
\end{lemma}
\begin{proof}
{Define $\psi(\mathrm{Fl}^{\ell_*}_t(p))\doteq \mathrm{Fl}^{\hat\ell}_t(p)$ for $p\in\Cm$ and $t\in[0,1]$. This is a diffeomorphism since both flows identify $\mathscr N$ with $[0,1]\times\Cm$; it is the identity on $\Cm$, maps $\Cp$ to $\Cp$ because both flows take unit time, and satisfies $\psi_*\ell_*=\hat\ell$. Uniqueness: a diffeomorphism that is trivial on $\Cm$ and preserves $\ell_*$ commutes with its flow, hence is the identity.}
\end{proof}

\begin{remark}[Corner diffeomorphisms of $\Cm$ and the M\"obius ambiguity]\label{rmk:mobius}
{The slice $\mathcal S_*$ is a global slice for $\Diff^-(\mathscr N)$, but only a partial slice for $\Diff_\parallel(\mathscr N)$. The elements of $\Diff_\parallel(\mathscr N)$ that preserve $\mathcal S_*$ are those that preserve $\ell_*$, hence commute with its flow. They are the $u$-independent diffeomorphisms $(u,x)\mapsto(u,\phi(x))$, $\phi\in\Diff(\mathscr S)$. One could try to fix this residual freedom as well, by a condition on the metric $q^-\doteq q|_{\Cm}$. A metric on $S^2$ amounts to a conformal class together with an area form, so there are two natural options.}
\begin{enumerate}[label=\roman*]
    \item {\emph{Conformal class.} By the uniformisation theorem, every metric on $S^2$ is conformal to $\phi^*\mathring q$ for some $\phi\in\Diff(S^2)$, with $\mathring q$ the round metric. The condition $q^-\in[\mathring q]$ fixes $\phi$ only up to a conformal automorphism of $(S^2,[\mathring q])$, i.e.\ a M\"obius transformation in $PSL(2,\mathbb C)\simeq SO^+(3,1)$. The isometries of $\mathring q$ only form the subgroup $SO(3)$.} Infinitesimally, one imposes $\Lie_{\mathcal Y}q_{AB}-\tfrac12q^{CD}(\Lie_{\mathcal Y}q_{CD})q_{AB}=\delta q_{AB}-\tfrac12(q^{CD}\delta q_{CD})q_{AB}$ on $\Cm$. {This equation for $\mathcal Y|_{\Cm}$ is always solvable. The cokernel of the conformal Killing operator consists of the transverse traceless tensors, i.e.\ the holomorphic quadratic differentials, and these vanish on $S^2$. The solution is unique up to the $6$-dimensional algebra $\mathfrak{sl}(2,\mathbb C)$ of conformal Killing vectors.} {The residual $PSL(2,\mathbb C)$ can be reduced further to $SO(3)$ by requiring the area form of $\Cm$ to have vanishing first moments, $\oint_{\Cm}x^i\,\epC=0$, where $x^i$ are the Cartesian coordinates of the unit sphere. This can always be achieved by a M\"obius transformation \cite{Hersch1970}, which is unique up to $SO(3)$ by the uniqueness of the conformal barycentre \cite{DouadyEarle1986}.}
    \item {\emph{Area form.} By Moser's theorem \cite{Moser1965}, the condition $\epC|_{\Cm}=E_\circ$, for a fixed area form $E_\circ$ of the same total area, fixes $\phi$ up to the infinite-dimensional group $\SDiff(\mathscr S,E_\circ)$ (cf.\ Remark~\ref{rmk:sector-gauge}).}

\end{enumerate}
{In both cases the residual group is the stabiliser of a partial slice. It is a subgroup rather than a quotient, and it is an ordinary residual gauge freedom, which must still be quotiented out. What distinguishes it from the residual action in a reduction by stages is that it does not arise as a quotient by a normal subgroup, as $\mathcal G_\partial=\mathcal G/\Diff_0(\mathscr N)$ does. Indeed, $PSL(2,\mathbb C)$ is not normal in $\Diff(S^2)$, and the coset space $\Diff(S^2)/PSL(2,\mathbb C)$ is not a group. By uniformisation, it is the space of conformal structures on $S^2$, on which $\Diff(S^2)$ acts transitively. Taking the conformal class of $q^-$ is an equivariant map to this homogeneous space, and the partial slice (i) is the preimage of its base point $[\mathring q]$. This is a reduction of the structure group from $\Diff(S^2)$ to $PSL(2,\mathbb C)$: the space of metrics on $S^2$ is the associated bundle $[\mathring q]\times_{PSL(2,\mathbb C)}\Diff(S^2)$, where $[\mathring q]$ denotes the set of metrics conformal to $\mathring q$. Likewise, the conformal barycentre is an equivariant map to $PSL(2,\mathbb C)/PSU(2)\simeq\mathbb H^3$, which reduces $PSL(2,\mathbb C)$ further to its maximal compact subgroup.}

{Neither (i) nor (ii) yields a free action, since configurations with isometries, e.g.\ axisymmetric ones, have non-trivial stabilisers. More importantly, the diffeomorphisms of $\Cm$ are not gauge: they belong to the flux group $\mathcal G_\partial$ and carry non-vanishing charges (Section~\ref{sec:secondstage}). Our reduction by $\Diff^-(\mathscr N)$, which acts freely with the global slice of Lemma~\ref{lem:slice}, avoids both issues at the first stage, at the price of the edge mode $\psi^+$ at $\Cp$. The residual $\Diff(\mathscr S)$ reappears at the second stage, as the quotient in Proposition~\ref{prop:sector}(i). There it can be partially fixed by (i) or by (ii) (Remark~\ref{rmk:sector-gauge}).}

{Finally, the comparison with the BMS group requires care. At null infinity the conformal class of the cuts is part of the universal structure. Its automorphism group $PSL(2,\mathbb C)$ enters the BMS group as the Lorentz group, a group of symmetries with non-trivial charges. Here the conformal class of the corners is dynamical, and the whole of $\Diff(\mathscr C^\pm)$ acts, as for the superrotations of the generalised BMS group \cite{CampigliaLaddha2014}. {See also \cite{CompereFiorucciRuzziconi2018,CampigliaPeraza2020}. At null infinity, the realisation of the $\Diff(S^2)$ extension on the radiative phase space is subtle \cite{FlanaganPrabhuShehzad2019}, whereas here $\Diff(\mathscr C^\pm)$ acts in a Hamiltonian way with an equivariant flux map.} The group $PSL(2,\mathbb C)$ would then only arise as the residual freedom of the gauge condition (i).}
\end{remark}

\subsection{The first-stage reduced phase space}

We use the following general decomposition.

\begin{lemma}\label{lem:decomposition}
Let a group $H$ act from the right on $(\mathcal F,\Omega)$ in a Hamiltonian fashion, with equivariant momentum map $J$, and let $\Upsilon\in\Omega^1(\mathcal F,\mathfrak h)$ be a connection, $\Upsilon(\rho(\xi))=\xi$, with horizontal projection $\mathbb H(\mathbb V)\doteq \mathbb V-\rho(\Upsilon(\mathbb V))$. Then
\[
\Omega = \Omega_{\mathbb H} - \langle\delta_\Upsilon J\wedge\Upsilon\rangle +\frac12\langle J,[\Upsilon\wedge\Upsilon]\rangle,
\]
where $\Omega_{\mathbb H}(\mathbb V,\mathbb W)\doteq \Omega(\mathbb H\mathbb V,\mathbb H\mathbb W)$, $(\delta_\Upsilon J)(\mathbb V)\doteq \delta J(\mathbb H\mathbb V)$ and $\langle P\wedge\Upsilon\rangle(\mathbb V,\mathbb W)\doteq \langle P(\mathbb V),\Upsilon(\mathbb W)\rangle-\langle P(\mathbb W),\Upsilon(\mathbb V)\rangle$.
\end{lemma}
\begin{proof}
Write $\mathbb V=\mathbb H\mathbb V+\rho(\Upsilon(\mathbb V))$ and expand $\Omega(\mathbb V,\mathbb W)$; use $\Omega(\rho(\xi),\mathbb W)=\delta\langle J,\xi\rangle(\mathbb W)$ for the mixed terms and the equivariance condition for the last one.
\end{proof}

\begin{theorem}[First-stage reduction]\label{thm:firststage}
Let $\C_*\doteq \C_\Ps\cap\mathcal S_*$ be the gauge-fixed constraint surface, on which $\ell=\ell_*$, $\mathcal U=\mathcal U_*$ and $k=\dd\mathcal U_*$ are fixed. Then the first-stage reduced space is
\[
\underline{\C}\doteq \C_\Ps/\Diff_0(\mathscr N)\ \simeq\ \C_*\times\Diff(\Cp),
\]
with symplectic structure
\begin{equation}\label{eq:Omega1}
\underline\Omega=\underbrace{\frac12\int_{\mathscr N}\delta\big(\epN\sigma^{ab}\big)\wedge\delta h_{ab}}_{\underline\Omega_{\mathrm{bulk}}}-\oint_{\partial\mathscr N}\delta\epC\wedge\delta a+\delta\int_{\Cp}\big\langle P,\mathcal Y^+\big\rangle ,
\end{equation}
where $P_a=\epC(\pi_a-\pp_aa)|_{\Cp}$ is the flux density at $\Cp$ of the configuration $\psi^*\varphi_*$, $\psi^+\in\Diff(\Cp)$ is the edge mode, and $\mathcal Y^+=\Upsilon|_{\Cp}$ is the Maurer--Cartan form of $\Diff(\Cp)$ (with the normalisation $\delta\mathcal Y^+=\tfrac12[\mathcal Y^+\wedge\mathcal Y^+]$). On $\C_*$, the area density solves the Raychaudhuri equation Equation \eqref{eq:ray-transport} with boundary values $\epC|_{\mathscr C^\pm}$, and $\pi$ solves the Damour equation Equation \eqref{eq:damour-transport} with datum $\pi|_{\Cp}$.

{In terms of the variations $\gamma=h^{ab}\delta h_{ab}$ and $\ogamma_a{}^b$ of Section~\ref{sec:symplecticdata} and Definition \ref{def:variations}, the bulk term is
\begin{equation}\label{eq:Omega1-gamma}
\underline\Omega_{\mathrm{bulk}}=\frac12\int_{\mathscr N}\delta\big(\epN\sigma^{ab}\big)\wedge\delta h_{ab}
=\frac14\int_{\mathscr N}\epN\Big(\Lie_\ell\ogamma_a{}^b+\gamma\,\sigma_a{}^b\Big)\wedge\ogamma_b{}^a,
\end{equation}
where $\gamma$ is determined by $\ogamma$ and by the corner variations $\delta\epC|_{\mathscr C^\pm}=\tfrac12\gamma\,\epC|_{\mathscr C^\pm}$, through the solutions to the linearised Raychaudhuri equation (Equations~\eqref{eq:ray-linearised} and~\eqref{eq:gamma-solution}).}
\end{theorem}
\begin{proof}
By Lemma~\ref{lem:slice}, $\C_\Ps\simeq\C_*\times\Diff^-(\mathscr N)$ via $(\varphi_*,\psi)\mapsto\psi^*\varphi_*$, and the orbits of $\Diff_0(\mathscr N)$ correspond to $\psi\sim\psi\circ\chi$, $\chi\in\Diff_0(\mathscr N)$, i.e.\ to $\psi|_{\Cp}=:\psi^+\in\Diff(\Cp)$. Apply Lemma~\ref{lem:decomposition} to $H=\Diff^-(\mathscr N)$ and the connection $\Upsilon$ of Proposition~\ref{prop:Upsilon}. On $\C_\Ps$, by Theorem~\ref{thm:fluxmap}, $\langle J_\Ps,X\rangle\approx-\int_{\Cp}\langle P,X\rangle$ for $X\in\diff^-(\mathscr N)$, and $\delta\C[X]$ vanishes on vectors tangent to $\C_\Ps$. Therefore
\[
-\langle\delta_\Upsilon J\wedge\Upsilon\rangle+\tfrac12\langle J,[\Upsilon\wedge\Upsilon]\rangle
=\int_{\Cp}\langle\delta_\Upsilon P\wedge\mathcal Y^+\rangle-\tfrac12\int_{\Cp}\langle P,[\mathcal Y^+\wedge\mathcal Y^+]\rangle .
\]
Since $P$ transforms covariantly, $\delta_\Upsilon P=\delta P-\Lie_{\mathcal Y^+}P$, and $\int\langle\Lie_{Y}P,Z\rangle=-\int\langle P,[Y,Z]\rangle$ gives $\int\langle\Lie_{\mathcal Y^+}P\wedge\mathcal Y^+\rangle=-\int\langle P,[\mathcal Y^+\wedge\mathcal Y^+]\rangle$. Using flatness, the corner terms combine into
\[
\int\langle\delta P\wedge\mathcal Y^+\rangle+\tfrac12\int\langle P,[\mathcal Y^+\wedge\mathcal Y^+]\rangle=\delta\int_{\Cp}\langle P,\mathcal Y^+\rangle.
\]
Finally, $\Omega_{\Ps,\mathbb H}$ is the pullback of the restriction of $\Omega_\Ps$ to $\mathcal S_*$, by invariance of $\Omega_\Ps$ under $\Diff^-(\mathscr N)$. On $\mathcal S_*$, $\delta\ell=0=\delta\mathcal U$, hence $A=\beta=\rho=0$, and by Equation \eqref{eq:thetaK0} the potential reduces to $\tfrac12\int\epN\sigma^{ab}\delta h_{ab}$.

{Equation~\eqref{eq:Omega1-gamma} follows from the decomposition of Proposition~\ref{prop:Omega}: On $\mathcal S_*$ we have $\delta\ell=0=\delta\mathcal U$, so that $A=\beta=\rho=0$. By Lemma~\ref{lem:variations}, $\delta\epN=\tfrac12\gamma\,\epN$ and $\delta\epC=\tfrac12\gamma\,\epC$. In the decomposition of Proposition~\ref{prop:Omega}, $\Omega^{[1]}$ and $\Omega^{[0,\mathrm{II}]}$ vanish. So does $\Omega^{[0,\mathrm I]}$, because $4\delta\kappa=-2\delta\theta=-\Lie_\ell\gamma$ in the dressing-time gauge (Equation~\eqref{eq:deltaTheta}). The remaining term $\Omega^{[2]}$, with $\beta=0$, is the right-hand side of Equation~\eqref{eq:Omega1-gamma}. Both sides are the variation of the potential $\tfrac12\int\epN\sigma^{ab}\delta h_{ab}$ of Equation~\eqref{eq:thetaK0}.}
\end{proof}

\begin{remark}[Linearised Raychaudhuri equation]\label{rmk:Omega1-gamma}
{On $\C_*$ we have $\delta\ell=0$, so that $A=\beta=\rho=0$ and $\delta\epN=\tfrac12\gamma\,\epN$. By Equation~\eqref{eq:deltaTheta}, $\delta\sigma_a{}^b=\tfrac12\Lie_\ell\ogamma_a{}^b+\ogamma_a{}^c\sigma_c{}^b-\sigma_a{}^c\ogamma_c{}^b$, and the commutator drops out of $\delta(\sigma_a{}^b\sigma_b{}^a)=\sigma_a{}^b\Lie_\ell\ogamma_b{}^a$. Varying Equation~\eqref{eq:ray-transport} along $\C_*$ therefore gives the \emph{linearised Raychaudhuri equation}
\begin{equation}\label{eq:ray-linearised}
\Lie_\ell\Lie_\ell(\gamma\,\epN)+\sigma_a{}^b\sigma_b{}^a\,\gamma\,\epN=-2\,\sigma_a{}^b\,\Lie_\ell\ogamma_b{}^a\;\epN ,
\end{equation}
the Jacobi equation of Equation~\eqref{eq:ray-linear}, sourced by the shear of $\ogamma$.}

{On $\mathcal S_*$ we have $\ell=\ell_*$ and $\mathcal U=\mathcal U_*$, with $\ell_*$ the reference generator of Lemma~\ref{lem:slice}. We use the coordinates $(u,x^A)$ of Section~\ref{sec:constraints} for this generator, i.e.\ $u=\mathcal U_*$ and $x^A$ constant along the generators, so that $\ell_*=\pp_u$ and $\epN=\dd u\wedge\epC$. Every generator meets every cut $\{u=\mathrm{const}\}$ exactly once, so the projection $\mathscr p:\mathscr N\to\mathscr S$ restricts to a diffeomorphism from each cut onto $\mathscr S$, and the $x^A$ are coordinates on $\mathscr S$. Through these diffeomorphisms, horizontal densities such as $\epC=\sqrt q\,\dd^2x$ and $\gamma\,\epC$ become $u$-dependent densities on $\mathscr S$, and $\Lie_{\ell_*}$ acts as $\pp_u$. Hence \eqref{eq:ray-linearised} is a family of ordinary differential equations on $[0,1]$, one for each generator $x\in\mathscr S$. Since $\epC>0$ along each generator, Lemma~\ref{lem:ray-bvp} applies: there are no conjugate points, and the two-point problem for \eqref{eq:ray-linearised} is uniquely solvable. Let $z_\pm$ be as in Lemma~\ref{lem:ray-bvp}, and let $W\doteq z_+z_-'-z_+'z_-$ be their Wronskian, which is constant and equal to $-z_+'(0)<0$. Then, at each $x\in\mathscr S$,
\begin{gather}
(\gamma\,\epC)(u)=z_-(u)\,(\gamma\,\epC)|_{\Cm}+z_+(u)\,(\gamma\,\epC)|_{\Cp}
+2\int_0^1G(u,s)\,\big(\sigma_a{}^b\,\Lie_\ell\ogamma_b{}^a\;\epC\big)(s)\,\dd s,\label{eq:gamma-solution}\\
G(u,s)\doteq\frac{z_+(\min(u,s))\,z_-(\max(u,s))}{|W|}\ \geq 0 .\notag
\end{gather}
Since $\gamma\,\epC=2\,\delta\epC$, this is equivalently the variation of the solution $\epC=\epC|_{\Cm}z_-+\epC|_{\Cp}z_+$ of Lemma~\ref{lem:ray-bvp} with respect to its corner data and to the conformal class.}
\end{remark}

Several comments are in order. First, $\pi$ has dropped out of the bulk symplectic structure; its corner value $\pi|_{\Cp}$ survives in the edge term, where it is canonically paired with the corner diffeomorphisms $\psi^+$, as in the canonical symplectic structure of $T^*\Diff(\Cp)$ (cf.\ the diffeomorphism edge modes of \cite{DonnellyFreidel2016,Speranza2018,CarrozzaEcclesHoehn2024}). Here $\pi|_{\Cp}$ should be understood as a complicated function of $\pi|_{\Cm}$ and $h$, but solving the Damour equation backwards we can just as well regard $\pi|_{\Cp}$ as the independent datum. Second, the corner areas $\epC|_{\mathscr C^\pm}$ --- the two boundary data of the Raychaudhuri equation --- are paired with the boost edge modes $a^\pm$. Third, the bulk term only involves the variations of $h$ at fixed $\ell$: it is the finite-distance analogue of the (extended) Ashtekar--Streubel symplectic structure \cite{AshtekarStreubel1981}.

The symplectic form and the Poisson brackets of free null initial data on a double null sheet were obtained in \cite{Reisenberger2013,Reisenberger2018}; here we consider a single null segment with two corners. In the form \eqref{eq:Omega1-gamma}, its first term is of Ashtekar--Streubel type for the conformal class, weighted by the area density. The second is non-local along the generators, since $\gamma$ is determined by $\ogamma$ and by the corner variations of the area through \eqref{eq:gamma-solution}. It is also non-linear, since $z_\pm$ and $\epC$ depend on the conformal class through the Raychaudhuri equation (Remark~\ref{rmk:Omega1-gamma}). We will not attempt to write it in Darboux form. Nondegeneracy of $\underline\Omega$ is proven in Proposition~\ref{prop:nondeg}, below. The degrees of freedom are $2$ local degrees of freedom (the conformal class), the corner pairs $(\epC^\pm,a^\pm)$ and $(\pi^+,\psi^+)$. Note that in the ADM-compatible presentation, $a$ is replaced by $\hat\lambda$ in Equation \eqref{eq:Omega1} (Proposition~\ref{prop:ADMkernel}).

\begin{proposition}[Weak non-degeneracy of the first-stage form]\label{prop:nondeg}
{The closed $2$-form $\underline\Omega$ of Equation~\eqref{eq:Omega1} is weakly non-degenerate on $\underline\C\simeq\C_*\times\Diff(\Cp)$.}
\end{proposition}

\begin{proof}
{Let $\mathbb V\in T\underline\C$ satisfy $\underline\Omega(\mathbb V,\mathbb W)=0$ for all $\mathbb W$. We show that all its components vanish. Write $E^\pm\doteq\epC|_{\mathscr C^\pm}$.}

{ {\emph{Step 1: corner directions.} It is convenient to use $P\doteq E^+(\pi^+-\dd a^+)$ instead of $\pi^+$ as a coordinate, which can be done since $E^+>0$, and the Damour equation~\eqref{eq:damour-transport} can be solved for arbitrary data $\pi^+$. Then $\underline\C$ has the independent coordinates $([h],E^\pm,a^\pm,P,\psi^+)$, where $[h]$ is the conformal class of $h$ along $\mathscr N$; the area density is determined by $[h]$ and $E^\pm$ (Lemma~\ref{lem:ray-bvp}), and $\pi$ only enters the last term of~\eqref{eq:Omega1}, which is the canonical $2$-form $\delta\int_{\Cp}\langle P,\mathcal Y^+\rangle$ of $T^*\Diff(\Cp)$. Testing $\mathbb V$ against $\mathbb W$ that only vary $P$, only this term contributes, and $\underline\Omega(\mathbb V,\mathbb W)=-\int_{\Cp}\langle\delta_{\mathbb W}P,\mathcal Y^+(\mathbb V)\rangle$, so that $\mathcal Y^+(\mathbb V)=0$, i.e.\ $\delta_{\mathbb V}\psi^+=0$. Testing then against $\mathbb W$ that only vary $\psi^+$ gives $\underline\Omega(\mathbb V,\mathbb W)=\int_{\Cp}\langle\delta_{\mathbb V}P,\mathcal Y^+(\mathbb W)\rangle$, so that $\delta_{\mathbb V}P=0$. Finally, test $\mathbb V$ against $\mathbb W$ that only vary $a^\pm$, at fixed $([h],E^\pm,P,\psi^+)$. Only the area-edge term $-\oint_{\partial\mathscr N}\delta\epC\wedge\delta a$ contributes, and 
\[
\underline\Omega(\mathbb V,\mathbb W)=-\oint_{\partial\mathscr N}\delta_{\mathbb V}\epC\;\delta_{\mathbb W}a. 
\]
Since $\delta_{\mathbb W}a^\pm$ are arbitrary, $\delta_{\mathbb V}E^\pm=0$.}

}

{{\emph{Step 2: bulk directions.} By Step~1, $\delta_{\mathbb V}\psi^+=0$, $\delta_{\mathbb V}P=0$ and $\delta_{\mathbb V}E^\pm=0$. The bulk part of $\underline\Omega$ is ultralocal} on $\mathscr S$ by Remark~\ref{rmk:Omega1-gamma}. Since test variations of the conformal class can be localised in the transverse directions, it suffices to work along a single generator, with the dressing time $u\in[0,1]$ and the coordinates adapted to $\ell_*$ of Section~\ref{sec:constraints}. Write $\varrho\doteq\sqrt q>0$ for the area density, $m\doteq\sigma_a{}^b\sigma_b{}^a$ (as in Lemma~\ref{lem:ray-bvp}) and $L\doteq\pp_u^2+m$, so that $L\varrho=0$ (Lemma~\ref{lem:ray-bvp}). For trace-free, $h$-symmetric tensors $A$ and $B$, write $\langle A,B\rangle\doteq A_a{}^bB_b{}^a$, and let $A'$ be the $h$-symmetric part of $\Lie_\ell A$. The $h$-antisymmetric part of $\Lie_\ell A$ pairs to zero with $B$, so that
\[
\langle\Lie_\ell A,B\rangle=\langle A',B\rangle,\qquad \langle A,B\rangle'=\langle A',B\rangle+\langle A,B'\rangle,\qquad m'=2\langle\sigma,\sigma'\rangle .
\]
Moreover, $A\mapsto A'$ is a first-order linear differential operator along the generator.}

{Let $H\doteq\ogamma(\mathbb V)$ and $n\doteq\delta_{\mathbb V}\varrho$. Let $\mathbb W$ vary only the conformal class, at fixed corner areas and with $\delta_{\mathbb W}a^\pm=0$, $\delta_{\mathbb W}P=0$ and $\delta_{\mathbb W}\psi^+=0$. Write $K\doteq\ogamma(\mathbb W)$ and $\tilde n\doteq\delta_{\mathbb W}\varrho$. The endpoint values of $K$ are free: fixing the corner areas only fixes the trace of the metric variation at the corners. Since $\gamma=2\delta\varrho/\varrho$, linearising the Raychaudhuri equation~\eqref{eq:ray-linear} gives
\[
L\tilde n=-\varrho\,\langle\sigma,K'\rangle,\qquad Ln=-\varrho\,\langle\sigma,H'\rangle,\qquad \tilde n(0)=\tilde n(1)=n(0)=n(1)=0 ,
\]
where $n(0)=n(1)=0$ by Step~1. On such $\mathbb W$, only the bulk term of~\eqref{eq:Omega1} contributes, and~\eqref{eq:Omega1-gamma} gives
\begin{equation}\label{eq:nondeg-pairing}
0=4\,\underline\Omega(\mathbb V,\mathbb W)=\int_0^1\Big(\varrho\langle H',K\rangle-\varrho\langle H,K'\rangle+2n\langle\sigma,K\rangle-2\tilde n\langle\sigma,H\rangle\Big)\dd u .
\end{equation}
To eliminate $\tilde n$, let $f$ be the solution of
\[
Lf=-\tfrac12\langle\sigma,H\rangle,\qquad f(0)=f(1)=0 ,
\]
which exists and is unique by Lemma~\ref{lem:ray-bvp}, since $\varrho>0$ solves $L\varrho=0$. Integrating by parts twice, and using that $\tilde n$ and $f$ vanish at the endpoints,
\[
-2\int_0^1\tilde n\langle\sigma,H\rangle\,\dd u=4\int_0^1\tilde n\,Lf\,\dd u=4\int_0^1f\,L\tilde n\,\dd u=-4\int_0^1\varrho f\langle\sigma,K'\rangle\,\dd u .
\]
Substituting in~\eqref{eq:nondeg-pairing} and integrating by parts the terms containing $K'$,
\[
0=\int_0^1\Big\langle\varrho H'+2n\sigma+\big(\varrho(H+4f\sigma)\big)',\,K\Big\rangle\,\dd u-\Big[\varrho\,\big\langle H+4f\sigma,K\big\rangle\Big]_0^1 .
\]
Since $K$ is arbitrary, including at the endpoints, and $f$ vanishes there,
\begin{equation}\label{eq:nondeg-kernel}
2\varrho H'+\varrho'H+2n\sigma+4(\varrho f\sigma)'=0,\qquad H(0)=H(1)=0 .
\end{equation}}

{\emph{Step 3: solving the kernel equation. It remains to solve~\eqref{eq:nondeg-kernel}.} Set
\[
Z\doteq H+2f\sigma,\qquad w\doteq n+\varrho'f .
\]
Since $\langle\sigma,Z\rangle=\langle\sigma,H\rangle+2mf$, Equation~\eqref{eq:nondeg-kernel} and the equation for $f$ become
\begin{equation}\label{eq:nondeg-Zw}
2\varrho Z'+\varrho'Z+2w\sigma=0,\qquad f''=-\tfrac12\langle\sigma,Z\rangle .
\end{equation}
Crucially $w''=0$. (Note that $(2f\sigma,f\varrho')$ is the variation of $(\ogamma,\delta\varrho)$ generated by the vertical vector field $f\ell\in\diff_0(\mathscr N)$.)

Indeed, differentiating $w=n+\varrho'f$ twice, and using $Ln=-\varrho\langle\sigma,H'\rangle$, $\varrho''=-m\varrho$ and $m'=2\langle\sigma,\sigma'\rangle$,
\[
w''=-mw-\varrho\langle\sigma,Z'\rangle+\varrho'f'' .
\]
Pairing the first equation of~\eqref{eq:nondeg-Zw} with $\sigma$ gives $-\varrho\langle\sigma,Z'\rangle=\tfrac12\varrho'\langle\sigma,Z\rangle+mw$, and the second gives $\varrho'f''=-\tfrac12\varrho'\langle\sigma,Z\rangle$. Hence $w''=0$. Since $n$ and $f$ vanish at the endpoints, so does $w$, and therefore $w=0$. The first equation of~\eqref{eq:nondeg-Zw} then reads $(\sqrt\varrho\,Z)'=0$. Since $Z(0)=H(0)=0$, and $A\mapsto A'$ is a first-order linear differential operator, $Z=0$. It follows that $f''=0$, hence $f=0$, and finally $H=0$ and $n=0$.}

{\emph{Step 4: edge modes.} By Steps 1--3, the only components of $\mathbb V$ that may still be non-zero are $\delta_{\mathbb V}a^\pm$. For an arbitrary $\mathbb W$, Equation~\eqref{eq:Omega1} then gives
\[
\underline\Omega(\mathbb V,\mathbb W)=\oint_{\partial\mathscr N}\delta_{\mathbb W}\epC\;\delta_{\mathbb V}a .
\]
By Lemma~\ref{lem:ray-bvp}(c), the corner areas $E^-$ and $E^+$ can be varied independently. Hence $\delta_{\mathbb V}a^-=\delta_{\mathbb V}a^+=0$, and $\mathbb V=0$.}
\end{proof}

\begin{remark}[Symplectic closedness of the constraint orbits]\label{rmk:closedness}
Proposition~\ref{prop:nondeg} would follow from standard arguments on symplectic reduction for the constraint surface $\C_\Ps=H_\circ^{-1}(0)$.
Let $\mathfrak g_\circ\cdot\varphi\subset T_\varphi\Ps$ be the tangent space to the orbit through $\varphi\in\C_\Ps$. Since there are no conjugate points along the generators (Lemma~\ref{lem:ray-bvp}), the linearised constraints are uniquely solvable, $\C_\Ps$ is a submanifold, and $T_\varphi\C_\Ps=\ker T_\varphi H_\circ=(\mathfrak g_\circ\cdot\varphi)^{\Omega}$, where by $V^\Omega$ we denote the symplectic orthogonal to the subspace $V$. Hence the kernel of $\Omega_\Ps|_{\C_\Ps}$ at $\varphi$ is
\[
(\mathfrak g_\circ\cdot\varphi)^{\Omega}\cap(\mathfrak g_\circ\cdot\varphi)^{\Omega\Omega}\supset\mathfrak g_\circ\cdot\varphi .
\]
In finite dimensions the double symplectic-orthogonal of a subspace is the subspace itself, and equality holds automatically. In infinite dimensions, the orbits being \emph{symplectically closed} $(\mathfrak g_\circ\cdot\varphi)^{\Omega\Omega}=\mathfrak g_\circ\cdot\varphi$ becomes a condition for symplectic reduction \cite[Lemma~2.20]{DiezRudolphCotangent} (see also \cite{Diez2019,DiezRudolph2024}). While for gauge theories on spacelike hypersurfaces closedness typically follows from elliptic theory, on a null hypersurface the constraints are transport equations along the generators, for which no ellipticity is available. Proposition~\ref{prop:nondeg} shows, by a direct computation, that the intersection above equals $\mathfrak g_\circ\cdot\varphi$, which is what the reduction requires.
\end{remark}

\begin{remark}[Quotienting by the identity component only]\label{rmk:twist}
If only $\Diff_0(\mathscr N)_\circ$ is regarded as gauge, the edge mode takes values in $\Diff^-(\mathscr N)/\Diff_0(\mathscr N)_\circ$, a double cover of $\Diff(\Cp)$. 
\end{remark}

\section{Second-stage reduction: flux superselection}\label{sec:secondstage}

Here the main point is not to attempt an explicit reduction, but to analyse the superselection sectors and their relation to the constraints. Superselection sectors of gravitational subregions were also discussed in \cite{Camps2019}.

\subsection{Corner symmetries and the flux map}

The residual action on $\underline\C$ is that of the flux group
\[
\mathcal G_\partial\doteq \mathcal G/\Diff_0(\mathscr N)
\simeq\prod_{\pm}\Diff(\mathscr C^\pm)\ltimes C^\infty(\mathscr C^\pm),\qquad \mathfrak g_\partial\simeq\bigoplus_\pm\diff(\mathscr C^\pm)\ltimes C^\infty(\mathscr C^\pm),
\]
with $\Diff(\mathscr C^\pm)$ the orientation-preserving\footnote{If orientation-reversing diffeomorphisms of $\mathscr N$ were allowed, the quotient would only contain the pairs with the same orientation behaviour at the two corners.} diffeomorphisms of the corners, as in Section~\ref{sec:firststage}. Every pair of them is the restriction of an element of $\Diff_\parallel(\mathscr N)$.  The flux map is, by Theorem~\ref{thm:fluxmap},
\[
\langle\underline{h},(X,c)\rangle=-\oint_{\partial\mathscr N}\Big(\langle P,X\rangle+E\,c\Big),\qquad
P_a\doteq \epC(\pi_a-\pp_aa),\quad E\doteq \epC .
\]
Since the momentum map is equivariant, there are no cocycles to worry about. At each corner, the dual of the Lie algebra $\diff(\mathscr C)\ltimes C^\infty(\mathscr C)$ is (the smooth part of)
\[
\big(\Omega^1(\mathscr C)\otimes\dens(\mathscr C)\big)\times\dens(\mathscr C)\ni(P,E),\qquad
\langle(P,E),(X,c)\rangle=\int_{\mathscr C}\big(\langle P,X\rangle+E\,c\big),
\]
and the coadjoint action is generated by
\begin{equation}\label{eq:coadjoint}
(P,E)\ \longmapsto\ \big(\Lie_XP+E\,\dd c,\ \Lie_XE\big),
\end{equation}
as follows from the computation in the proof of Theorem~\ref{thm:fluxmap}. The factor $C^\infty(\mathscr C)$ represents corner Carrollian boosts (with the Dirichlet choice) or relative boosts  of the caps' normal (with the ADM-compatible choice, Section~\ref{sec:ADMchoice}), and \emph{not} supertranslations as in the extended BMS group, which is the ``same'' group with a different geometrical implementation. Vertical vector fields $f\ell$ with $f|_{\partial\mathscr N}\neq0$ move the corners and are therefore not in $\diff_\parallel(\mathscr N)$; the larger symmetry algebras of null boundaries in \cite{ChandrasekaranFlanaganPrabhu2018,ChandrasekaranPrabhu2019} contain them as supertranslations. See also \cite{CiambelliLeigh2022} for corner symmetry algebras.

\subsection{Coadjoint orbits}

Only positive densities $E>0$ are physically meaningful, since $E=\epC$ is the area of a spacelike sphere. By Moser's theorem \cite{Moser1965}, two positive densities on $S^2$ are related by a diffeomorphism (isotopic to the identity) if and only if they have the same total mass, i.e.\ the same area $\mathrm{Ar}(\mathscr C)=\int_{\mathscr C}E$. Thus, a coadjoint orbit is labelled by the total area together with an orbit of $P$ under the stabiliser of a density $E$ of that area, namely $\SDiff(\mathscr C,E)\ltimes C^\infty(\mathscr C)$, where $\SDiff(\mathscr C,E)\subset\Diff(\mathscr C)$ is the group of area-preserving diffeomorphisms. Writing
\[
w\doteq \frac{P}{E}=\pi-\dd a\in\Omega^1(\mathscr C),
\]
we have to study the equivalence classes
\[
w\sim\phi^*w+\dd c,\qquad \phi\in\SDiff(\mathscr C,E),\ c\in C^\infty(\mathscr C).
\]
Since $c$ is arbitrary, only the class of $w$ modulo exact forms matters, i.e.\ (since $H^1(S^2)=0$) the \emph{vorticity} $2$-form $\dd w=\dd\pi$, or equivalently the vorticity function
\[
F_\pi\doteq \frac{\dd\pi}{\epC},\qquad \int_{\mathscr C}F_\pi\,\epC=0 .
\]
Note that the edge mode drops out of $F_\pi$, which is boost invariant. These classes are precisely the coadjoint orbits of $\SDiff(\mathscr C,E)$, whose (regular) dual Lie algebra is
\[
\mathrm{Lie}(\SDiff(\mathscr C,E))^*=\Omega^1(\mathscr C)/\dd\Omega^0(\mathscr C).
\]
In terms of the flux map: an area-preserving vector field is Hamiltonian, $X=X_\psi$ with $\iota_{X_\psi}E=\dd\psi$, and
\[
\langle\underline{h},X_\psi\rangle=-\int_{\mathscr C}\langle P,X_\psi\rangle = \pm\int_{\mathscr C}\psi\,\dd\pi=\pm\int_{\mathscr C}F_\pi\,\psi\,\epC,
\]
with a sign depending on orientation conventions. Thus, the vorticity $F_\pi$ is the momentum map of $\SDiff(\mathscr C,E)$ w.r.t. the Hamiltonian action on the sphere.

The coadjoint orbits of $\SDiff$ of a closed surface have been studied since Arnold's work on ideal hydrodynamics \cite{ArnoldKhesin}, and for generic vorticities they have been classified by Izosimov, Khesin and Mousavi \cite{izosimov2016coadjointorbitssymplecticdiffeomorphisms,izosimov2017classification}, who relate them to the Morse theory of the vorticity function. For a simple Morse vorticity $F$, the orbit is determined by the \emph{measured Reeb graph} of $F$: the Reeb graph (on $S^2$), with the function $F$ on it and the push-forward of the area measure, which encodes the areas enclosed between level sets.

On $S^2$, every regular level curve bounds a disk and its circulation is determined by the measured Reeb graph. We denote this invariant by $\Gamma(F_\pi)$.
For the group $\Diff(\mathscr C)\ltimes C^\infty(\mathscr C)$, the ``hydrodynamical group'', the resulting classification of the positive-area coadjoint orbits on $S^2$ by the total area and the measured Reeb graph of the vorticity is due to Donnelly, Freidel, Moosavian and Speranza \cite[Secs.~3--4]{DonnellyFreidelMoosavianSperanza}.

Summarising, a (generic) coadjoint orbit of $\diff(\mathscr C)\ltimes C^\infty(\mathscr C)$ in $\big(\Omega^1(\mathscr C)\otimes\dens(\mathscr C)\big)\times\dens(\mathscr C)$ is labelled by $\big(\mathrm{Ar}(\mathscr C),\Gamma(F_\pi)\big)$. (Since the measured Reeb graph contains the total area, one could omit $\mathrm{Ar}(\mathscr C)$ from the label.) The superselection sectors of null GR on $\mathscr N$ are labelled by a pair of such orbits, one per corner.

\begin{remark}[Singular vorticities]
It is in principle also possible to consider certain distributional values of the momentum map $F_\pi$ of $\SDiff(S^2)$, describing point and line vortices on $S^2$. Such orbits are natural from the point of view of the dual pairs of \cite{HallerVizman}, where conditions for their integrality are also discussed; this might give hints on the quantisation of the corner degrees of freedom (pre-quantisability).
\end{remark}

\subsection{Superselection and the constraints: memory}\label{sec:memory}

In Yang--Mills theory the coadjoint orbits are clearly related to the Gauss constraint: the fluxes are the corner piece of the momentum map extending the constraint in the presence of corners, and the corner data are the initial/final data necessary to solve the Gauss constraint as a first-order differential equation on $\mathscr N$: Since $\pp_uE=(\text{radiative data})$, the superselection labels $E^-$ and $E^+$ cannot be chosen independently at given radiative data.

In the \emph{abelian case} (Maxwell theory) one can fix the \emph{value} of the electric flux, and the phenomenon we outlined gives us \emph{memory as a superselection label} \cite[Sect. 7.1]{Riello_Schiavina_null}.

{In the non-Abelian case, matters are more complicated due to the nonlinearity of the flux \emph{orbits} labeling the superselection sectors (which are instead points in the Abelian case). We can see two ways of making a fully equivariant statement about memory.
\begin{enumerate}
    \item[Option 1] focus on sectors where the initial (or final) flux vanishes, in which case memory coincides with the final flux and as such gives both a momentum map (pre-second stage reduction) and a superselection label (post-second stage reduction) \cite[Sect. 7.2]{Riello_Schiavina_null}.
    \item[Option 2]  using covariantly constant gauge parameters ($\mathcal{L}_\ell\xi + [A_\ell, \xi ] =0$), one uses Gauss's law to provide a matching between initial and final fluxes (memory). 
\end{enumerate}
{After the first-stage reduction Option~2 is Hamiltonian: in the gauge $A_u=0$, reached by gauge transformations trivial at $\Cm$, covariantly constant parameters are $u$-independent and field independent, and form the diagonal subgroup of the flux group, whose momentum map is the memory. Since this subgroup is not normal in the non-abelian flux group, the resulting balance law relates representatives of the fluxes rather than orbit labels.}}

{The Damour constraint also gives a balance law. By Equation~\eqref{eq:damour-transport}, for any horizontal vector field $X$ with $\Lie_\ell X=0$ (which exists since $b=0$),
\[
\int_{\Cp}\epC\,\pi_aX^a-\int_{\Cm}\epC\,\pi_aX^a=-\int_{\mathscr N}\epN\,X^a(D_b-\pi_b)\sigma_a{}^b .
\]
The transported vector fields $X$ generate the $u$-independent diffeomorphisms, i.e.\ the diagonal subgroup of $\Diff(\Cm)\times\Diff(\Cp)$ which is quotiented in Proposition~\ref{prop:sector}(i), below. {By Theorem~\ref{thm:fluxmap}, with $\oint_{\partial\mathscr N}=\int_{\Cp}-\int_{\Cm}$, the momentum map of this subgroup is
\[
\langle\underline h,X\rangle=R_X+\oint_{\partial\mathscr N}\epC\,X[a],\qquad R_X\doteq\int_{\mathscr N}\epN\,X^a(D_b-\pi_b)\sigma_a{}^b .
\]
The radiative flux $R_X$ is a finite-distance analogue of the angular momentum balance underlying spin memory at null infinity \cite{PasterskiStromingerZhiboedov2016,FlanaganNichols2017}. The edge-mode term is not removed by fixing $\ell$. It vanishes on the slice $a^\pm=0$ of Proposition~\ref{prop:sector}, and only there does the momentum map of the diagonal subgroup equal the radiative flux.} This is the analogue of Option~2 above: on the slice of Lemma~\ref{lem:slice}, where $\ell=\ell_*$ is fixed, the transported vector fields are field independent.

Hence, as in non-abelian Yang--Mills theory, and unlike in the abelian case \cite[Sect.~7.1]{Riello_Schiavina_null}, where the coadjoint orbits are points, the balance law relates representatives of the fluxes, not orbit labels. In contrast with non-abelian Yang--Mills theory, Option~1 has no direct analogue here: since corner boosts act by $P\mapsto P+E\,\dd c$, the orbit of vanishing vorticity is not a point, and the initial representatives $\pi^-=\dd c$, which all lie in it, have final vorticities $-\dd r\wedge\dd c/r^2$.

{For instance, let $\sigma=0$. Then the Damour equation gives $E^+\pi^+=E^-\pi^-$, after identifying the cuts along the generators, and by Lemma~\ref{lem:ray-bvp} the densities $E^\pm>0$ are arbitrary. Let $r\doteq E^+/E^-$ be non-constant, and work on the slice $a^\pm=0$, where $P^\pm=E^\pm\pi^\pm$. The final representatives $\pi^+=0$ and $\pi^+=\dd f$ lie in the same coadjoint orbit $\mathcal O^+$, because they are related by the corner boost $c=f$ at $\Cp$, which acts by $P^+\mapsto P^++E^+\dd c$. The corresponding initial representatives are $\pi^-=0$ and $\pi^-=r\,\dd f$, with vorticities $0$ and $\dd r\wedge\dd f/E^-$, which in general lie in different orbits. Hence $\mathcal O^+$ does not determine $\mathcal O^-$, and the superselection sectors are labelled by pairs of orbits that jointly meet the image of the flux map (Proposition~\ref{prop:sector}).}

}

The Raychaudhuri constraint behaves differently, since it is \emph{second order} when written in terms of the area elements that enter the superselection labels, $\Lie_\ell^2\epN=-\sigma_a{}^b\sigma_b{}^a\epN$. Therefore, at least from a counting perspective in a neighbourhood of a solution (a ``thick sandwich'' problem), $\epC^+$ and $\epC^-$ can a priori be chosen independently. {In this sense, although the Damour equation gives a balance law for the angular momentum aspect, the Raychaudhuri equation gives none for the area: at fixed admissible conformal data, and with the corner expansions unrestricted, the two positive corner area densities can be prescribed independently, while prescribing a corner expansion adds a condition relating them. The densities $E^\pm$ are representatives; the invariant superselection labels are the total areas $\mathrm{Ar}(\mathscr C^\pm)$, together with the orbit data of Section~\ref{sec:secondstage}.}

Note also that the area elements are not the generators of the residual corner symmetries associated with the Raychaudhuri constraint: these would be the vertical diffeomorphisms, which vanish at the corners. As will be shown in detail in Section \ref{sec:proof-ambiguities}, with the Dirichlet choice, the area elements generate the corner Carrollian boosts, while with the ADM-compatible choice, they generate the relative boosts  of the normal of the caps, while the boosts  of $\ell$ at the corners are realised by the normal jets of the vertical diffeomorphisms (Remark~\ref{rmk:normaljets}).

However, the absence of area memory should not be confused with the null surface expansion memory of \cite{Adami2021}. To compare the two, work along a single generator in the coordinates of Section~\ref{sec:constraints}, where $\ell=\pp_u$ and $\theta\,\epC=\pp_u\epC$, and write $m\doteq\sigma_a{}^b\sigma_b{}^a\geq0$ as in Lemma~\ref{lem:ray-bvp}; since $\sigma$ is $h$-symmetric, $m$ is the squared norm of the shear and vanishes only where $\sigma=0$. The Raychaudhuri equation~\eqref{eq:ray-transport} reads $\pp_u(\theta\epC)=-m\,\epC$, and integrating it over $[0,1]$ gives the balance law
\begin{equation}\label{eq:ray-balance}
(\theta\epC)\big|_{\Cp}-(\theta\epC)\big|_{\Cm}=-\int_0^1\dd u\;m\,\epC .
\end{equation}
For the change in area, integrate $\pp_u\epC=\theta\epC$ over $[0,1]$, and write $(\theta\epC)(u)$ as $(\theta\epC)|_{\Cp}+\int_u^1m\,\epC$, or as $(\theta\epC)|_{\Cm}-\int_0^um\,\epC$. Exchanging the order of the two integrations gives, respectively,
\begin{equation}\label{eq:area-balance}
\epC\big|_{\Cp}-\epC\big|_{\Cm}
=(\theta\epC)\big|_{\Cp}+\int_0^1\dd u\;u\,m\,\epC
=(\theta\epC)\big|_{\Cm}-\int_0^1\dd u\,(1-u)\,m\,\epC .
\end{equation}
Neither expression determines the change in area from the radiative data alone: each contains the expansion at one corner, and the area density itself appears under the integral. In our phase space the independent data are the corner area densities $E^\pm$, and the corner expansions are functions of them. Indeed, $\epC=E^-z_-+E^+z_+$ by Lemma~\ref{lem:ray-bvp}, and the Wronskian of $z_\pm$ gives $z_-'(1)=-z_+'(0)<0$, so that
\begin{equation}\label{eq:corner-expansions}
(\theta\epC)\big|_{\Cm}=E^-z_-'(0)+E^+z_+'(0),\qquad
(\theta\epC)\big|_{\Cp}=E^+z_+'(1)-E^-z_+'(0).
\end{equation}
Hence the expansion is not an independent datum, nor a component of the flux map $\underline h$. Prescribing it at one corner is an additional condition, which fixes the ratio $E^+/E^-$ in terms of the conformal class, generator by generator, whenever it can be imposed at all.

In \cite{Adami2021} such a condition is imposed: the horizon is assumed to be stationary, with vanishing expansion, at early and late Killing times $v\to\mp\infty$, and to second order in the news this gives $\Delta\Omega=\int\dd v\,\Omega\,N_{AB}N^{AB}/\kappa\geq0$ \cite[Eq.~(8.6)]{Adami2021}. The corresponding condition at our final corner is $\theta|_{\Cp}=0$. By \eqref{eq:area-balance}, it gives
\begin{equation}\label{eq:expansion-memory}
\epC\big|_{\Cp}-\epC\big|_{\Cm}=\int_0^1\dd u\;u\,m\,\epC\ \geq0 ,
\end{equation}
with equality if and only if $\sigma=0$ along the generator. 

Equation~\eqref{eq:expansion-memory} is in fact the formula of \cite{Adami2021}, written in dressing time. In their stationary background $\theta=0$, so the dressing time is affine, and it is related to the Killing time by $u=e^{\kappa v}/\kappa$, now with $u\in(0,\infty)$ instead of $[0,1]$. Then $\pp_v=\kappa u\,\pp_u$, the shear rescales as $\sigma_v=\kappa u\,\sigma_u$, and $u\,m_u\,\dd u=\kappa^{-1}m_v\,\dd v$: the weight $u$ becomes $1/\kappa$. On $[0,U]$, the boundary term of \eqref{eq:area-balance} is $U(\theta\epC)|_{u=U}=\kappa^{-1}(\Theta_v\epC)|_{u=U}$, which vanishes as $U\to\infty$ by their late-time condition. The perturbation changes this relation between $u$ and $v$ only at second order in the news, which affects $\Delta\Omega$ only at fourth order.

The same change of variables shows why \cite{Adami2021} can impose stationarity at both ends, while we cannot. On our segment, $\theta|_{\Cm}=\theta|_{\Cp}=0$ would give $\int_0^1m\,\epC\,\dd u=0$ by \eqref{eq:ray-balance}, and hence $\sigma=0$ throughout $\mathscr N$. This does not depend on the dressing-time gauge, since boosts rescale the expansion at the corners by a positive factor. Their early-time condition, by contrast, is imposed where the Killing generator $\pp_v=\kappa u\,\pp_u$ degenerates. There $\Theta_v=\kappa u\,\theta\to0$ for any finite $\theta$, so the condition holds automatically, and only the late-time condition restricts the data. Without such a condition, the corner areas remain independent superselection labels.

The Damour balance law above is instead the counterpart of the null surface spin memory of \cite{Adami2021}, whose leading term is likewise sourced by the divergence of the shear \cite[Eq.~(8.8)]{Adami2021}.

\subsection{The fully reduced phase space}
{
{We now state precisely what the second stage establishes, and under which assumptions.
\subsubsection{Regularity assumptions}
By Proposition~\ref{prop:nondeg}, $\underline\Omega^\flat:T\underline\C\to T^*\underline\C$, $\mathbb V\mapsto\II_{\mathbb V}\underline\Omega$, is injective. It is not surjective onto the cotangent spaces, so not every smooth function on $\underline\C$ has a Hamiltonian vector field. We therefore consider 
\begin{definition}
    A function on $\underline{\C}$ is said to be \emph{admissible} iff
    \[
    \mathfrak A(\underline\C)\doteq\big\{f\in C^\infty(\underline\C):\ \text{there is a smooth vector field }\mathbb X_f\text{ with }\II_{\mathbb X_f}\underline\Omega=\delta f\big\},\qquad \{f,g\}\doteq\underline\Omega(\mathbb X_f,\mathbb X_g),
    \]
    where $\mathbb X_f$ is unique by weak non-degeneracy.
\end{definition}
 This is the weak Poisson structure induced by a weakly symplectic form \cite{NeebSahlmannThiemann2015} (cf.\ the partial Poisson structures of \cite{PelletierCabau}). The same definitions apply to any $\mathcal G_\partial$-invariant open subset of $\underline\C$.

\begin{assumption}[Second-stage regularity]\label{hyp:regular}
An open $\mathcal G_\partial$-invariant subset $\mathcal U\subset\underline\C$ is \emph{regular} if:
\begin{enumerate}[label=(\arabic*)]
\item $\mathcal G_\partial$ acts freely on $\mathcal U$, the quotient $\mathcal U/\mathcal G_\partial$ is a Fr\'echet manifold, and $q:\mathcal U\to\mathcal U/\mathcal G_\partial$ is a principal $\mathcal G_\partial$-bundle;
\item for every coadjoint orbit $\mathcal O\subset\mathfrak g_\partial^*$ meeting $\underline h(\mathcal U)$, the set $\mathcal U_{\mathcal O}\doteq\underline h^{-1}(\mathcal O)\cap\mathcal U$ is a submanifold of $\mathcal U$, with $T_x\mathcal U_{\mathcal O}=(\dd\underline h_x)^{-1}\big(T_{\underline h(x)}\mathcal O\big)$, where $T_\mu\mathcal O$ is spanned by the coadjoint generators~\eqref{eq:coadjoint}, and $\mathcal U_{\mathcal O}/\mathcal G_\partial$ is a manifold;
\item the $\mathcal G_\partial$-orbits in $\mathcal U$ are symplectically closed: $(\ker\dd\underline h_x)^{\underline\Omega}=\mathfrak g_\partial\cdot x$ for all $x\in\mathcal U$.
\end{enumerate}
\end{assumption}

The inclusion $\mathfrak g_\partial\cdot x\subset(\ker\dd\underline h_x)^{\underline\Omega}$ always holds, since $\II_{\rho(\xi)}\underline\Omega=\delta\langle\underline h,\xi\rangle$. Condition (R3) is the second-stage analogue of the symplectic closedness of the constraint orbits, which at the first stage we proved directly (Proposition~\ref{prop:nondeg} and Remark~\ref{rmk:closedness}). At the second stage we do not prove it, and (R1)--(R3) are assumptions. In particular, we do not invoke the general theory of \cite{DiezRudolph2024}.

\begin{proposition}[Second-stage reduction]\label{prop:secondstage}
\leavevmode
\begin{enumerate}[label=(\roman*)]
\item $(\mathfrak A(\underline\C),\{\cdot,\cdot\})$ is a Poisson algebra, with $\mathbb X_{\{f,g\}}=[\mathbb X_g,\mathbb X_f]$. The $\mathcal G_\partial$-invariant admissible functions form a Poisson subalgebra $\mathfrak A(\underline\C)^{\mathcal G_\partial}$. Their Hamiltonian vector fields are $\mathcal G_\partial$-invariant and tangent to the level sets of $\underline h$.
\item Let $\mathcal U$ be regular. Then $\mathfrak A_{\mathrm{red}}\doteq\{F\in C^\infty(\mathcal U/\mathcal G_\partial):\ q^*F\in\mathfrak A(\mathcal U)\}$, with the bracket defined by $q^*\{F,G\}_{\mathrm{red}}\doteq\{q^*F,q^*G\}$, is a Poisson algebra. Its Hamiltonian vector fields $\dd q(\mathbb X_{q^*F})$ are tangent to the sectors $\underline{\mathcal S}_{\mathcal O}\doteq\mathcal U_{\mathcal O}/\mathcal G_\partial$.
\item Let $\mathcal U$ be regular, and $x\in\mathcal U_{\mathcal O}$. For $\mathbb V,\mathbb W\in T_x\mathcal U_{\mathcal O}$, choose $\xi_{\mathbb V},\xi_{\mathbb W}\in\mathfrak g_\partial$ with $\dd\underline h(\mathbb V)=\dd\underline h(\rho(\xi_{\mathbb V}))$ and $\dd\underline h(\mathbb W)=\dd\underline h(\rho(\xi_{\mathbb W}))$. Then
\[
\omega_{\mathcal O}(\mathbb V,\mathbb W)\doteq\underline\Omega(\mathbb V,\mathbb W)-\big\langle\underline h(x),[\xi_{\mathbb V},\xi_{\mathbb W}]\big\rangle
\]
is a well-defined closed $2$-form on $\mathcal U_{\mathcal O}$, with $\ker(\omega_{\mathcal O})_x=\mathfrak g_\partial\cdot x$. It therefore descends to a weakly symplectic form on $\underline{\mathcal S}_{\mathcal O}$, and on $\underline{\mathcal S}_{\mathcal O}$ the bracket of $\mathfrak A_{\mathrm{red}}$ is computed by it: $\{F,G\}_{\mathrm{red}}=\omega_{\mathcal O}(\mathbb X_{q^*F},\mathbb X_{q^*G})$.
\end{enumerate}
\end{proposition}

\begin{proof}
(i) Let $f,g\in\mathfrak A(\underline\C)$. Since $\underline\Omega$ is closed, $\LL_{\mathbb X_g}\underline\Omega=\delta\II_{\mathbb X_g}\underline\Omega=0$, and $\{f,g\}=\delta f(\mathbb X_g)=\mathbb X_g f$. Hence
\[
\II_{[\mathbb X_g,\mathbb X_f]}\underline\Omega=\LL_{\mathbb X_g}\II_{\mathbb X_f}\underline\Omega=\LL_{\mathbb X_g}\delta f=\delta\{f,g\},
\]
so that $\{f,g\}\in\mathfrak A(\underline\C)$ with $\mathbb X_{\{f,g\}}=[\mathbb X_g,\mathbb X_f]$. Antisymmetry is clear, and the Leibniz rule follows from $\mathbb X_{fg}=f\mathbb X_g+g\mathbb X_f$. For the Jacobi identity, let $J\doteq\{f,\{g,k\}\}+\{g,\{k,f\}\}+\{k,\{f,g\}\}$. Using $\{f,g\}=\mathbb X_gf=-\mathbb X_fg$ and $\mathbb X_{\{g,k\}}=[\mathbb X_k,\mathbb X_g]$, one finds $J=[\mathbb X_k,\mathbb X_g]f+[\mathbb X_f,\mathbb X_k]g+[\mathbb X_g,\mathbb X_f]k=-2J$, whence $J=0$. If $\Phi$ is the action of an element of $\mathcal G_\partial$ and $\Phi^*f=f$, then $\II_{\Phi^*\mathbb X_f}\underline\Omega=\Phi^*\delta f=\delta f$, so that $\Phi^*\mathbb X_f=\mathbb X_f$ by uniqueness. Hence, for invariant $f$ and $g$, $\{f,g\}=\underline\Omega(\mathbb X_f,\mathbb X_g)$ is invariant. Finally, $\mathbb X_f\langle\underline h,\xi\rangle=\underline\Omega(\rho(\xi),\mathbb X_f)=-\rho(\xi)f=0$ for invariant $f$.

(ii) For $F\in\mathfrak A_{\mathrm{red}}$, $q^*F$ is invariant, so $\mathbb X_{q^*F}$ is $\mathcal G_\partial$-invariant by (i), and it is $q$-related to a vector field on $\mathcal U/\mathcal G_\partial$ by (R1). The bracket $\{q^*F,q^*G\}$ is invariant by (i), hence of the form $q^*\{F,G\}_{\mathrm{red}}$, and the Poisson algebra axioms follow from (i). Since $\dd\underline h(\mathbb X_{q^*F})=0$, $\mathbb X_{q^*F}$ is tangent to $\mathcal U_{\mathcal O}$ by (R2), and $\dd q(\mathbb X_{q^*F})$ is tangent to $\underline{\mathcal S}_{\mathcal O}$.

(iii) The element $\xi_{\mathbb V}$ is determined up to the stabiliser $\mathfrak g_\mu$ of $\mu=\underline h(x)$ under the coadjoint action, and $\langle\mu,[\eta,\zeta]\rangle=0$ for $\eta\in\mathfrak g_\mu$ and all $\zeta$. Hence $\omega_{\mathcal O}$ does not depend on the choices. Write $\mathbb V=\mathbb V_0+\rho(\xi_{\mathbb V})$ and $\mathbb W=\mathbb W_0+\rho(\xi_{\mathbb W})$, with $\mathbb V_0,\mathbb W_0\in\ker\dd\underline h_x$. Since $\II_{\rho(\xi)}\underline\Omega=\delta\langle\underline h,\xi\rangle$ vanishes on $\ker\dd\underline h$, and $\underline\Omega(\rho(\xi),\rho(\eta))=\langle\underline h,[\xi,\eta]\rangle$ by equivariance,
\[
\omega_{\mathcal O}(\mathbb V,\mathbb W)=\underline\Omega(\mathbb V_0,\mathbb W_0).
\]
As $\mathbb W_0$ ranges over all of $\ker\dd\underline h_x\subset T_x\mathcal U_{\mathcal O}$, $\mathbb V\in\ker(\omega_{\mathcal O})_x$ if and only if $\mathbb V_0\in(\ker\dd\underline h_x)^{\underline\Omega}$, i.e.\ by (R3) if and only if $\mathbb V_0\in\mathfrak g_\partial\cdot x$, i.e.\ if and only if $\mathbb V\in\mathfrak g_\partial\cdot x$. The form $\omega_{\mathcal O}$ is the sum of the pullback of $\underline\Omega$ and the pullback along $\underline h$ of the Kirillov--Kostant--Souriau form of $\mathcal O$ (cf.\ the proof of Proposition~\ref{prop:sector}), hence closed, and it is $\mathcal G_\partial$-invariant. Since its kernel is the vertical distribution of $\mathcal U_{\mathcal O}\to\underline{\mathcal S}_{\mathcal O}$, it descends to a closed, weakly non-degenerate form on $\underline{\mathcal S}_{\mathcal O}$. Finally, $\dd\underline h(\mathbb X_{q^*F})=0$, so that one may take $\xi_{\mathbb X_{q^*F}}=0$, and $\omega_{\mathcal O}(\mathbb X_{q^*F},\mathbb X_{q^*G})=\{q^*F,q^*G\}$.
\end{proof}

By the Damour equation, the two orbits $\mathcal O^\pm$ of a sector are not independent at given radiative data: the sectors are labelled by pairs of coadjoint orbits that jointly meet the image of the flux map. Proposition~\ref{prop:secondstage} does not assert that the Hamiltonian vector fields of $\mathfrak A_{\mathrm{red}}$ span the tangent spaces of the sectors; in this sense, the identification of the sectors with the symplectic leaves of the reduced Poisson structure is conditional on that additional property.\footnote{For example, at configurations with non-trivial stabilisers, e.g.\ $u$-independent round data with $\pi=a=0$, which are fixed by the diagonal $SO(3)$, (R1) fails.} 
}
} 
Each sector carries the two radiative degrees of freedom of the bulk.

\subsubsection{Regular superselection sectors}
{We now describe the symplectic structure of a single sector explicitly. We use the slice of Lemma~\ref{lem:slice}, with coordinates $(u,x^A)$ adapted to $\ell_*=\pp_u$ as in Section~\ref{sec:constraints}, and $u=\mathcal U_*\in[0,1]$. Transporting along the generators, we identify all cuts $\{u=\mathrm{const}\}$, and in particular both corners, with $\mathscr S\simeq S^2$. Then $\epC$ is a $u$-dependent density on $\mathscr S$, and $\epN=\dd u\wedge\epC$.}

{Denote by $[h]$ the conformal class of $h$, i.e.\ $h$ up to $h\mapsto e^{2f}h$ with $f\in C^\infty(\mathscr N)$; in coordinates, $[h]$ is represented by $\tilde q_{AB}$ above. The tensors $\sigma_a{}^b$ and $\ogamma_a{}^b$ are the trace-free parts of $\tfrac12(\Lie_\ell h_{ac})h^{cb}$ and of $\delta h_{ac}h^{cb}$, so they only depend on $[h]$ and on its variation. Hence so do $m=\sigma_a{}^b\sigma_b{}^a$, the solutions $z_\pm$ of Lemma~\ref{lem:ray-bvp}, and the kernel $G$ of Equation~\eqref{eq:gamma-solution}. The rest of $h$ is carried by $\epC$, and $\gamma=2\,\delta\epC/\epC$. We write $E^\pm\doteq\epC|_{\mathscr C^\pm}$ for the corner area densities. On the slice $a^\pm=0$ used below, the corner fluxes are $P^\pm=(\epC\pi)|_{\mathscr C^\pm}$. In terms of $\epC\pi$, the Damour equation \eqref{eq:damour-transport} is the linear transport equation
\begin{equation}\label{eq:damour-Pi}
\Lie_\ell(\epC\pi_a)=\sigma_a{}^b\,\epC\pi_b-\epC\,q_a{}^cD_b\sigma_c{}^b .
\end{equation}
Its solution with datum $P^+$ at $\Cp$ determines $P^-$ as an affine function of $P^+$.}

\begin{proposition}[Symplectic structure of a superselection sector]\label{prop:sector}
{Let $\mathcal O^\pm$ be coadjoint orbits of $\Diff(\mathscr C^\pm)\ltimes C^\infty(\mathscr C^\pm)$, and let
\[
\mathcal Z(\mathcal O^+,\mathcal O^-)\doteq\big\{([h],E^-,E^+,P^+):\ (P^+,E^+)\in\mathcal O^+,\ (P^-,E^-)\in\mathcal O^-\big\}.
\]
Here $[h]$ ranges over the conformal classes without conjugate points along the generators (Lemma~\ref{lem:ray-bvp}), $E^\pm$ over the positive densities on $\mathscr S$, and $P^+$ over the density-valued $1$-forms on $\mathscr S$. The area density and $P^-$ are not independent: they are the functions of these data given by the Raychaudhuri equation,
\begin{equation}\label{eq:sector-epC}
\epC(u)=z_-(u)\,E^-+z_+(u)\,E^+ ,
\end{equation}
and by the Damour equation \eqref{eq:damour-Pi}, respectively. Then:
\begin{enumerate}[label=(\roman*)]
\item The superselection sector $\underline h^{-1}(\mathcal O^+\times\mathcal O^-)/\mathcal G_\partial$ is $\mathcal Z(\mathcal O^+,\mathcal O^-)/\Diff(\mathscr S)$, where $\Diff(\mathscr S)$ acts by $u$-independent diffeomorphisms, $(u,x)\mapsto(u,\phi(x))$.
\item The symplectic form of the sector pulls back to $\mathcal Z(\mathcal O^+,\mathcal O^-)$ as
\begin{gather}
\omega=\Omega_{\mathrm{bulk}}+\omega_{\mathcal O^+}-\omega_{\mathcal O^-},\label{eq:sector-form}\\
\Omega_{\mathrm{bulk}}=\frac14\int_{\mathscr N}\epN\Big(\Lie_\ell\ogamma_a{}^b+\gamma\,\sigma_a{}^b\Big)\wedge\ogamma_b{}^a,\qquad\gamma=\frac{2\,\delta\epC}{\epC}.\label{eq:Omega-bulk}
\end{gather}
In other words, $\Omega_{\mathrm{bulk}}$ is the pullback of \eqref{eq:Omega1-gamma} along \eqref{eq:sector-epC}. In particular, $\epC$ and $\delta\epC$ are a function and a $1$-form on $\mathcal Z(\mathcal O^+,\mathcal O^-)$, the latter given by \eqref{eq:gamma-solution}.
\item {If $\mathcal Z(\mathcal O^+,\mathcal O^-)$ lies in a regular subset (Assumption~\ref{hyp:regular}), then $\ker\big(\omega|_{T_z\mathcal Z}\big)=T_z\big(\Diff(\mathscr S)\cdot z\big)$ for all $z\in\mathcal Z(\mathcal O^+,\mathcal O^-)$, so that $\omega$ descends to a weakly symplectic form on the sector.}
\end{enumerate}
Here $\omega_{\mathcal O}$ denotes the Kirillov--Kostant--Souriau form of the orbit $\mathcal O$ at the point $(P,E)$. For $(X,c)\in\diff(\mathscr C)\ltimes C^\infty(\mathscr C)$, let
\[
\mathbb V_{(X,c)}\doteq\big(\Lie_XP+E\,\dd c,\ \Lie_XE\big)\in T_{(P,E)}\mathcal O
\]
be the tangent vector generated by the coadjoint action \eqref{eq:coadjoint}; every tangent vector to $\mathcal O$ is of this form. Then
\begin{equation}\label{eq:KKS-corner}
\omega_{\mathcal O}\big(\mathbb V_{(X,c)},\mathbb V_{(Y,e)}\big)
=\int_{\mathscr C}\Big(\big\langle P,[X,Y]\big\rangle+E\,\big(X[e]-Y[c]\big)\Big),
\end{equation}
i.e.\ $\big\langle(P,E),[(X,c),(Y,e)]\big\rangle$, with the bracket of Section~\ref{sec:diffeosP}.}
\end{proposition}

\begin{proof}
{\emph{Residual action.} By Theorem~\ref{thm:firststage} and Lemma~\ref{lem:slice}, a point of $\underline\C$ is a pair $(\varphi_*,\psi^+)$, with $\varphi_*\in\C_*$ (including the edge modes $a^\pm$) and $\psi^+\in\Diff(\Cp)$. Let $(\chi^-,\chi^+)\in\Diff(\Cm)\times\Diff(\Cp)$, let $\bar\chi^-$ be $\chi^-$ transported to $\Cp$ along the generators of $\ell_*$, and let $\tilde\chi(u,x)\doteq(u,\chi^-(x))$. Then $\tilde\chi$ preserves $\ell_*$ and $\mathcal U_*$, hence $\mathcal S_*$. Write the action of a representative $\chi\in\Diff_\parallel(\mathscr N)$ as $\psi\chi=\tilde\chi\circ(\tilde\chi^{-1}\psi\chi)$, where $\tilde\chi^{-1}\psi\chi\in\Diff^-(\mathscr N)$. Hence
\[
(\varphi_*,\psi^+)\cdot(\chi^-,\chi^+)=\big(\tilde\chi^*\varphi_*,\ (\bar\chi^-)^{-1}\circ\psi^+\circ\chi^+\big),
\]
while the corner Carrollian boosts shift $a^\pm$. Thus every $\mathcal G_\partial$-orbit meets the gauge slice $\{\psi^+=\mathrm{id},\ a^\pm=0\}$. Two points of this slice lie in the same orbit if and only if they are related by $\chi^+=\bar\chi^-$, i.e.\ by a $u$-independent diffeomorphism. On the slice, the flux map is $\underline h=\big((P^+,E^+),(P^-,E^-)\big)$ with $P^\pm=(\epC\pi)|_{\mathscr C^\pm}$, so its intersection with $\underline h^{-1}(\mathcal O^+\times\mathcal O^-)$ is $\mathcal Z(\mathcal O^+,\mathcal O^-)$. This proves (i).}

{\emph{The form.} On vectors tangent to the gauge slice, $\delta a^\pm=0$ and the Maurer--Cartan form $\mathcal Y^+$ vanishes. Hence the corner terms of \eqref{eq:Omega1} drop out, and the pullback of $\underline\Omega$ is its bulk term, which is \eqref{eq:Omega1-gamma}. Pulling it back along \eqref{eq:sector-epC} gives \eqref{eq:Omega-bulk}. Next, let $\mathbb V,\mathbb W$ be tangent to $\underline h^{-1}(\mathcal O^+\times\mathcal O^-)$ at a point $x$. Choose $\xi=(X,c)$ and $\eta=(Y,e)$ in $\mathfrak g_\partial$ such that $\dd\underline h(\mathbb V)=\dd\underline h(\rho(\xi))$ and $\dd\underline h(\mathbb W)=\dd\underline h(\rho(\eta))$. Then $\mathbb V-\rho(\xi)$ and $\mathbb W-\rho(\eta)$ are tangent to $\underline h^{-1}(\underline h(x))$, and \eqref{eq:momentummap-convention}--\eqref{eq:equivariance-convention} give
\[
\underline\Omega(\mathbb V,\mathbb W)=\underline\Omega\big(\mathbb V-\rho(\xi),\mathbb W-\rho(\eta)\big)+\langle\underline h,[\xi,\eta]\rangle .
\]
The first term is the point-reduced form, so the form of the sector pulls back to $\underline\Omega(\mathbb V,\mathbb W)-\langle\underline h,[\xi,\eta]\rangle$. With $\langle\underline h,(X,c)\rangle=-\oint(\langle P,X\rangle+E\,c)$,
\[
-\langle\underline h,[\xi,\eta]\rangle=\oint_{\partial\mathscr N}\Big(\langle P,[X,Y]\rangle+E\big(X[e]-Y[c]\big)\Big),
\]
which is $\omega_{\mathcal O^+}-\omega_{\mathcal O^-}$ by \eqref{eq:KKS-corner}, since $\oint_{\partial\mathscr N}=\int_{\Cp}-\int_{\Cm}$.}

{\emph{Kernel of the sector form.} Let $\mathcal U_{\mathcal O}=\underline h^{-1}(\mathcal O^+\times\mathcal O^-)\cap\mathcal U$. By the computation above, $\omega$ is the restriction to $T\mathcal Z$ of the form $\omega_{\mathcal O}$ of Proposition~\ref{prop:secondstage}(iii), whose kernel is $\mathfrak g_\partial\cdot z$. Since every $\mathcal G_\partial$-orbit meets the gauge slice, $T_z\mathcal U_{\mathcal O}=T_z\mathcal Z+\mathfrak g_\partial\cdot z$. Hence, if $\mathbb V\in T_z\mathcal Z$ annihilates $T_z\mathcal Z$, it annihilates $T_z\mathcal U_{\mathcal O}$, and $\mathbb V\in\mathfrak g_\partial\cdot z\cap T_z\mathcal Z$. By the formula for the residual action, the generator of $(X^-,X^+,c^-,c^+)$ is tangent to the slice $\{\psi^+=\mathrm{id},\ a^\pm=0\}$ if and only if $X^+=\bar X^-$ and $c^\pm=0$, i.e.\ if and only if it generates a $u$-independent diffeomorphism. This proves (iii).}

{\emph{The KKS form is well defined.} The identities $\int(\Lie_YP)(X)=-\int P([Y,X])$ and $\int(\Lie_YE)\,c=-\int E\,Y[c]$ give
\[
\omega_{\mathcal O}\big(\mathbb V_{(X,c)},\mathbb V_{(Y,e)}\big)=\int_{\mathscr C}\Big(\big\langle\mathbb V^P_{(Y,e)},X\big\rangle+\mathbb V^E_{(Y,e)}\,c\Big),
\]
where $\mathbb V^P$ and $\mathbb V^E$ denote the two components of $\mathbb V$. Hence \eqref{eq:KKS-corner} depends on $(Y,e)$ only through $\mathbb V_{(Y,e)}$, and, by antisymmetry, on $(X,c)$ only through $\mathbb V_{(X,c)}$.}
\end{proof}

\begin{remark}[Structure of $\Omega_{\mathrm{bulk}}$]\label{rmk:bulk-structure}
{Since $\epN=\dd u\wedge\epC$ and $\gamma\,\epC=2\,\delta\epC$, Equation~\eqref{eq:Omega-bulk} reads
\[
\Omega_{\mathrm{bulk}}=\frac14\int_{\mathscr N}\epN\,\Lie_\ell\ogamma_a{}^b\wedge\ogamma_b{}^a+\frac12\int_0^1\dd u\int_{\mathscr S}\delta\epC\wedge\sigma_a{}^b\ogamma_b{}^a .
\]
By \eqref{eq:gamma-solution}, $\delta\epC(u)=z_-(u)\,\delta E^-+z_+(u)\,\delta E^++\int_0^1G(u,s)\,\big(\sigma_c{}^d\Lie_\ell\ogamma_d{}^c\,\epC\big)(s)\,\dd s$. Substituting,
\begin{align*}
\Omega_{\mathrm{bulk}}={}&\frac14\int_{\mathscr N}\epN\,\Lie_\ell\ogamma_a{}^b\wedge\ogamma_b{}^a
+\int_{\mathscr S}\big(\delta E^-\wedge\Lambda^-+\delta E^+\wedge\Lambda^+\big)\\
&+\frac12\int_{\mathscr S}\int_0^1\!\!\int_0^1G(u,s)\,\epC(s)\,\big(\sigma_c{}^d\Lie_\ell\ogamma_d{}^c\big)(s)\wedge\big(\sigma_a{}^b\ogamma_b{}^a\big)(u)\,\dd s\,\dd u,
\end{align*}
where $\Lambda^\pm\doteq\frac12\int_0^1z_\pm\,\sigma_a{}^b\ogamma_b{}^a\,\dd u$. The first term is an Ashtekar--Streubel form for the conformal class, weighted by the area density. The second couples the corner areas to the radiative data. The third is the non-local contribution of the Raychaudhuri equation along each generator. All three are ultralocal on $\mathscr S$: angular derivatives only enter through the Damour equation \eqref{eq:damour-Pi} and the orbit conditions.}
\end{remark}

\begin{remark}[Further gauge fixing]\label{rmk:sector-gauge}
{By Moser's theorem, the residual $\Diff(\mathscr S)$ can be used to set $E^+$ equal to a fixed density $E^+_\circ$ of area $\mathrm{Ar}(\Cp)$, leaving $\SDiff(\mathscr S,E^+_\circ)$. On such configurations $P^+=E^+_\circ\pi^+$. For area-preserving $X$ and $Y$, $\int E^+_\circ X[e]=0$, and \eqref{eq:KKS-corner} gives $\omega_{\mathcal O^+}(\mathbb V_{(X,c)},\mathbb V_{(Y,e)})=\int_{\Cp}E^+_\circ\,\pi^+([X,Y])$. This is the Kirillov--Kostant--Souriau form of the coadjoint orbit of the vorticity $F_{\pi^+}$ under $\SDiff(\mathscr S,E^+_\circ)$. It does not see the exact part of $\pi^+$, which is shifted by the boost directions $\mathbb V_{(0,c)}$. The exact part of $\pi^+$ enters the sector only through $P^-$, i.e.\ through the condition $(P^-,E^-)\in\mathcal O^-$ and the term $\omega_{\mathcal O^-}$. This is how the Damour balance law couples the two corners and the radiative data. Alternatively, the residual $\Diff(\mathscr S)$ can be reduced to $PSL(2,\mathbb C)$ by fixing the conformal class of $h$ at $\Cm$, as in Remark~\ref{rmk:mobius}(i).}
\end{remark}

\section{Corner ambiguities and the proof of Main Theorem~\texorpdfstring{\ref{thm:A}}{A}}\label{sec:proof-ambiguities}

In this section we discuss the ambiguity in the choice of corner terms for the presymplectic potential, and prove Theorem~\ref{thm:ambiguities}, the precise version of Main Theorem~\ref{thm:A}. In Section~\ref{sec:corner-ambiguities} we derive the Iyer--Wald potential on $\mathscr N$, compare it with the potential $\vartheta$ of Section~\ref{sec:symplecticdata}, and determine the corner terms needed to glue $\mathscr N$ to spacelike caps without leftover corner contributions; this leads to the three choices of Definition~\ref{def:choices}. In Section~\ref{sec:ADMchoice} we construct the KT space of the ADM-compatible choice, and in Section~\ref{sec:proof-thm-ambiguities} we treat the whole family of choices $\Omega_c$.

\subsection{A discussion of corner ambiguities}\label{sec:corner-ambiguities}

Given a Lagrangian $L\in \Omega^{n,0}(J^\infty F)$, where $F\to \mathscr{M}$ is the configuration bundle and $n=\dim\mathscr M$, the Euler--Lagrange form $EL\in \Omega^{n,1}$ and the presymplectic potential current $\theta_L\in \Omega^{n-1,1}$ are related by $\delta L = EL + \dd \theta_L$ \cite{Anderson1989,Takens1979}. Only the class of $\theta_L$ modulo $\dd$-exact terms is fixed by this equation: $\theta_L$ is defined up to $\dd\beta$, $\beta\in\Omega^{n-2,1}$. If the codimension-1 hypersurface $B\hookrightarrow \mathscr{M}$ on which we integrate --- here $B=\mathscr{N}$ null, or $B=\Sigma$ spacelike --- has a boundary, this ambiguity amounts to a choice of the corner contribution to the integrated potential $\Theta = \int_B \theta_L$. If instead we modify the Lagrangian by a boundary term, $L\mapsto L' = L + \dd\ell$, the potential current is modified by a $\delta$-exact term, $\theta_L \mapsto \theta_L + \delta\ell$, which does not affect the presymplectic form.

In \cite[Appendix~A]{freidel_edge_2020} the authors apply a prescription (following Anderson) that fixes $\theta_L$ uniquely using the homotopy operator for the Horizontal subcomplex in the variational bicomplex introduced in \cite{Anderson1989} (see also \cite{SchiavinaSchnitzer}, as well as \cite{RielloSchiavina-homotopy} for a discussion of applications to Noether's theorem).
For the Einstein--Hilbert Lagrangian $L_{EH} =\frac12 R\,\epsilon$, with $\epsilon=\varepsilon_{\mathscr M}$ the metric volume form, this prescription gives the Iyer--Wald potential (current) \cite{IyerWald1994} (see also \cite{CrnkovicWitten1986,LeeWald1990} and \cite{Khavkine2014} for a historical account)
\begin{equation}
\theta_{IW} =\frac12\big(g^{\alpha\beta}\delta\Gamma^\mu_{\alpha\beta} - g^{\alpha\mu}\delta\Gamma^\beta_{\alpha\beta}\big)\epsilon_\mu =\frac12\big(g^{\alpha\mu}\nabla^\beta \delta g_{\alpha\beta} - g^{\alpha\beta}\nabla^\mu \delta g_{\alpha\beta}\big)\epsilon_\mu,\qquad \epsilon_\mu = \iota_{\partial_\mu} \epsilon .
\end{equation}
To integrate it over a hypersurface it is convenient to change field-space coordinates. Let $\Sigma$ be a spacelike hypersurface with boundary $S = \partial \Sigma$, belonging to a fixed foliation by level sets of a function $T$ with $\tau_\mu \doteq  \nabla_\mu T$ timelike and future pointing. With $n_\mu[g] = -(-g^{\alpha\beta}\tau_\alpha\tau_\beta)^{-1/2}\tau_\mu$ and $\tilde{g}_{\mu\nu}[g] = g_{\mu\nu} + n_\mu n_\nu$, the map $g_{\mu\nu}\mapsto (n_\mu,\tilde{g}_{\mu\nu})$ is an invertible change of coordinates adapted to $\Sigma$. Denote by $\tilde{K}_{\mu\nu} = \tilde{g}_\mu{}^\alpha \tilde{g}_\nu{}^\beta \nabla_\alpha n_\beta$ the extrinsic curvature, by $s_\mu$ the unit spacelike covector tangent to $\Sigma$ and normal\footnote{this means $n^2=-1$, $s^2=1$, $n\cdot s=0$.} to $S$, and by $q_{\mu\nu}=\tilde g_{\mu\nu}-s_\mu s_\nu$ the metric of $S$. With $\epsilon_S=\iota_s\iota_n\epsilon$, the Iyer--Wald potential on $\Sigma$ is \cite[Eqs.~2.16--2.19]{freidel_edge_2020}
\begin{equation}\label{eq:EH.v.ADM}
\Theta_{IW}[\Sigma]=\Theta_{ADM}[\Sigma]
+\Theta_{{IW}/GR}[\partial\Sigma]
-\delta\int_\Sigma\tilde\epsilon\tilde K,
\end{equation}
where
\begin{align}
\Theta_{ADM}[\Sigma]
=\frac12\int_\Sigma\tilde\epsilon\,
(\tilde K\tilde g^{\mu\nu}-\tilde K^{\mu\nu})
\delta\tilde g_{\mu\nu},\qquad
\Theta_{{IW}/GR}[S]
=\frac12\int_S\epsilon_S\,s_\mu
(\delta n^\mu+g^{\mu\nu}\delta n_\nu).
\label{eq:adm-eh-corner}
\end{align}
This is the decomposition of \cite{freidel_edge_2020} in the normalisation $L_{EH}=\tfrac12R\epsilon$. Their corner area form is $\widetilde{\bar\varepsilon}=-\iota_s \iota_n\epsilon=-\epsilon_S$, so their corner term $-\tfrac12\int_S\widetilde{\bar\varepsilon}s_\mu(\delta n^\mu+g^{\mu\nu}\delta n_\nu)$ has the sign in Equation \eqref{eq:adm-eh-corner}; the factor $\tfrac12$ in $\Theta_{ADM}$ is explicit in their Appendix~B, Eqs.~B.14--B.15. The fixed foliation implies that $\delta n_\mu$ is proportional to $n_\mu$; note that $\delta n^\mu=\delta(g^{\mu\nu}n_\nu)$ includes the variation of the metric.

Similarly, let $\mathscr{N}$ belong to a foliation of $\mathscr{M}$ by level sets of a function $\Phi$, with normal $\ell_\mu = -f\nabla_\mu\Phi$, given $f>0$. In contrast with the spacelike case, $\ell_\mu$ alone does not determine an invertible decomposition of $g_{\mu\nu}$; this requires a null rigging vector $\lb^\mu$, $\lb^\mu\ell_\mu = 1$, $g_{\mu\nu}\lb^\mu \lb^\nu=0$. With $\Pi^\mu{}_\nu = \delta^\mu{}_\nu - \lb^\mu\ell_\nu$ one defines
\begin{equation}
h_{\mu\nu} \doteq  \Pi^\alpha{}_\mu \Pi^\beta{}_\nu g_{\alpha\beta}, \qquad k_\mu \doteq  \Pi^\alpha{}_\mu g_{\alpha\beta}\lb^\beta,
\qquad
 g_{\mu\nu}=h_{\mu\nu}+\ell_\mu k_\nu+k_\mu\ell_\nu .\label{eq:null-metric-decomposition}
\end{equation}
Pulled back to $\mathscr{N}$, these are the null metric $h_{ab}$ and the Ehresmann connection $k_a$ of Definition~\ref{ruledcar}, while $\ell^\mu = g^{\mu\nu}\ell_\nu$ is tangent to $\mathscr N$ and gives $\ell^a$. With $\Phi$ and $\lb^\mu$ fixed, $g_{\mu\nu} \mapsto (\ell_\mu,h_{\mu\nu})$ is an invertible change of coordinates. Note that $k_\mu$ is \emph{not} held fixed, $\delta k_\mu = \lb^\nu\delta g_{\mu\nu}$, although $\delta \lb^\mu=0$. We use the ambient orientation and set $\varepsilon_\mathscr N=\iota_{\lb}\varepsilon_{\mathscr M}$, so that $\epC=\iota_\ell\epN$.

Speziale \cite{speziale_ggi_2026} computes the potential associated to $\mathscr N$ and $L_{EH}$, and we compare null tangent and rigging vectors with ours by $l^\mu=\ell^\mu$ and $n^\mu=-\lb^\mu$, so that $l\cdot n=-1$. With the same ambient orientation
\begin{equation}\label{eq:null-speziale-dictionary}
 n|_{\mathscr N}=-k,\qquad
 \epsilon_{\mathcal N}=-\varepsilon_\mathscr N,\qquad
 \epsilon_S=-\varepsilon_\mathscr C,
\end{equation}
while his $k^{\mathrm{Sp}}$ denotes our $\kappa$, his pulled-back $\gamma^{\mathrm{Sp}}_{ab}$ our $h_{ab}$, and his momentum one-form is $\pi^{\mathrm{Sp}}_a=-2(\omega_a-\tfrac12\theta k_a)$, where $\omega_a=-n_\mu\nabla_a l^\mu$ is our rotation one-form \cite[Eq.~4.18]{speziale_ggi_2026}. In $16\pi G=1$ units \cite[Eqs.~4.21--4.23]{speziale_ggi_2026} read
\begin{align}\label{eq:null-speziale-source-current}
 \theta^{IW}
 &=\bigl[\sigma^{\mu\nu}\delta\gamma_{\mu\nu}
   +\pi^{\mathrm{Sp}}_\mu\delta l^\mu+2\delta(\theta+k^{\mathrm{Sp}})\bigr]\epsilon_{\mathcal N}
   +\theta\delta\epsilon_{\mathcal N}+\dd\vartheta^{IW},\\
 \vartheta^{IW}
 &=(n^\mu\delta l_\mu+n_\mu\delta l^\mu)\epsilon_S
       -n\wedge \iota_{\delta l}\epsilon_S .\notag
\end{align}
Since his Lagrangian is $R\varepsilon_{\mathscr M}$, $\Theta_{IW}[\mathscr N]=\tfrac12\int_{\mathscr N}\theta^{IW}$. Translating term by term, and using $\varepsilon_\mathscr N=k\wedge\varepsilon_\mathscr C$, $k(\beta)=0$ and $\iota_{\delta\ell}\epC=\iota_\beta\epC$, one obtains (with all corner forms pulled back to the actual cuts, which need not be $k$-horizontal)
\begin{align}\label{eq:null-eh-complete-current}
 \Theta_{IW}[\mathscr N]
 &=\int_{\mathscr N}\Bigl[-\tfrac12\sigma^{ab}\delta h_{ab}
  +\bigl(\pi_a+(\kappa-\tfrac12\theta)k_a\bigr)\delta\ell^a
  -\delta(\theta+\kappa)\Bigr]\varepsilon_\mathscr N
  -\tfrac12\int_{\mathscr N}\theta\,\delta\varepsilon_\mathscr N
  +\Theta^{IW}_{\mathscr C},\\
 \Theta^{IW}_{\mathscr C}
 &=\tfrac12\oint_{\partial\mathscr N}
 \Bigl[(\lb^\mu\delta\ell_\mu+A)\varepsilon_\mathscr C
       +\iota_\beta\varepsilon_\mathscr N\Bigr].
 \label{eq:null-eh-complete-corner}
\end{align}

\begin{proposition}\label{prop:EHvstheta}
 The Iyer--Wald potential satisfies
 \begin{equation}\label{eq:EH.vs.vartheta}
 \Theta_{IW}[\mathscr N]=-\vartheta
   -\delta\int_{\mathscr N}D_a\ell^a\,\varepsilon_\mathscr N
   +\Theta^{IW}_{\mathscr C}.
 \end{equation}
 On the subspace with fixed ambient rigging, $\delta\lb^\mu=0$,
 \begin{equation}\label{eq:null-eh-fixed-rigging-corner}
 \Theta^{IW}_{\mathscr C}
  =\tfrac12\oint_{\partial\mathscr N}
       (A\varepsilon_\mathscr C+\iota_\beta\varepsilon_\mathscr N)
  =\tfrac12\oint_{\partial\mathscr N}\iota_{\delta\ell}\varepsilon_\mathscr N.
 \end{equation}
\end{proposition}
\begin{proof}
 Substituting Equation \eqref{eq:deltaeps} in Equation \eqref{eq:null-eh-complete-current},
 \[
 \Theta_{IW}[\mathscr N]-\Theta^{IW}_{\mathscr C}
 =-\int_{\mathscr N}\varepsilon_\mathscr N\Bigl[
 \frac12\sigma^{ab}\gamma_{ab}-\pi_a\beta^a-\kappa A
  +\delta(\theta+\kappa)+\tfrac14\theta\gamma\Bigr].
 \]
 On the other hand, by $D_a\ell^a=\theta+\kappa$, Equation \eqref{eq:deltaeps} and Equation \eqref{eq:null-vartheta-constrained},
 \[
 \vartheta+\delta\int_{\mathscr N}(\theta+\kappa)\varepsilon_\mathscr N
 =\int_{\mathscr N}\varepsilon_\mathscr N\Bigl[
\frac12\sigma^{ab}\gamma_{ab}-\pi_a\beta^a
 -\tfrac12\mu\gamma+\theta A
 +\delta(\theta+\kappa)
 +(\theta+\kappa)(\tfrac12\gamma-A)\Bigr],
 \]
 in which the $\kappa\gamma$ and $\theta A$ terms cancel, leaving the negative of the previous expression. This proves Equation \eqref{eq:EH.vs.vartheta}. Finally, differentiating $\lb^\mu\ell_\mu=1$ with $\delta\lb^\mu=0$ gives $\lb^\mu\delta\ell_\mu=0$, and $\iota_{\delta\ell}\varepsilon_\mathscr N =A\varepsilon_\mathscr C+\iota_\beta\varepsilon_\mathscr N$.
\end{proof}

\begin{lemma}\label{lem:EHcorner-lambda}
Let $\nu$ be a nowhere-vanishing section of the conormal bundle of $\partial\mathscr N$ in $\mathscr N$, i.e.\ $\nu\in\Gamma(\partial\mathscr N,T^*\mathscr N|_{\partial\mathscr N})$ with $\ker\nu=T\partial\mathscr N$, oriented so that $\nu(\ell)>0$. Note that $\nu$ is field independent. Define the \emph{rapidity of $\ell$ relative to $\nu$},
\[
\lambda_\nu\doteq \log\nu(\ell)\in C^\infty(\partial\mathscr N).
\]
Then, pulled back to $\partial\mathscr N$, $\iota_{\delta\ell}\epN=\delta\lambda_\nu\,\epC$. In particular, with fixed rigging,
\begin{equation}\label{eq:EHcorner-lambda}
\Theta^{IW}_{\mathscr C}=\tfrac12\oint_{\partial\mathscr N}\epC\,\delta\lambda_\nu,
\qquad
\delta\Theta^{IW}_{\mathscr C}=\tfrac12\oint_{\partial\mathscr N}\delta\epC\wedge\delta\lambda_\nu ,
\end{equation}
which do not depend on the choice of $\nu$. On the subspace of fields for which the cuts $\mathscr C^\pm$ are $k$-horizontal, $A|_{\partial\mathscr N}=\delta\lambda_\nu$.
\end{lemma}
\begin{proof}
At $p\in\partial\mathscr N$, decompose $\delta\ell=\frac{\nu(\delta\ell)}{\nu(\ell)}\ell+w$ with $w\in T_p\partial\mathscr N$. The pullback of $\iota_w\epN$ to $\partial\mathscr N$ vanishes, since it evaluates an alternating $3$-form on three vectors of the $2$-dimensional space $T_p\partial\mathscr N$. Hence $\iota_{\delta\ell}\epN|_{\partial\mathscr N}=\frac{\nu(\delta\ell)}{\nu(\ell)}\epC=\delta\log\nu(\ell)\,\epC$. If $\nu'=e^f\nu$ then $\lambda_{\nu'}=\lambda_\nu+f$ with $f$ field independent, so $\delta\lambda_\nu$ does not depend on $\nu$. If the cut is $k$-horizontal, $k|_{\partial\mathscr N}=\nu/\nu(\ell)$ and $A=k(\delta\ell)=\delta\lambda_\nu$.
\end{proof}

We now compare the full Iyer--Wald potentials on a spacelike hypersurface $\Sigma$ and a null hypersurface $\mathscr N$ sharing a spacelike cut $S$, evaluated on the same ambient metric and variation, with the embeddings and the foliations defining the normals fixed. Let $n$ be the future-pointing unit normal to $\Sigma$, so that $-n_\mu\ell^\mu>0$, and define
\[
s^\mu\doteq \frac{\ell^\mu}{-n_\nu\ell^\nu}-n^\mu .
\]
Then $s$ is tangent to $\Sigma$, orthogonal to $S$, of unit norm, and $\ell$ is a positive multiple of $n+s$. Define the smooth function $\lambda:S\to\mathbb R$ by
\begin{equation}\label{eq:null-adm-normal-frame}
\ell^\mu=\frac{e^\lambda}{\sqrt2}(n^\mu+s^\mu),\qquad
\lb_0^\mu\doteq \frac{e^{-\lambda}}{\sqrt2}(-n^\mu+s^\mu),\qquad
\lambda=\log(-\sqrt2\,n_\mu\ell^\mu).
\end{equation}
The auxiliary vector $\lb_0$ lies in the normal plane $(TS)^\perp=\mathrm{span}(n,s)$; it is null, $\ell\cdot\lb_0=1$, and orthogonal to $TS$. The rigging $\lb$ is also null and satisfies the same normalisation condition, but can have a component tangent to $S$. In the notation of Lemma~\ref{lem:EHcorner-lambda}, $\lambda=\lambda_\nu$ for the conormal $\nu\doteq -\sqrt2\,\iota^*_{\mathscr N}n$; this conormal is \emph{field dependent}, since $n_\mu=-N\tau_\mu$ depends on the lapse $N$ of the spacelike foliation. One finds
\begin{align}\label{eq:EHcornerterms}
\lb_0^\mu\delta\ell_\mu+\lb_{0\mu}\delta\ell^\mu
=s_\mu(\delta n^\mu+g^{\mu\nu}\delta n_\nu)+2\delta\lambda ,
\end{align}
where the self-contractions cancel because $\delta(n^2)=\delta(s^2)=0$, and we used $n^\mu\delta s_\mu=-s_\mu\delta n^\mu$ and $n_\mu\delta s^\mu=-s^\mu\delta n_\mu$, which follow from $\delta(n\cdot s)=0$. With the same ambient orientation,
\begin{equation}\label{eq:null-adm-area-forms}
\epsilon_S=\iota_s \iota_n\epsilon,\qquad
\varepsilon_\mathscr C=\iota_\ell \iota_{\lb_0}\epsilon=-\epsilon_S .
\end{equation}
Pulled back to $S$ (cf.\ the proof of Lemma~\ref{lem:EHcorner-lambda}),
\[
\iota_{\delta\ell}\varepsilon_\mathscr N=(\lb_{0\mu}\delta\ell^\mu)\varepsilon_\mathscr C, \iota_\beta\varepsilon_\mathscr N=(\lb_{0\mu}\delta\ell^\mu-\lb_\mu\delta\ell^\mu)\varepsilon_\mathscr C.
\]
Moreover the fixed null foliation gives $\delta\ell_\mu=\ell_\mu\delta\log f$, hence $\lb^\mu\delta\ell_\mu=\lb_0^\mu\delta\ell_\mu$. Substituting in Equation \eqref{eq:null-eh-complete-corner},
\begin{equation}\label{eq:null-corner-rigging-cancellation}
(\lb^\mu\delta\ell_\mu+\lb_\mu\delta\ell^\mu)
\varepsilon_\mathscr C+\iota_\beta\varepsilon_\mathscr N
=(\lb_0^\mu\delta\ell_\mu+\lb_{0\mu}\delta\ell^\mu)
\varepsilon_\mathscr C ,
\end{equation}
i.e.\ the tangential term cancels the dependence on the tangential component of the rigging.\footnote{Note that we did not impose any horizontality of the cut nor restrictions on the variations of $\lb$.} Combining with Equation \eqref{eq:EHcornerterms} and Equation \eqref{eq:null-adm-area-forms}, the two corner terms at $S$ are
\begin{align}
\Theta_{{IW}/GR}[S]
=\frac12\int_S\epsilon_S\,s_\mu
(\delta n^\mu+g^{\mu\nu}\delta n_\nu),\qquad
\Theta^{IW}_\mathscr C[S]
=-\frac12\int_S\epsilon_S\bigl[
 s_\mu(\delta n^\mu+g^{\mu\nu}\delta n_\nu)+2\delta\lambda\bigr],
\label{eq:null-corner-at-joint}
\end{align}
so that the scalar contractions cancel and \cite[Eqs.~V.5--V.8]{oliveri_boundary_2020}
\begin{equation}\label{eq:null-adm-corner-residue}
\Theta_{{IW}/GR}[S]+\Theta^{IW}_\mathscr C[S]
=-\int_S\epsilon_S\,\delta\lambda.
\end{equation}

\begin{proposition}[Truncated light cones]\label{prop:capped}
    Let $M\subset\mathscr M$ be a region with corners whose boundary $\partial M = \mathscr{N} \cup \Sigma_0 \cup \Sigma_1$ is a segment of a past (or future) light cone $\mathscr N$ capped by two spacelike hypersurfaces $\Sigma_0,\Sigma_1$, with $S_i=\Sigma_i\cap\mathscr N$, as in the figure:

    \begin{center}
\begin{tikzpicture}[scale=0.9, line join=round, line cap=round]
  \def\Rlarge{2.2}
  \def\Rsmall{1.2}
  \def\H{3.2}
  \def\elarge{0.55}
  \def\esmall{0.35}
  \begin{scope}[xshift=-3cm]
    \fill[gray!15]
      (-\Rlarge,0) -- (-\Rsmall,\H)
      arc[start angle=180,end angle=360, x radius=\Rsmall,y radius=\esmall]
      -- (\Rlarge,0)
      arc[start angle=0,end angle=180, x radius=\Rlarge,y radius=\elarge]
      -- cycle;
    \fill[pattern=north east lines, pattern color=gray!60]
      (0,0) ellipse[x radius=\Rlarge,y radius=\elarge];
    \fill[pattern=north east lines, pattern color=gray!60]
      (0,\H) ellipse[x radius=\Rsmall,y radius=\esmall];
    \draw[dashed] (\Rlarge,0) arc[start angle=0,end angle=180, x radius=\Rlarge,y radius=\elarge];
    \draw[thick] (-\Rlarge,0) -- (-\Rsmall,\H);
    \draw[thick] (\Rlarge,0) -- (\Rsmall,\H);
    \draw[thick] (-\Rlarge,0) arc[start angle=180,end angle=360, x radius=\Rlarge,y radius=\elarge];
    \draw[thick] (-\Rsmall,\H) arc[start angle=180,end angle=540, x radius=\Rsmall,y radius=\esmall];
    \node at (0,1.55) {\(M\)};
    \node[below] at (0,-0.65) {\(\Sigma_0\)};
    \node[above] at (0,\H+0.45) {\(\Sigma_1\)};
    \node[right] at (1.7,1.8) {\(\mathscr N\)};
    \node[above] at (0,\H+1.25) {\text{Past light-cone segment}};
  \end{scope}
  \begin{scope}[xshift=3cm]
    \fill[gray!15]
      (-\Rsmall,0) -- (-\Rlarge,\H)
      arc[start angle=180,end angle=360, x radius=\Rlarge,y radius=\elarge]
      -- (\Rsmall,0)
      arc[start angle=0,end angle=180, x radius=\Rsmall,y radius=\esmall]
      -- cycle;
    \fill[pattern=north east lines, pattern color=gray!60]
      (0,0) ellipse[x radius=\Rsmall,y radius=\esmall];
    \fill[pattern=north east lines, pattern color=gray!60]
      (0,\H) ellipse[x radius=\Rlarge,y radius=\elarge];
    \draw[dashed] (\Rsmall,0) arc[start angle=0,end angle=180, x radius=\Rsmall,y radius=\esmall];
    \draw[thick] (-\Rsmall,0) -- (-\Rlarge,\H);
    \draw[thick] (\Rsmall,0) -- (\Rlarge,\H);
    \draw[thick] (-\Rsmall,0) arc[start angle=180,end angle=360, x radius=\Rsmall,y radius=\esmall];
    \draw[thick] (-\Rlarge,\H) arc[start angle=180,end angle=540, x radius=\Rlarge,y radius=\elarge];
    \node at (0,1.55) {\(M\)};
    \node[below] at (0,-0.65) {\(\Sigma_0\)};
    \node[above] at (0,\H+0.65) {\(\Sigma_1\)};
    \node[right] at (1.7,1.25) {\(\mathscr N\)};
    \node[above] at (0,\H+1.25) {\text{Future light-cone segment}};
  \end{scope}
\end{tikzpicture}
\end{center}
Then the Iyer--Wald presymplectic potential associated to $\partial M$ decomposes as
\begin{equation}\label{eq:capped-null-full-potential}
\begin{aligned}
\Theta_{IW}[\partial M]
={}&-\vartheta[\mathscr N]-\Theta_{ADM}[\Sigma_0]
+\Theta_{ADM}[\Sigma_1]
+\int_{S_0}\epsilon_{S_0}\delta\lambda_0
-\int_{S_1}\epsilon_{S_1}\delta\lambda_1\\
&+\delta\!\left[-\int_\mathscr N(\theta+\kappa)\varepsilon_\mathscr N
+\int_{\Sigma_0}\tilde K\tilde\epsilon
-\int_{\Sigma_1}\tilde K\tilde\epsilon\right].
\end{aligned}
\end{equation}
\end{proposition}
\begin{proof}
By additivity over the oriented boundary components, $\Theta_{IW}[\partial M] =\Theta_{IW}[\mathscr N]-\Theta_{IW}[\Sigma_0] +\Theta_{IW}[\Sigma_1]$. Using Equation \eqref{eq:EH.v.ADM} and Equation \eqref{eq:EH.vs.vartheta}, all the terms of Equation \eqref{eq:capped-null-full-potential} are reproduced except for the corner terms, which are
\begin{align*}
&\Theta^{IW}_{\mathscr C}[\partial\mathscr N] -\Theta_{{IW}/GR}[S_0]+\Theta_{{IW}/GR}[S_1]\\
&\quad=-\bigl(\Theta^{IW}_{\mathscr C}[S_0] +\Theta_{{IW}/GR}[S_0]\bigr) +\bigl(\Theta^{IW}_{\mathscr C}[S_1] +\Theta_{{IW}/GR}[S_1]\bigr)\\
&\quad=\int_{S_0}\epsilon_{S_0}\delta\lambda_0 -\int_{S_1}\epsilon_{S_1}\delta\lambda_1,
\end{align*}
by Equation \eqref{eq:null-adm-corner-residue}.
\end{proof}

\begin{remark}[Cap-compatible presymplectic potential]
Since $\epsilon_S=-\epC$ and $S_0=\Cm$, $S_1=\Cp$, the corner terms in Equation \eqref{eq:capped-null-full-potential} equal $\oint_{\partial\mathscr N}\epC\,\delta\lambda$. Hence, if one assigns to the spacelike caps their ADM potentials, the potential that must be assigned to $\mathscr N$ in order to glue without leftover corner terms is $-\vartheta+\oint_{\partial\mathscr N}\epC\delta\lambda$, up to $\delta$-exact terms, which are inconsequential for the purposes of computing superselections.
\end{remark}

Changing the overall sign of the potential so as to compare with $\Omega=\delta\vartheta$, we are led to consider the following presymplectic structures on $\mathscr N$.

\begin{definition}[Choices of corner terms]\label{def:choices}
\leavevmode
\begin{enumerate}[label=(\alph*)]
\item \emph{Dirichlet choice} \cite{chandrasekaran_brown-york_2022}
\[
\vartheta_{\mathrm D}\doteq \vartheta\qquad  \Omega_{\mathrm D}\doteq \Omega.
\]
\item \emph{Iyer--Wald choice} \cite{freidel_edge_2020,speziale_ggi_2026}, with fixed ambient rigging
\[
\vartheta_{\mathrm{IW}}\doteq -\Theta_{IW}[\mathscr N] \qquad \Omega_{\mathrm{IW}}\doteq \delta\vartheta_{\mathrm{IW}} = \Omega - \frac12\oint_{\partial\mathscr N}\delta\epC\wedge\delta\lambda_\nu .
\]
(Proposition~\ref{prop:EHvstheta} and Lemma~\ref{lem:EHcorner-lambda}.)
\item \emph{ADM-compatible choice}:
\[
\vartheta_{\mathrm{ADM}}\doteq \vartheta-\oint_{\partial\mathscr N}\epC\,\delta\lambda,\qquad \Omega_{\mathrm{ADM}} \doteq  \Omega-\oint_{\partial\mathscr N}\delta\epC\wedge\delta\lambda,\qquad \lambda=\log(-\sqrt2\,n_\mu\ell^\mu) .
\]
\end{enumerate}
\end{definition}

\begin{remark}
    Note that $\lambda$ in the ADM compatible choice depends on the normal $n$ of the spacelike caps at the corners, which is not determined by the data on $\mathscr N$: with a fixed foliation $n_\mu=-N\nabla_\mu T$, one has $\lambda=\lambda_{\nu_0}+\log(\sqrt2N)$, where $\nu_0\doteq \iota^*_{\mathscr N}\dd T$ is field independent and $N|_{\partial\mathscr N}$ is the lapse at the corners. Since $\Omega_{\mathrm{ADM}}$ depends on $n$ only through $\lambda$, all variations of $n$ that preserve $\lambda$ are in its kernel, and we can (presymplectically) reduce $n|_{\partial\mathscr N}$ to $\lambda$. Accordingly, the ADM-compatible choice is naturally formulated on the \emph{extended} field space $\K\times C^\infty(\partial\mathscr N)\ni(\varphi,\lambda)$.

    Summing up, all three choices belong to the family $\Omega_c\doteq \Omega-c\oint\delta\epC\wedge\delta\lambda$, with $c=0,\tfrac12,1$; they differ in the coefficient $c$ and in whether the corner rapidity $\lambda$ is a function of the null data (choices (a),(b)) or an independent corner variable (choice (c)).
\end{remark}

\begin{remark}[Other choices]
Other natural choices include the potential obtained directly from the equations of motion via the homotopy formula of the variational bicomplex \cite{Anderson1989}, the potential associated to the Lehner--Myers--Poisson--Sorkin action with null boundaries \cite{LMPS2016}, whose joint terms are of the form $\oint\epC\log|n\cdot\ell|$ and therefore contribute corner terms of the same type $\oint\epC\delta\lambda$. We expect them to fall into the family $\Omega_c$, or into its extended version, but we have not verified this. A one-parameter family of covariant potentials on null hypersurfaces is studied in \cite{OdakRignonBretSpeziale2023}; we have not checked whether it overlaps with $\Omega_c$.
\end{remark}

\subsection{The ADM-compatible choice}\label{sec:ADMchoice}

We now consider the ADM-compatible presymplectic structure of Definition~\ref{def:choices}(c) on the extended space $\K\times C^\infty(\partial\mathscr N)\ni(\varphi,\lambda)$,
\[
\Omega_{\mathrm{ADM}}=\mathrm{pr}_1^*\Omega-\oint_{\partial\mathscr N}\delta\epC\wedge\delta\lambda .
\]
Since $\lambda=\log(-\sqrt2 n_\mu\ell^\mu)$, and the normal $n$ of the caps is not affected by a change of rigging of $\mathscr N$, the action of $\Gs$ extends to the extended space as $(\varphi,\lambda)^g=(\varphi^g,\lambda+\alpha_g|_{\partial\mathscr N})$.

\begin{proposition}\label{prop:ADMkernel}
$\Omega_{\mathrm{ADM}}$ is invariant under field-dependent boost--shift transformations, and its kernel is the image of the \emph{full} Lie algebra $\gs$ (no corner condition). The map
\[
\pi_{\mathrm{ADM}}:(\varphi,\lambda)\mapsto\big(\check V(\varphi),\ \hat\lambda\big),\qquad \hat\lambda\doteq \lambda+\alpha_V(\varphi)|_{\partial\mathscr N},
\]
identifies the KT symplectic space of the ADM-compatible choice with $\Kz\times C^\infty(\partial\mathscr N)$ equipped with $\iota_0^*\Omega-\oint\delta\epC\wedge\delta\hat\lambda$. In particular, the identity map $(\hat\varphi,a)\mapsto(\hat\varphi,\hat\lambda=a)$ is a symplectomorphism with $(\Ps,\Omega_\Ps)$.
\end{proposition}
\begin{proof}
By Proposition~\ref{prop:dressing}, for field-dependent $g$ the two terms of $\Omega_{\mathrm{ADM}}$ change by $+\oint\delta\epC\wedge\delta\alpha_g$ and $-\oint\delta\epC\wedge\delta\alpha_g$ respectively. For the kernel, let $(\X,l)$ be a tangent vector. The bulk analysis in the proof of Theorem~\ref{thm:kernel} (Appendix~\ref{app:kernel}) is unchanged, since the extra term only involves corner variations, while at the corner we now obtain $\oint(l-A(\X))\delta\epC=0$; the coefficient of $\delta\lambda$, $\oint\delta\epC(\X)$, vanishes by Step 2 of that proof. Hence $l=A(\X)|_{\partial\mathscr N}$ and $(\X,l)$ is the infinitesimal action of $(A(\X),\rho_a(\X))\in\gs$, with no restriction on $A(\X)|_{\partial\mathscr N}$. The combination $\hat\lambda$ is invariant, and $\Omega_{\mathrm{ADM}}=\check V^*\Omega-\oint\delta\epC\wedge\delta(\alpha_V+\lambda)=\pi_{\mathrm{ADM}}^*(\iota_0^*\Omega-\oint\delta\epC\wedge\delta\hat\lambda)$.
\end{proof}

Thus, with the ADM-compatible choice, boosts  of $\ell$ are pure gauge also at the corners, and $\hat\lambda=\log(-\sqrt2\,n_\mu\hat\ell^\mu)$ is the rapidity of the normal of the caps relative to the \emph{dressed} generator $\hat\ell$. The residual abelian corner symmetry acts by $\hat\lambda\mapsto\hat\lambda+c$ at fixed $\hat\varphi$, i.e.\ by changing the normal of the caps at the corners relative to $\hat\ell$, which in turn amounts to a change of the lapse $N\mapsto e^cN$ at the corners. Its generator is $\II_{\rho(c)}(-\oint\delta\epC\wedge\delta\hat\lambda)=\delta\oint\epC c$: once again the area, as for the Dirichlet choice, up to $c\mapsto-c$.

\begin{remark}[Frozen normal]\label{rmk:frozen-normal}
{If instead the normal $n$ of the caps --- equivalently, the lapse at the corners --- is regarded as fixed background data, then $\lambda=\lambda_\nu$ is the function of $\ell$ of Lemma~\ref{lem:EHcorner-lambda} with $\nu$ field independent, and $\Omega_1\doteq \Omega-\oint\delta\epC\wedge\delta\lambda_\nu$ is a form on $\K$. The proof of Proposition~\ref{prop:ADMkernel} shows that its kernel is still the image of the full $\gs$, because $\delta\lambda_\nu(\X)=A(\X)|_{\partial\mathscr N}$ when $\beta(\X)=0$. The KT space is then $\K/\Gs\simeq\Kz$ with the form $\widetilde\Omega\doteq \iota_0^*\Omega-\oint\delta\epC\wedge A$ (cf.\ Equation \eqref{eq:OmegaK0}), and the edge mode disappears altogether. Thus, the conclusion of Main Theorem~\ref{thm:A} requires treating the corner rapidity $\lambda$ as a dynamical corner variable --- which is what the gluing to the spacelike caps demands.}
\end{remark}

\begin{remark}[ADM-compatible choice]\label{rmk:ADMflux}
In terms of the ADM-compatible presentation of Proposition~\ref{prop:ADMkernel}, the momentum map reads $\C[X]-\oint\epC\big((\pi_a-\pp_a\hat\lambda)X^a-c\big)$, where now $c$ generates $\hat\lambda\mapsto\hat\lambda+c$. Indeed, on the extended space diffeomorphisms act on $\lambda$ as a scalar on $\partial\mathscr N$, and $\II_{\rho(X)}(-\oint\delta\epC\wedge\delta\lambda)=\delta\oint\epC X[\lambda]$. The flux $\pi_a-\pp_a\hat\lambda$ is the H\'aj\'i\v{c}ek form measured in the normal frame $(n,s)$ adapted to the spacelike caps, i.e.\ the normal-bundle connection of the corner, which is the corner datum $s_i\Pi^i{}_A$ that appears in the ADM corner charges.
\end{remark}

\begin{remark}[corner Carrollian boosts from normal jets]\label{rmk:normaljets}
{Vertical diffeomorphisms $X=f\ell$ with $f|_{\partial\mathscr N}=0$ but $\Lie_\ell f|_{\partial\mathscr N}\neq0$ are generated by the constraints alone, yet at the corners they act on $\ell$ as boosts , $\Lie_X\ell|_{\partial\mathscr N}=-\Lie_\ell f\,\ell$. On $\Ps$ they act on the dressed generator $\hat\ell$ (but not on $a$), changing its normalisation at the corners within $\Kz$. Thus, with the ADM-compatible choice, the boosts  of $\ell$ at the corners --- which are not generated by the area --- are realised by the normal jets of the constraint-generated diffeomorphisms, while the area generates the relative boosts  of the caps' normal. } 
\end{remark}

\subsection{Independence of the choice of corner terms}\label{sec:proof-thm-ambiguities}

There is no general theorem guaranteeing that two presymplectic forms differing by a corner term have symplectomorphic reductions; we prove the statement case by case, for the choices of Definition~\ref{def:choices}. {The unifying observation is that all of them belong to the family $\Omega_c=\Omega-c\oint\delta\epC\wedge\delta\lambda$ (Lemma~\ref{lem:EHcorner-lambda}).} Throughout, $\nu$ denotes a field-independent conormal of $\partial\mathscr N$ as in Lemma~\ref{lem:EHcorner-lambda}, and
\[
\widetilde\Omega\doteq \iota_0^*\Omega-\oint_{\partial\mathscr N}\delta\epC\wedge A
\]
is the closed $2$-form on $\Kz$ obtained from Equation \eqref{eq:OmegaK0} by dropping the corner term. It is closed because $A|_{\partial\mathscr N}=\delta\lambda_\nu(\hat\ell)$ on $\Kz$ (Lemma~\ref{lem:EHcorner-lambda}, the cuts being $k$-horizontal on $\Kz$), and it does not depend on $\nu$.

\begin{theorem}\label{thm:ambiguities}
{Let $c\in\mathbb R$ and $\Omega_c\doteq \Omega-c\oint_{\partial\mathscr N}\delta\epC\wedge\delta\lambda_\nu$ on $\K$.}
\begin{enumerate}[label=(\roman*)]
\item {If $c\neq1$, then $\ker\Omega_c=\rho(\gs_0)$, and $\pi_\Ps$ identifies the KT space of $\Omega_c$ with $\Ps=\Kz\times C^\infty(\partial\mathscr N)$ equipped with
\[
\Omega^{(c)}_\Ps=\iota_0^*\Omega-c\oint\delta\epC\wedge A-(1-c)\oint\delta\epC\wedge\delta a
=\widetilde\Omega+(1-c)\oint_{\partial\mathscr N}\delta\epC\wedge\delta\big(\lambda_\nu(\hat\ell)-a\big).
\]}
\item {If $c\neq1$, the map
\[
\Psi_c:(\Ps,\Omega_\Ps)\to(\Ps,\Omega^{(c)}_\Ps),\qquad (\hat\varphi,a)\mapsto\Big(\hat\varphi,\ \tfrac{1}{1-c}\,a-\tfrac{c}{1-c}\,\lambda_\nu(\hat\ell)\Big),
\]
is a symplectomorphism. It intertwines the actions of $\mathcal G=\Diff_\parallel(\mathscr N)\ltimes C^\infty(\partial\mathscr N)$, up to the automorphism $(\psi,e)\mapsto\big(\psi,\tfrac{1}{1-c}e+\tfrac{c}{1-c}\,(\psi|_{\partial\mathscr N})^*f^\nu_\psi\big)$, where $f^\nu_\psi\doteq \log\big((\psi^{-1})^*\nu/\nu\big)$ is field independent. For $c=0$ it is the identity.}
\item {If $c=1$ (and $\lambda=\lambda_\nu$ is not an independent variable), then $\ker\Omega_1=\rho(\gs)$ and the KT space is $(\Kz,\widetilde\Omega)$.}
\item The ADM-compatible choice, with $\lambda$ an independent corner variable, has KT space $(\Ps,\Omega_\Ps)$ (Proposition~\ref{prop:ADMkernel}), via the identity map $a=\hat\lambda$, which intertwines the actions up to $c\mapsto-c$ on the corner Carrollian boosts.
\end{enumerate}

In particular, the Dirichlet choice ($c=0$), the Iyer--Wald choice ($c=\tfrac12$, on the subspace with fixed ambient rigging\footnote{In this case $\lb^\mu\delta\ell_\mu=-\ell_\mu\delta\lb^\mu=0$, so that the corner term of Equation~\eqref{eq:null-eh-complete-corner} is a function of the data on $\mathscr N$, Proposition~\ref{prop:EHvstheta}.}) and the ADM-compatible choice ($c=1$, but with $\lambda$ an independent corner variable\footnote{See item (iv): the case $c=1$ with $\lambda=\lambda_\nu$ is the frozen-normal case of item (iii), whose KT space is different.}) have symplectomorphic KT spaces, which proves Main Theorem~\ref{thm:A}.
\end{theorem}

\begin{proof}
(i) Since $\lambda_\nu(e^\alpha\ell)=\lambda_\nu(\ell)+\alpha|_{\partial\mathscr N}$, Proposition~\ref{prop:dressing} gives
\[
\check g^*\Omega_c=\Omega_c+(1-c)\oint\delta\epC\wedge\delta\alpha_g
\]
for field-dependent $g$. In particular
\[
\II_{\rho(\zeta)}\Omega_c=-(1-c)\delta\oint\epC\alpha, \qquad \rho(\gs_0)\subset\ker\Omega_c.
\]
For the converse, the bulk part of the proof of Theorem~\ref{thm:kernel} (Appendix~\ref{app:kernel}) is unchanged. At the corner, after Steps 1--5 of that proof we have
\[
\II_\X(-c\oint\delta\epC\wedge\delta\lambda_\nu)=c\oint\delta\lambda_\nu(\X)\,\delta\epC=c\oint A(\X)\delta\epC,
\]
because
\[
\delta\lambda_\nu(\X)=\nu(A(\X)\ell+\beta(\X))/\nu(\ell)=A(\X).
\]
The total corner contribution is thus $-(1-c)\oint A(\X)\delta\epC$, and $A(\X)|_{\partial\mathscr N}=0$ iff $c\neq1$. Then, as in Theorem~\ref{thm:KTspace},
\[
\Omega_c=\check V^*\Omega_c-(1-c)\oint\delta\epC\wedge\delta\alpha_V=\pi_\Ps^*\big(\iota_0^*\Omega_c-(1-c)\oint\delta\epC\wedge\delta a\big),
\]
and
\[
\iota_0^*\Omega_c=\iota_0^*\Omega-c\oint\delta\epC\wedge A
\]
by Lemma~\ref{lem:EHcorner-lambda}, since the cuts are $k$-horizontal on $\Kz$.

(ii) By (i),
\begin{align*}
\Psi_c^*\Omega^{(c)}_\Ps & =\widetilde\Omega+(1-c)\oint\delta\epC\wedge\delta\big(\lambda_\nu-\tfrac{1}{1-c}a+\tfrac{c}{1-c}\lambda_\nu\big)\\
&=\widetilde\Omega+\oint\delta\epC\wedge\delta(\lambda_\nu-a)=\Omega_\Ps.
\end{align*}
corner Carrollian boosts act by $a\mapsto a-e$ on both sides, and $\Psi_c$ maps the boost $e$ to the boost $e/(1-c)$. For $\psi\in\Diff_\parallel(\mathscr N)$, one checks that $\lambda_\nu(\psi^*\hat\ell)=\psi^*\big(\lambda_\nu(\hat\ell)+f^\nu_\psi\big)$, with $(\psi^{-1})^*\nu=e^{f^\nu_\psi}\nu$; this gives the stated twist.

(iii) This is Remark~\ref{rmk:frozen-normal}.

(iv) This is Proposition~\ref{prop:ADMkernel}.

Finally, by Definition~\ref{def:choices}, Proposition~\ref{prop:EHvstheta} and Lemma~\ref{lem:EHcorner-lambda}, the Dirichlet and Iyer--Wald choices are $\Omega_0$ and $\Omega_{1/2}$ (the $\delta$-exact term $-\delta\int D_a\ell^a\epN$ does not contribute to the presymplectic form).
\end{proof}

\begin{remark}For $c=\tfrac12$, item (i) shows that the full Iyer--Wald corner contribution halves the coefficient of the corner term in the kernel computation without changing the corner condition $A(\X)|_{\partial\mathscr N}=0$. Correspondingly, the corner Carrollian boosts are generated by $\tfrac12\epC$ in the Iyer--Wald presentation, and by $\epC$ in the Dirichlet and ADM-compatible ones; the symplectomorphism $\Psi_{1/2}$ rescales the boost parameter by a factor of $2$.
\end{remark}

{
\section{Groupoids and algebroids of the gauge symmetries.}\label{sec:groupoids}

We recall a few of the notation introduced in and around Proposition~\ref{prop:torsor}. We have that $\mathrm{pr}:\K\to\mathsf{Null}(\mathscr{N})$ denotes the projection onto the null metric, and $\gs_h=C^\infty(\mathscr N)\ltimes\Omega^1_h(\mathscr N)$ is the Lie algebra of $\Gs_h$, with bracket $[(\alpha_1,\xi_1),(\alpha_2,\xi_2)]_{\gs}=(0,\alpha_1\xi_2-\alpha_2\xi_1)$.  Given a diffeomorphism $\psi$ we set $\psi^*(\alpha,\xi):=(\psi^*\alpha,\psi^*\xi)$, which maps $\Gs_h$ to $\Gs_{\psi^*h}$.

A \emph{field-dependent parameter} is a smooth map
\[
\zeta=(\alpha,\xi):\K\to C^\infty(\mathscr N)\times\Omega^1(\mathscr N)
\]
such that $\zeta(\varphi)\in\gs_{\mathrm{pr}(\varphi)}$, i.e.\ $\iota_{\ell(\varphi)}\xi(\varphi)=0$.

For a vector field $\mathbb V$ on $\K$, $\LL_{\mathbb V}\zeta$ denotes the derivative of $\zeta$, viewed as a map into the vector space $C^\infty(\mathscr N)\times\Omega^1(\mathscr N)$, and similarly for field-dependent vector fields $X:\K\to\mathfrak X(\mathscr N)$.

Observe that the infinitesimal action \eqref{eq:infinitesimal-action} derived from the right action of $\Gs_h$ satisfies
\[
[\rho(\zeta_1),\rho(\zeta_2)]=\rho([\zeta_1,\zeta_2]_{\gs}),
\]
(i.e.\ it is a Lie algebra homomorphism). Diffeomorphisms also act from the right, by pullback, $\varphi\cdot\psi\doteq\psi^*\varphi$, so their infinitesimal action is a homomorphism for the Lie algebra bracket of the group $\Diff_\parallel(\mathscr N)$, which is minus the bracket of vector fields. Hence, in terms of the Lie bracket $[X,Y]$ of vector fields, which we use throughout, $\rho(X)=\Lie_X$ satisfies $[\rho(X),\rho(Y)]=-\rho([X,Y])$.

Recall, finally, that our gauge fixed space $\Kz$ is characterised by $\mu=0$, $k=d\mathcal{U}$ and $\mathcal{U}$ taking values $0,1$ respectively at the cuts $\mathscr{C}_{\mp}$.

\begin{definition}[Dressing time, dressing field and dressing map]\label{def:dressingmap}
Let $\varphi=(h,\ell,k,\kappa,\pi)\in\K$ and $\mu=\kappa+\tfrac12\theta$. The \emph{dressing time} of $\varphi$ is the function $\mathcal U_\varphi\in C^\infty(\mathscr N)$ determined by (we write $\ell[f] \equiv \Lie_{\ell}(f)$)
\begin{equation}\label{eq:dressingtime}
\ell\big[\ell[\mathcal U_\varphi]\big]=\mu\,\ell[\mathcal U_\varphi],\qquad \mathcal U_\varphi|_{\Cm}=0,\qquad \mathcal U_\varphi|_{\Cp}=1 .
\end{equation}
The \emph{dressing field} is the map $V=(\alpha_V,\xi_V):\K\to\Gs$,
\begin{equation}\label{eq:dressingfield}
\alpha_V(\varphi):=-\log\ell[\mathcal U_\varphi],\qquad
\xi_V(\varphi):=\frac{q\cdot\dd\,\mathcal U_\varphi}{\ell[\mathcal U_\varphi]}=\frac{\dd\,\mathcal U_\varphi}{\ell[\mathcal U_\varphi]}-k ,
\end{equation}
and the \emph{dressing map} is $\check V:\K\to\Kz$, $\check V(\varphi):=\varphi^{V(\varphi)}$. By \eqref{eq:shift-action}, explicitly,
\begin{equation}\label{eq:dressedfields}
\check V(\varphi)=\Big(h,\ \frac{\ell}{\ell[\mathcal U_\varphi]},\ \dd\,\mathcal U_\varphi,\ -\frac{\theta}{2\,\ell[\mathcal U_\varphi]},\ \pi+\big(\Theta+\tfrac12\theta\, q\big)\cdot\xi_V+q\cdot\dd\alpha_V\Big).
\end{equation}
\end{definition}

\begin{lemma}\label{lem:dressingmap}
\leavevmode
\begin{enumerate}[label=(\roman*)]
\item Equation \eqref{eq:dressingtime} has a unique solution, and $\ell[\mathcal U_\varphi]>0$. Explicitly, if $s$ is the parameter of $\ell$ along the generators with $s|_{\Cm}=0$, and $s|_{\Cp}=S$, then
\[
\mathcal U_\varphi=\frac{\int_0^{s}\exp\big(\int_0^{s'}\mu\,\dd s''\big)\dd s'}{\int_0^{S}\exp\big(\int_0^{s'}\mu\,\dd s''\big)\dd s'} .
\]
\item The dressing time is boost--shift invariant and diffeomorphism covariant: $\mathcal U_{\varphi^g}=\mathcal U_\varphi$ for all $g\in\Gs_{h(\varphi)}$, and $\mathcal U_{\psi^*\varphi}=\psi^*\mathcal U_\varphi$ for all $\psi\in\Diff_\parallel(\mathscr N)$.
\item $V(\varphi)\in\Gs_{h(\varphi)}$, and $V$ is the dressing field of Proposition~\ref{prop:gaugefixing}. In particular $V(\varphi^g)=g^{-1}\cdot V(\varphi)$, and $\check V$ is $\Gs$-invariant and takes values in $\Kz$.
\item $\check V\circ\iota_0=\mathrm{id}_{\Kz}$, i.e.\ $\check V$ is a retraction of $\K$ onto $\Kz$. Its fibres are exactly the $\Gs$-orbits, on which $\Gs$ acts simply transitively: $\check V(\varphi)=\check V(\varphi')$ if and only if $h(\varphi)=h(\varphi')$ and $\varphi'=\varphi^g$, and then $g=V(\varphi)\cdot V(\varphi')^{-1}$.
\end{enumerate}
\end{lemma}

\begin{proof}
(i) Along each generator, \eqref{eq:dressingtime} is a linear first-order equation for $\ell[\mathcal U]$, whence $\ell[\mathcal U]=C\exp(\int_0^s\mu)$ with $C$ constant along the generator. Integrating once more with $\mathcal U|_{\Cm}=0$, the condition $\mathcal U|_{\Cp}=1$ fixes $C$ uniquely, and $C>0$. Smoothness in the transverse directions follows from Assumption~\ref{ass:topology}.

(ii) Under a shift, $\ell$, $\kappa$ and $\theta$ are unchanged. Under a boost, $\ell\mapsto e^\beta\ell$ and $\mu\mapsto e^\beta(\mu+\ell[\beta])$ by Lemma~\ref{lem:transformations}, so that
\[
e^\beta\ell\big[e^\beta\ell[\mathcal U]\big]-e^\beta(\mu+\ell[\beta])\,e^\beta\ell[\mathcal U]=e^{2\beta}\big(\ell[\ell[\mathcal U]]-\mu\,\ell[\mathcal U]\big).
\]
Hence \eqref{eq:dressingtime} and its boundary conditions are invariant, and so is its unique solution. Diffeomorphism covariance follows from the naturality of \eqref{eq:dressingtime} and the fact that $\psi$ preserves $\Cm$ and $\Cp$.

(iii) $\iota_\ell\xi_V=\ell[\mathcal U]/\ell[\mathcal U]-1=0$, so $V(\varphi)\in\Gs_{h(\varphi)}$. Let $\varphi_1=\varphi^{V(\varphi)}$.

Then $\mu_1=e^{\alpha_V}(\mu+\ell[\alpha_V])=0$ by \eqref{eq:dressingtime}, and $k_1=e^{-\alpha_V}(k+\xi_V)=\dd\,\mathcal U$. Therefore $\int_{[\ell]}k_1=\mathcal U|_{\Cp}-\mathcal U|_{\Cm}=1$, $\iota^*_{\Cm}k_1=\dd(\mathcal U|_{\Cm})=0$ and $b_1=\Lie_{\ell_1}\dd\,\mathcal U=\dd\big(e^{\alpha_V}\ell[\mathcal U]\big)=0$. Thus $V(\varphi)$ satisfies \eqref{eq:def-alphaxi}, and it is the dressing field of Proposition~\ref{prop:gaugefixing} by uniqueness. The remaining claims follow from that proposition and Lemma~\ref{lem:K0}.

(iv) If $\hat\varphi\in\Kz$, then $\ell[\mathcal U]=1$ for the function $\mathcal U$ of \eqref{eq:K0}, and $\mu=0$, so $\mathcal U$ solves \eqref{eq:dressingtime}. Hence $V(\hat\varphi)=(0,\dd\,\mathcal U-k)=(0,0)$ and $\check V(\hat\varphi)=\hat\varphi$. If $\check V(\varphi)=\check V(\varphi')$, then $h(\varphi)=h(\varphi')$, since $\Gs$ preserves $h$, and $\varphi'=\big(\varphi^{V(\varphi)}\big)^{V(\varphi')^{-1}}=\varphi^{V(\varphi)\cdot V(\varphi')^{-1}}$. The converse is the $\Gs$-invariance of $\check V$. Finally, if $\varphi^{(\alpha,\xi)}=\varphi$, then $e^\alpha\ell=\ell$ and $e^{-\alpha}(k+\xi)=k$, so $(\alpha,\xi)=(0,0)$, and the action is free.
\end{proof}

\begin{remark}
By Lemma~\ref{lem:dressingmap}, the map $\pi_\Ps$ of Theorem~\ref{thm:KTspace} is
\[
\pi_\Ps(\varphi)=\Big(\check V(\varphi),\ -\log\ell[\mathcal U_\varphi]\big|_{\partial\mathscr N}\Big).
\]
The edge mode is thus the logarithm of the normalisation of $\ell$ relative to the dressing time at the corners: $\ell|_{\partial\mathscr N}=e^{-a}\,\hat\ell|_{\partial\mathscr N}$, where $\hat\ell=\ell/\ell[\mathcal U_\varphi]$ is the dressed generator, i.e.\ the one whose flow parameter is $\mathcal U_\varphi$, $\hat\ell[\mathcal U_\varphi]=1$. (In general it is not affinely parametrised, since $\hat\kappa=-\tfrac12\hat\theta$.)
\end{remark}

{
\begin{definition}
    For a Lie groupoid $G\rightrightarrows M$ with composition $\gamma'\circ\gamma$ defined when $s(\gamma')=t(\gamma)$, we denote by $1_m$ the unit at $m$. We take as its Lie algebroid $A\doteq\ker\dd s|_{M}$, with anchor $\dd t|_A$. For a section $\mathsf s$ of $A$, the right-invariant vector field $\tilde{\mathsf s}$ is
    \[
    \tilde{\mathsf s}(\gamma)\doteq\frac{\dd}{\dd\epsilon}\Big|_{\epsilon=0}\eta_\epsilon\circ\gamma ,
    \]
    where $\eta_\epsilon$ is any curve in $s^{-1}(t(\gamma))$ with $\eta_0=1_{t(\gamma)}$ and $\dot\eta_0=\mathsf s(t(\gamma))$. The bracket of $A$ is defined by $\widetilde{[\mathsf s_1,\mathsf s_2]}=[\tilde{\mathsf s}_1,\tilde{\mathsf s}_2]$. An action of $G$ on a map $J:E\to M$ is a map $(e,\gamma)\mapsto e\cdot\gamma$, defined when $J(e)=s(\gamma)$, such that $J(e\cdot\gamma)=t(\gamma)$, $e\cdot1_{J(e)}=e$ and $(e\cdot\gamma)\cdot\gamma'=e\cdot(\gamma'\circ\gamma)$. Its infinitesimal action is
    \[
    \rho_E(\mathsf s)(e)\doteq\frac{\dd}{\dd\epsilon}\Big|_{\epsilon=0}e\cdot\eta_\epsilon ,
    \]
    with $\eta_\epsilon$ as above in $s^{-1}(J(e))$. For $E=M$, $J=\mathrm{id}$ and $m\cdot\gamma=t(\gamma)$, $\rho_E$ is the anchor.
\end{definition}}

\begin{proposition}[Boost--shift groupoid and algebroid]\label{prop:actiongroupoid}
\leavevmode
\begin{enumerate}[label=(\roman*)]
\item The set
\[
\Gs\ltimes\K:=\{(\varphi,g)\in\K\times\Gs:\ g\in\Gs_{\mathrm{pr}(\varphi)}\},
\]
with source $s(\varphi,g)=\varphi$, target $t(\varphi,g)=\varphi^g$, composition $(\varphi^g,g')\circ(\varphi,g)=(\varphi,g\cdot g')$, units $(\varphi,e)$ and inverses $(\varphi,g)^{-1}=(\varphi^g,g^{-1})$, is a Lie groupoid over $\K$ (in the Fr\'echet sense): the action groupoid of the fibrewise action of the bundle of groups $\Gs\to\mathsf{Null}(\mathscr{N})$. Its isotropy groups are trivial, and $(s,t)$ identifies it with the submersion groupoid $\K\times_{\Kz}\K$ of the dressing map $\check V:\K\to\Kz$.
\item The corner-trivial part $\Gs_0\ltimes\K:=\{(\varphi,g)\in\Gs\ltimes\K:\ \alpha_g|_{\partial\mathscr N}=0\}$ is a Lie subgroupoid.\footnote{Since it is over the same base, it is a \emph{wide} subgroupoid.} It is identified with the submersion groupoid $\K\times_\Ps\K$ of $\pi_\Ps:\K\to\Ps$.
\item The Lie algebroid of $\Gs\ltimes\K$ is the vector bundle $\mathcal A:=\mathrm{pr}^*\gs_\bullet\to\K$, where $\gs_\bullet\to\mathsf{Null}(\mathscr N)$ is the bundle of Lie algebras with fibres $\gs_h$, with fibre $\mathcal A_\varphi=\gs_{\mathrm{pr}(\varphi)}$, whose sections are the field-dependent parameters. Its anchor and bracket are
\[
\rho_{\mathcal A}(\zeta)_\varphi:=\rho_\varphi\big(\zeta(\varphi)\big),\qquad
[\zeta_1,\zeta_2]_{\mathcal A}:=[\zeta_1,\zeta_2]_{\gs}+\LL_{\rho_{\mathcal A}(\zeta_1)}\zeta_2-\LL_{\rho_{\mathcal A}(\zeta_2)}\zeta_1 ,
\]
with $\rho_\varphi$ as in \eqref{eq:infinitesimal-action} and the first bracket taken pointwise. The bracket takes values in $\mathcal A$ because anchors are tangent to the fibres $\K_h$, on which $\gs_h$ is a fixed vector space. The anchor is injective.
\item The Lie algebroid of $\Gs_0\ltimes\K$ is the subalgebroid $\mathcal A_0:=\mathrm{pr}^*\gs_{\bullet,0}=\{\zeta\in\Gamma(\mathcal A):\ \alpha|_{\partial\mathscr N}=0\}$.
\end{enumerate}
\end{proposition}

\begin{proof}
{We use the following standard facts, with the conventions fixed above; see e.g.\ \cite{HigginsMackenzie1990,Mackenzie2005,CrainicFernandes2011}. Their proofs only use the chain rule and the fact that brackets of related vector fields are related. Hence they hold verbatim for the Fr\'echet groupoids considered here.
\begin{enumerate}[label=(\alph*)]
\item If a bundle of Lie groups $G\to M$ acts fibrewise on a submersion $J:E\to M$, the action groupoid $E\times_MG\rightrightarrows E$, with $s(e,g)=e$ and $t(e,g)=e\cdot g$, is a Lie groupoid.
\item If $q:E\to B$ is a surjective submersion, the submersion groupoid $E\times_BE\rightrightarrows E$ is a Lie groupoid. Here $s(e,e')=e$, $t(e,e')=e'$ and $(e',e'')\circ(e,e')=(e,e'')$. Its Lie algebroid is $\ker\dd q\subset TE$, with the inclusion as anchor and the bracket of vector fields: the right-invariant extension of a section $X$ is $(e,e')\mapsto(0,X(e'))$.
\item The Lie functor maps isomorphisms of Lie groupoids to isomorphisms of Lie algebroids. It maps wide Lie subgroupoids to wide Lie subalgebroids.
\end{enumerate}
Boosts and shifts preserve $h$, so that $\Gs_{\mathrm{pr}(\varphi^g)}=\Gs_{\mathrm{pr}(\varphi)}$. If $\hat\varphi\in\Kz$, then $\hat\varphi^{V(\hat\varphi)}=\check V(\hat\varphi)=\hat\varphi$ by Lemma~\ref{lem:dressingmap}(iv), so that $V(\hat\varphi)=e$ because the action is free. Together with $V(\varphi^g)=g^{-1}\cdot V(\varphi)$ (Lemma~\ref{lem:dressingmap}(iii)), this shows that the dressing field trivialises $\K$ over $\Kz$: the map
\begin{equation}\label{eq:dressing-trivialisation}
\K\to\Kz\times_{\mathsf{Null}(\mathscr N)}\Gs\doteq\{(\hat\varphi,g):\ g\in\Gs_{\mathrm{pr}(\hat\varphi)}\},\qquad \varphi\mapsto\big(\check V(\varphi),V(\varphi)\big),
\end{equation}
is a diffeomorphism, with inverse $(\hat\varphi,g)\mapsto\hat\varphi^{g^{-1}}$. In these coordinates, $\check V$ and $\pi_\Ps=(\check V,\alpha_V|_{\partial\mathscr N})$ read
\[
(\hat\varphi,(\alpha,\xi))\mapsto\hat\varphi,\qquad (\hat\varphi,(\alpha,\xi))\mapsto\big(\hat\varphi,\alpha|_{\partial\mathscr N}\big).
\]
Both are surjective submersions, because the restriction $C^\infty(\mathscr N)\to C^\infty(\partial\mathscr N)$ has a continuous linear right inverse, given by extension along a collar of $\partial\mathscr N$.

(i) By (a), applied to $\Gs\to\mathsf{Null}(\mathscr N)$ acting on $\mathrm{pr}:\K\to\mathsf{Null}(\mathscr N)$, $\Gs\ltimes\K$ is a Lie groupoid. Its composition is the one of the statement because the action is a right action. The isotropy group at $\varphi$ consists of the arrows $(\varphi,g)$ with $\varphi^g=\varphi$. It is trivial because the action is free (Proposition~\ref{prop:torsor}). As for every action groupoid, $(s,t)$ is a morphism of groupoids into the pair groupoid $\K\times\K$. By Lemma~\ref{lem:dressingmap}(iv), it is a bijection onto $\K\times_{\Kz}\K$, with smooth inverse $(\varphi,\varphi')\mapsto\big(\varphi,V(\varphi)\cdot V(\varphi')^{-1}\big)$. Since $\check V$ is a surjective submersion, $\K\times_{\Kz}\K$ is a Lie groupoid by (b), and $(s,t)$ is an isomorphism of Lie groupoids.

(ii) $\Gs_0\to\mathsf{Null}(\mathscr N)$ is a bundle of subgroups (Definition~\ref{def:Gshift}). Hence $\Gs_0\ltimes\K$ is the action groupoid of the restricted action, which is a wide Lie subgroupoid by (a). Let $\varphi'=\varphi^g$. Then $g=V(\varphi)\cdot V(\varphi')^{-1}$, and since boost components are additive, $\alpha_g=\alpha_V(\varphi)-\alpha_V(\varphi')$. Hence $g\in\Gs_0$ if and only if $\pi_\Ps(\varphi)=\pi_\Ps(\varphi')$. So $(s,t)$ restricts to an isomorphism of $\Gs_0\ltimes\K$ onto the submersion groupoid $\K\times_\Ps\K$, which is a Lie groupoid by (b) because $\pi_\Ps$ is a surjective submersion.

(iii) The $s$-fibre through $(\varphi,e)$ is $\{\varphi\}\times\Gs_{\mathrm{pr}(\varphi)}$, so $\mathcal A_\varphi=\gs_{\mathrm{pr}(\varphi)}$ and the sections of $\mathcal A$ are the field-dependent parameters. Since $t(\varphi,g)=\varphi^g$, the anchor is $\rho_{\mathcal A}$. By (i) and (c), $\dd(s,t)$ restricts at the units to an isomorphism of $\mathcal A$ onto the Lie algebroid $\ker\dd\check V$ of $\K\times_{\Kz}\K$ described in (b), and this restriction is $\zeta\mapsto(0,\rho_{\mathcal A}(\zeta))$. Therefore $\rho_{\mathcal A}:\mathcal A\to\ker\dd\check V$ is an isomorphism of vector bundles. In particular, the anchor is injective and $\ker\dd\check V_\varphi=\rho_\varphi(\gs_{\mathrm{pr}(\varphi)})$. Moreover, $[\zeta_1,\zeta_2]_{\mathcal A}$ is the unique section with $\rho_{\mathcal A}([\zeta_1,\zeta_2]_{\mathcal A})=[\rho_{\mathcal A}(\zeta_1),\rho_{\mathcal A}(\zeta_2)]$. Injectivity can also be read off from \eqref{eq:infinitesimal-action}: the variations of $\ell$ and $k$ along $\rho_\varphi(\alpha,\xi)$ are $\alpha\ell$ and $\xi-\alpha k$. To compute the bracket, note that every $\rho_{\mathcal A}(\zeta)$ is tangent to the fibres $\K_h$, on which the $\zeta_i$ take values in the fixed vector space $\gs_h$. Since $\rho_\varphi(w)$ is linear in $w$, the chain rule, which gives the analogue of $[f^iX_i,g^jX_j]=f^ig^j[X_i,X_j]+f^iX_i(g^j)X_j-g^jX_j(f^i)X_i$, together with $[\rho(w_1),\rho(w_2)]=\rho([w_1,w_2]_{\gs})$ for constant $w_i$, gives
\[
[\rho_{\mathcal A}(\zeta_1),\rho_{\mathcal A}(\zeta_2)]=\rho_{\mathcal A}\big([\zeta_1,\zeta_2]_{\gs}+\LL_{\rho_{\mathcal A}(\zeta_1)}\zeta_2-\LL_{\rho_{\mathcal A}(\zeta_2)}\zeta_1\big).
\]
This is the standard bracket of the action Lie algebroid \cite{HigginsMackenzie1990,CrainicFernandes2011}.

(iv) By (ii), (b) and (c), the Lie algebroid of $\Gs_0\ltimes\K$ is mapped by $\rho_{\mathcal A}$ onto the involutive subbundle $\ker\dd\pi_\Ps\subset\ker\dd\check V$. Its fibre at $\varphi$ is the tangent space at the unit of the $s$-fibre $\{\varphi\}\times\Gs_{\mathrm{pr}(\varphi),0}$, that is, $\gs_{\mathrm{pr}(\varphi),0}$. Hence it is $\mathcal A_0$, which is therefore a Lie subalgebroid. Closure under the bracket can also be checked directly: the boost component of $[\zeta_1,\zeta_2]_{\mathcal A}$ is $\LL_{\rho_{\mathcal A}(\zeta_1)}\alpha_2-\LL_{\rho_{\mathcal A}(\zeta_2)}\alpha_1$, which vanishes on $\partial\mathscr N$ when $\alpha_i(\varphi')|_{\partial\mathscr N}=0$ for all $\varphi'$.}
\end{proof}

\begin{proposition}[Total groupoid]\label{prop:totalgroupoid}
\leavevmode
\begin{enumerate}[label=(\roman*)]
\item The set
\[
\mathbb G:=\{(\varphi,\psi,g):\ \varphi\in\K,\ \psi\in\Diff_\parallel(\mathscr N),\ g\in\Gs_{\psi^*\mathrm{pr}(\varphi)}\},
\]
with $s(\varphi,\psi,g)=\varphi$, $t(\varphi,\psi,g)=(\psi^*\varphi)^g$, composition
\[
(\varphi',\psi',g')\circ(\varphi,\psi,g)=\big(\varphi,\ \psi\circ\psi',\ (\psi'^*g)\cdot g'\big),\qquad \varphi'=t(\varphi,\psi,g),
\]
units $(\varphi,\mathrm{id},e)$, and inverse of $\gamma=(\varphi,\psi,g)$ given by $\gamma^{-1}=\big(t(\gamma),\psi^{-1},(\psi^{-1})^*g^{-1}\big)$, is a Lie groupoid over $\K$. It is the action groupoid of the Lie groupoid $\Gs\rtimes\Diff_\parallel(\mathscr N)\rightrightarrows\mathsf{Null}(\mathscr{N})$, whose arrows are $(h,\psi,g)$ with $g\in\Gs_{\psi^*h}$, from $h$ to $\psi^*h$. It contains $\Gs\ltimes\K$ (for $\psi=\mathrm{id}$) and the action groupoid $\Diff_\parallel(\mathscr N)\ltimes\K$ (for $g=e$) as wide subgroupoids, and the \emph{corner-trivial} wide subgroupoid
\[
\mathbb G_0:=\{(\varphi,\psi,g)\in\mathbb G:\ \psi|_{\partial\mathscr N}=\mathrm{id},\ \alpha_g|_{\partial\mathscr N}=0\}.
\]
\item The Lie algebroid of $\mathbb G$ is $\mathcal A_{\mathrm{tot}}:=\mathcal A\oplus(\K\times\diff_\parallel(\mathscr N))$, whose sections are pairs $s=(\zeta,X)$ of field-dependent parameters. Its anchor is
\[
\rho(s)_\varphi:=\rho_\varphi\big(\zeta(\varphi)\big)+\Lie_{X(\varphi)}\varphi ,
\]
and its bracket is
\[
[s_1,s_2]:=\Big([\zeta_1,\zeta_2]_{\gs}-\Lie_{X_1}\zeta_2+\Lie_{X_2}\zeta_1+\LL_{\rho(s_1)}\zeta_2-\LL_{\rho(s_2)}\zeta_1,\ \ -[X_1,X_2]+\LL_{\rho(s_1)}X_2-\LL_{\rho(s_2)}X_1\Big),
\]
where $\Lie_X\zeta:=(\Lie_X\alpha,\Lie_X\xi)$. The terms $-\Lie_{X_1}\zeta_2+\LL_{\rho(s_1)}\zeta_2$ are not separately sections of $\mathcal A$, but their sum is. The Lie algebroid of $\mathbb G_0$ is the subalgebroid $\mathcal A_{\mathrm{tot},0}:=\mathcal A_0\oplus(\K\times\diff_0(\mathscr N))$.
\end{enumerate}
\end{proposition}

\begin{proof}
{We use the \emph{naturality} of boosts  and shifts. For $\psi\in\Diff_\parallel(\mathscr N)$ and $g,g'\in\Gs_{h(\varphi)}$,
\begin{equation}\label{eq:naturality}
\psi^*(\varphi^g)=(\psi^*\varphi)^{\psi^*g},\qquad \psi^*(g\cdot g')=(\psi^*g)\cdot(\psi^*g'),\qquad (\psi\circ\psi')^*=\psi'^*\circ\psi^* .
\end{equation}
The first two hold because \eqref{eq:shift-action} and the product of Definition~\ref{def:Gshift} are built from natural operations: products, exponentials, $\dd$, $\Lie_\ell$, and contractions with $\Theta$ and $q$. Differentiating the first in $g$ gives $\psi^*\rho_\varphi(c)=\rho_{\psi^*\varphi}(\psi^*c)$. Here $\psi^*$ on the left is the differential of the linear map $\varphi\mapsto\psi^*\varphi$.

(i) Let $\gamma=(\varphi,\psi,g)$ and $h=h(\varphi)$, so that $h(t(\gamma))=\psi^*h$. In the composite $\gamma'\circ\gamma$, both $\psi'^*g$ and $g'$ lie in $\Gs_{\psi'^*\psi^*h}=\Gs_{(\psi\circ\psi')^*h}$, so the composite is well defined. By \eqref{eq:naturality},
\[
t(\gamma'\circ\gamma)=\big((\psi'^*\psi^*\varphi)^{\psi'^*g}\big)^{g'}=\big(\psi'^*(\psi^*\varphi)^g\big)^{g'}=t(\gamma').
\]
Both ways of composing $\gamma''\circ\gamma'\circ\gamma$ give $\big(\varphi,\ \psi\circ\psi'\circ\psi'',\ ((\psi'\circ\psi'')^*g)\cdot(\psi''^*g')\cdot g''\big)$, by \eqref{eq:naturality}. The unit laws are immediate. For the inverse, $\gamma^{-1}\circ\gamma=\big(\varphi,\mathrm{id},(\psi^{-1})^*(g\cdot g^{-1})\big)=1_\varphi$ and $\gamma\circ\gamma^{-1}=\big(t(\gamma),\mathrm{id},g^{-1}\cdot g\big)=1_{t(\gamma)}$. The same computations, with $\varphi$ replaced by $h$, show that $\Gs\rtimes\Diff_\parallel(\mathscr N)$ is a groupoid. The map $\varphi\cdot(h,\psi,g)\doteq(\psi^*\varphi)^g$, for $h=\mathrm{pr}(\varphi)$, is an action of this groupoid on $\mathrm{pr}:\K\to\mathsf{Null}(\mathscr N)$, and $\mathbb G$ is its action groupoid. The subsets with $\psi=\mathrm{id}$ and with $g=e$ contain the units and are closed under composition and inverses, by the formulas above. The same holds for $\mathbb G_0$, because $\psi\circ\psi'$ and $\psi^{-1}$ are trivial on $\partial\mathscr N$ when $\psi,\psi'$ are, and because the boost components of $(\psi'^*g)\cdot g'$ and of $(\psi^{-1})^*g^{-1}$ are $\psi'^*\alpha_g+\alpha_{g'}$ and $-(\psi^{-1})^*\alpha_g$. As a manifold, $\mathbb G$ is the total space of the bundle over $\K\times\Diff_\parallel(\mathscr N)$ with fibres $\Gs_{\psi^*\mathrm{pr}(\varphi)}$, and $s$ is a submersion. We do not discuss the smoothness of the structure maps further.

(ii) Let $(\psi_\epsilon,g_\epsilon)$, $g_\epsilon=(\alpha_\epsilon,\xi_\epsilon)$, be a curve in the $s$-fibre through $1_\varphi$, with velocity $(X,(\alpha,\xi))$. Differentiating $\iota_{\psi_\epsilon^*\ell}\,\xi_\epsilon=0$ at $\epsilon=0$, where $\xi_0=0$, gives $\iota_\ell\xi=0$. Hence $(\mathcal A_{\mathrm{tot}})_\varphi=\gs_{\mathrm{pr}(\varphi)}\oplus\diff_\parallel(\mathscr N)$. Differentiating $t=(\psi_\epsilon^*\varphi)^{g_\epsilon}$ gives the anchor. The anchor is not injective, e.g.\ $\rho(0,X)=0$ if $X$ generates a symmetry of $\varphi$. To determine the bracket we therefore use the action of $\mathbb G$ on
\[
\mathcal E\doteq\K\times\Diff_\parallel(\mathscr N),\qquad J(\varphi,\chi)=\varphi,\qquad (\varphi,\chi)\cdot(\varphi,\psi,g)\doteq\big(t(\varphi,\psi,g),\ \chi\circ\psi\big).
\]
This is an action because $\gamma'\circ\gamma$ has diffeomorphism component $\psi\circ\psi'$. Its infinitesimal action is
\[
\rho_{\mathcal E}(\zeta,X)(\varphi,\chi)=\big(\rho(\zeta,X)_\varphi,\ T\chi\circ X(\varphi)\big).
\]
It is injective: the second component determines $X$, and then the first determines $\zeta$ by Proposition~\ref{prop:actiongroupoid}(iii). The infinitesimal action of a Lie groupoid action is a morphism of brackets \cite{HigginsMackenzie1990,Mackenzie2005}: $\rho_{\mathcal E}([\mathsf s_1,\mathsf s_2])=[\rho_{\mathcal E}(\mathsf s_1),\rho_{\mathcal E}(\mathsf s_2)]$. Since $\rho_{\mathcal E}$ is injective, it suffices to show that
$\rho_{\mathcal E}(B(\mathsf s_1,\mathsf s_2))=[\rho_{\mathcal E}(\mathsf s_1),\rho_{\mathcal E}(\mathsf s_2)]$, where $B(\mathsf s_1,\mathsf s_2)$ denotes the right-hand side of the claimed bracket. Both sides are bilinear and antisymmetric, so three cases suffice. For constant $Y\in\diff_\parallel(\mathscr N)$, let $G_Y\doteq\rho_{\mathcal E}(0,Y)$. This is the fundamental vector field of the right action $(\varphi,\chi)\cdot\psi=(\psi^*\varphi,\chi\circ\psi)$ of $\Diff_\parallel(\mathscr N)$ on $\mathcal E$, so $[G_{Y_1},G_{Y_2}]=G_{-[Y_1,Y_2]}$, as for $\rho(X)=\Lie_X$ on $\K$.
\begin{itemize}
\item $\mathsf s_i=(\zeta_i,0)$. Then $\rho_{\mathcal E}(\mathsf s_i)=(\rho_{\mathcal A}(\zeta_i),0)$, and the claim is Proposition~\ref{prop:actiongroupoid}(iii).
\item $\mathsf s_i=(0,X_i)$. Then $\rho_{\mathcal E}(\mathsf s_i)(\varphi,\chi)=G_{X_i(\varphi)}(\varphi,\chi)$. Since $G_Y$ is linear in $Y$, the chain rule, which gives the analogue of $[f^iX_i,g^jX_j]=f^ig^j[X_i,X_j]+f^iX_i(g^j)X_j-g^jX_j(f^i)X_i$, yields $[\rho_{\mathcal E}(\mathsf s_1),\rho_{\mathcal E}(\mathsf s_2)]=\rho_{\mathcal E}\big(0,-[X_1,X_2]+\LL_{\rho(\mathsf s_1)}X_2-\LL_{\rho(\mathsf s_2)}X_1\big)$. Here we used that $X_2$ only depends on $\varphi$, so that its derivative along $\rho_{\mathcal E}(\mathsf s_1)$ is $\LL_{\rho(\mathsf s_1)}X_2$.
\item $\mathsf s_1=(0,X)$, $\mathsf s_2=(\zeta,0)$. First let $X=Y$ be constant, with flow $\psi_\epsilon$, so that $G_Y$ has flow $\Phi_\epsilon(\varphi,\chi)=(\psi_\epsilon^*\varphi,\chi\circ\psi_\epsilon)$. By \eqref{eq:naturality}, $(\psi_\epsilon^{-1})^*\rho_{\psi_\epsilon^*\varphi}(c)=\rho_\varphi\big((\psi_\epsilon^{-1})^*c\big)$. Hence
\[
\big(\Phi_\epsilon^*\rho_{\mathcal E}(\mathsf s_2)\big)(\varphi,\chi)=\Big(\rho_\varphi\big((\psi_\epsilon^{-1})^*\zeta(\psi_\epsilon^*\varphi)\big),\ 0\Big),
\]
and differentiating at $\epsilon=0$,
\[
[G_Y,\rho_{\mathcal E}(\mathsf s_2)]=\rho_{\mathcal E}\big(\LL_{\rho(0,Y)}\zeta-\Lie_Y\zeta,\ 0\big).
\]
In particular, $\LL_{\rho(0,Y)}\zeta-\Lie_Y\zeta\in\gs_{\mathrm{pr}(\varphi)}$, being the derivative of a curve in $\gs_{\mathrm{pr}(\varphi)}$; this proves the claim on these terms in the statement. For field-dependent $X$, the chain rule, which gives the analogue of $[f^iX_i,Y]=f^i[X_i,Y]-Y(f^i)X_i$, yields
\[
[\rho_{\mathcal E}(\mathsf s_1),\rho_{\mathcal E}(\mathsf s_2)]=\rho_{\mathcal E}\big(\LL_{\rho(\mathsf s_1)}\zeta-\Lie_X\zeta,\ -\LL_{\rho(\mathsf s_2)}X\big)=\rho_{\mathcal E}\big(B(\mathsf s_1,\mathsf s_2)\big).
\]
\end{itemize}
Finally, the $s$-fibres of $\mathbb G_0$ consist of the arrows with $\psi|_{\partial\mathscr N}=\mathrm{id}$ and $\alpha_g|_{\partial\mathscr N}=0$, so their tangent spaces at the units are $\gs_{\mathrm{pr}(\varphi),0}\oplus\diff_0(\mathscr N)$. This is closed under $B$: the vector fields $-[X_1,X_2]+\LL_{\rho(\mathsf s_1)}X_2-\LL_{\rho(\mathsf s_2)}X_1$ vanish on $\partial\mathscr N$, and so does the boost component $X_2[\alpha_1]-X_1[\alpha_2]+\LL_{\rho(\mathsf s_1)}\alpha_2-\LL_{\rho(\mathsf s_2)}\alpha_1$.}
\end{proof}

We use the following notion of Hamiltonian Lie algebroid, which is the one of Blohmann and Weinstein \cite{BlohmannWeinstein}, written in our conventions.

\begin{definition}[Hamiltonian Lie algebroid]\label{def:hamalgebroid}
Let $(M,\Omega)$ be a presymplectic manifold and $A\to M$ a Lie algebroid with anchor $\rho_A$ and bracket $[\cdot,\cdot]_A$. A pair $(\nabla,\mu)$, where $\nabla$ is a linear connection on $A$ and $\mu\in\Gamma(A^*)$, {is said to be \emph{presymplectically anchored}: iff the $A^*$-valued $1$-form $\gamma_A$, $\langle\gamma_A,s\rangle\doteq\II_{\rho_A(s)}\Omega$, satisfies
\begin{equation}\tag{H0}\label{eq:H0}
\nabla\gamma_A=0,
\end{equation}
where $\nabla$ also denotes the exterior covariant derivative of $A^*$-valued forms induced by the dual connection.} A presymplectically anchored algebroid with connection $(A,\nabla)$ is \emph{Hamiltonian} iff, for all $s,s_1,s_2\in\Gamma(A)$,
\begin{align}
\II_{\rho_A(s)}\Omega&=\delta\langle\mu,s\rangle-\langle\mu,\nabla s\rangle, \tag{H1}\label{eq:H1}\\
\Omega\big(\rho_A(s_1),\rho_A(s_2)\big)&=-\langle\mu,[s_1,s_2]_A\rangle+\langle\mu,\nabla_{\rho_A(s_1)}s_2\rangle-\langle\mu,\nabla_{\rho_A(s_2)}s_1\rangle. \tag{H2}\label{eq:H2}
\end{align}

\end{definition}

For an action algebroid $M\times\mathfrak g$ with the trivial connection and constant sections, \eqref{eq:H0} is trivial, \eqref{eq:H1} is the momentum map condition, and if $\rho$ is an anti-homomorphism for $[\cdot,\cdot]$,  then $[\cdot,\cdot]_A=-[\cdot,\cdot]$ and \eqref{eq:H2} is the equivariance condition for a momentum map.

\begin{theorem}\label{thm:hamalgebroid}
Define a connection $\nabla$ on $\mathcal A_{\mathrm{tot}}$ and a section $\mu$ of its dual by
\[
\nabla_{\mathbb V}(\zeta,X):=\big(P\,\LL_{\mathbb V}\zeta,\ \LL_{\mathbb V}X\big),\qquad
\langle\mu_\varphi,(\alpha,\xi,X)\rangle:=\C[X]-\oint_{\partial\mathscr N}\iota_{X\cdot\Tc}\,\epN-\oint_{\partial\mathscr N}\epC\,\alpha ,
\]
where $P_\varphi(\alpha,\eta):=(\alpha,q\cdot\eta)$, with $(q\cdot\eta)_a=q_a{}^b\eta_b$, is the projection of $C^\infty(\mathscr N)\times\Omega^1(\mathscr N)$ onto $\gs_{\mathrm{pr}(\varphi)}$ along $\{0\}\times C^\infty(\mathscr N)k$, and all fields are evaluated at $\varphi$. Then $(\mathcal A_{\mathrm{tot}},\nabla,\mu)$ is a Hamiltonian Lie algebroid over $(\K,\Omega)$. Equivalently, $\langle\mu,(\zeta,X)\rangle=\langle J,X\rangle-\oint\epC\,\alpha$, with $J$ the momentum map of Proposition~\ref{prop:noether}.
\end{theorem}

\begin{proof}
For $c=(\alpha,\xi,X)\in(\mathcal A_{\mathrm{tot}})_\varphi$, write $\rho_\varphi(c)$ for the value of the anchor, and $\langle\mu,c\rangle$ for the function $\varphi'\mapsto\langle J,X\rangle(\varphi')-\oint\epC(\varphi')\,\alpha$ on $\K$, in which $c$ is held fixed. This makes sense because $\mu$ does not involve $\xi$. Denote by $\{c_1,c_2\}$ the pointwise part of the bracket, i.e.\ $\big([\zeta_1,\zeta_2]_{\gs}-\Lie_{X_1}\zeta_2+\Lie_{X_2}\zeta_1,\,-[X_1,X_2]\big)$. Since $\II_{\rho(s)}\Omega$ and $\Omega(\rho(s_1),\rho(s_2))$ at $\varphi$ only depend on the values of the sections at $\varphi$, it suffices to prove the two pointwise identities
\begin{equation}\label{eq:pointwise-ham}
\textrm{(a)}\ \ \II_{\rho_\varphi(c)}\Omega=\big(\delta\langle\mu,c\rangle\big)_\varphi,\qquad
\textrm{(b)}\ \ \Omega_\varphi\big(\rho_\varphi(c_1),\rho_\varphi(c_2)\big)=-\langle\mu_\varphi,\{c_1,c_2\}\rangle .
\end{equation}
Indeed, by linearity of $\mu$, $\delta\langle\mu,s\rangle=\delta\langle\mu,c\rangle|_{c=s(\varphi)}+\langle\mu,\LL s\rangle$, and $\langle\mu,\LL s\rangle=\langle\mu,\nabla s\rangle$ because $P$ does not affect the components $(\alpha,X)$, which are the only ones seen by $\mu$. Hence (a) implies \eqref{eq:H1}. Likewise, $[s_1,s_2]=\{s_1,s_2\}+\LL_{\rho(s_1)}s_2-\LL_{\rho(s_2)}s_1$, so (b) implies \eqref{eq:H2}.

\emph{(a)} Both sides are linear in $c$. For $c=(0,0,X)$, (a) is Proposition~\ref{prop:noether}. For $c=(\alpha,\xi,0)$, choose the field-dependent parameter $\zeta(\varphi'):=(\alpha,q_{\varphi'}\cdot\xi)$, which takes the value $c$ at $\varphi$ and has field-independent $\alpha$, and let $g_s:=s\,\zeta:\K\to\Gs$. Then $\check g_s$ is a family of maps with $\check g_0=\mathrm{id}$ and $\tfrac{\dd}{\dd s}\big|_{s=0}\check g_s=\rho_{\mathcal A}(\zeta)$. By Proposition~\ref{prop:dressing}, in which the shift parameter drops out even when field dependent, $\check g_s^*\vartheta=\vartheta-s\,\delta\int_{\mathscr N}\epN\,\ell[\alpha]$, whence $\LL_{\rho(\zeta)}\vartheta=-\delta\int\epN\ell[\alpha]$. Moreover $\II_{\rho(\zeta)}\vartheta=\int\epN\theta\alpha$ by \eqref{eq:null-vartheta-constrained} and \eqref{eq:infinitesimal-action}. By Cartan's formula and \eqref{eq:epsilon-identities},
\[
\II_{\rho(\zeta)}\Omega=-\delta\int_{\mathscr N}\epN\big(\ell[\alpha]+\theta\alpha\big)=-\delta\oint_{\partial\mathscr N}\epC\,\alpha=\delta\langle\mu,c\rangle ,
\]
and evaluating at $\varphi$ gives (a).

\emph{(b)} Both sides are bilinear and antisymmetric, so it suffices to consider three cases.
\begin{itemize}
\item $c_1=(0,0,X)$, $c_2=(0,0,Y)$. Then $\{c_1,c_2\}=(0,0,-[X,Y])$, and (b) is the equivariance of $J$ in Proposition~\ref{prop:noether}.
\item $c_i=(\alpha_i,\xi_i,0)$. By (a), $\Omega(\rho(c_1),\rho(c_2))=-\oint\big(\rho(c_2)\epC\big)\alpha_1=0$, since $\epC$ is invariant under boosts  and shifts (Lemma~\ref{lem:transformations}). On the other hand, the $\alpha$-component of $[\zeta_1,\zeta_2]_{\gs}$ vanishes, so $\langle\mu,\{c_1,c_2\}\rangle=0$.
\item $c_1=(0,0,X)$, $c_2=(\alpha,\xi,0)$. By Proposition~\ref{prop:noether},
\begin{align*}
\Omega(\rho(c_1),\rho(c_2))&=\rho(c_2)\langle J,X\rangle\\
&=\int_{\mathscr N}\rho(c_2)\big(\epN C_a\big)X^a-\oint_{\partial\mathscr N}\rho(c_2)\big(\iota_{X\cdot\Tc}\epN\big).
\end{align*}
The first term vanishes: the proof of $\X(\epN C_a)=0$ in Appendix~\ref{app:constraints} only uses the infinitesimal formulas \eqref{eq:infinitesimal-action}, and therefore holds for every boost--shift generator, not only for those in $\ker\Omega$. For the second term, $\rho(c_2)\epN=-\alpha\epN$ and $\rho(c_2)\Tc_a{}^b=\alpha\Tc_a{}^b+\pp_a\alpha\,\ell^b-\delta_a{}^b\ell[\alpha]$ by \eqref{eq:X(scrT)}, so that
\[
\rho(c_2)\big(\epN{}_{,b}\Tc_a{}^bX^a\big)=\epN{}_{,b}\big(X[\alpha]\,\ell^b-\ell[\alpha]\,X^b\big),
\]
whose pullback to $\partial\mathscr N$ is $X[\alpha]\,\epC$, because $X$ is tangent to $\partial\mathscr N$. On the other hand, $\{c_1,c_2\}=(-\Lie_X\alpha,-\Lie_X\xi,0)$. Hence
\[
\Omega(\rho(c_1),\rho(c_2))=-\oint_{\partial\mathscr N}\epC\,X[\alpha]=-\langle\mu,\{c_1,c_2\}\rangle .
\]
\end{itemize}
This proves \eqref{eq:pointwise-ham}, and hence \eqref{eq:H1} and \eqref{eq:H2}.

\emph{(H0)} By \eqref{eq:H1}, $\gamma_A=\nabla\mu$, so that $\nabla\gamma_A=\nabla^2\mu$, i.e.\ $\langle(\nabla\gamma_A)(\mathbb V,\mathbb W),s\rangle=-\langle\mu,R^\nabla(\mathbb V,\mathbb W)s\rangle$, with $R^\nabla$ the curvature of $\nabla$. The connection acts on the boost and diffeomorphism components of $s=(\alpha,\xi,X)$ by the trivial derivative $\LL$, since $P$ does not affect $\alpha$ and does not mix $\alpha$ with $\xi$. Hence $R^\nabla(\mathbb V,\mathbb W)s$ only has a shift component. Since $\mu$ does not depend on the shift component, $\nabla\gamma_A=0$. This proves the theorem.
\end{proof}

\begin{theorem}[Corner-trivial algebroid and reduction]\label{thm:cornertrivial}
\leavevmode
\begin{enumerate}[label=(\roman*)]
\item The corner-trivial boost--shift algebroid generates exactly the kernel of $\Omega$, i.e.\ $\rho_{\mathcal A}(\mathcal A_0)=\ker\Omega$ pointwise on $\K$, and $\mu$ vanishes identically on $\mathcal A_0$.
\item Let $\mathcal G=\Diff_\parallel(\mathscr N)\ltimes C^\infty(\partial\mathscr N)$ be the group of Section~\ref{sec:diffeosP}, with product $(\psi,c)\cdot(\psi',c')=(\psi\circ\psi',\psi'^*c+c')$. The map
\[
\Phi:\mathbb G\to\mathcal G,\qquad (\varphi,\psi,g)\mapsto\big(\psi,\ \alpha_g|_{\partial\mathscr N}\big),
\]
is a surjective morphism of groupoids onto the group $\mathcal G$, viewed as a groupoid over a point whose composition is the product of $\mathcal G$ in the opposite order (as appropriate for right actions), with kernel $\Gs_0\ltimes\K$. The action of $\mathbb G$ descends along $\pi_\Ps$ to the right action of $\mathcal G$ on $\Ps=\Kz\times C^\infty(\partial\mathscr N)$ given by
\[
(\hat\varphi,a)\cdot(\psi,c)=\big(\psi^*\hat\varphi,\ (\psi|_{\partial\mathscr N})^*a-c\big),
\]
in the sense that $\pi_\Ps(t(\gamma))=\pi_\Ps(s(\gamma))\cdot\Phi(\gamma)$ for all $\gamma\in\mathbb G$.
\item This action of the group $\mathcal G$ on $(\Ps,\Omega_\Ps)$ is Hamiltonian, with equivariant momentum map $J_\Ps$ of Theorem~\ref{thm:fluxmap}, and $\mu$ descends to it: for every $\varphi\in\K$ and $(\zeta,X)\in(\mathcal A_{\mathrm{tot}})_\varphi$,
\[
\langle\mu_\varphi,(\zeta,X)\rangle=\big\langle J_\Ps\big(\pi_\Ps(\varphi)\big),\big(X,\alpha|_{\partial\mathscr N}\big)\big\rangle .
\]
\end{enumerate}
In particular, the anchors of the corner-trivial sections span $\ker\dd\pi_\Ps$, and after presymplectic reduction the residual symmetry is an honest Hamiltonian group action.\footnote{For a section $(\zeta,X)$ of $\mathcal A_{\mathrm{tot}}$ one has, pointwise, $\dd\pi_\Ps\big(\rho(\zeta,X)_\varphi\big)=\rho_\Ps\big(X(\varphi),\alpha(\varphi)|_{\partial\mathscr N}\big)_{\pi_\Ps(\varphi)}$. Hence $\rho(\zeta,X)$ descends to a vector field on $\Ps$ if $(X,\alpha|_{\partial\mathscr N})$ is basic, i.e.\ constant along the fibres of $\pi_\Ps$, but not in general.}
\end{theorem}

\begin{proof}
(i) By Theorem~\ref{thm:kernel}, $\ker\Omega_\varphi=\rho_\varphi(\gs_{\mathrm{pr}(\varphi),0})$, which is $\rho_{\mathcal A}(\mathcal A_0)_\varphi$ by Proposition~\ref{prop:actiongroupoid}. If $\zeta\in\mathcal A_0$, then $\langle\mu,(\zeta,0)\rangle=-\oint\epC\,\alpha=0$ since $\alpha|_{\partial\mathscr N}=0$.

(ii) The boost component of the product of Definition~\ref{def:Gshift} is additive, so the boost component of $(\psi'^*g)\cdot g'$ is $\psi'^*\alpha_g+\alpha_{g'}$. Since $\psi'$ preserves $\partial\mathscr N$, restricting to $\partial\mathscr N$ gives $\Phi(\gamma'\circ\gamma)=\Phi(\gamma)\cdot\Phi(\gamma')$, and $\Phi$ is a morphism into $\mathcal G$. One checks directly that the product of $\mathcal G$ is associative, and that the formula above defines a right action of $\mathcal G$ on $\Ps$. The kernel of $\Phi$ consists of the arrows with $\psi=\mathrm{id}$ and $\alpha_g|_{\partial\mathscr N}=0$, i.e.\ of $\Gs_0\ltimes\K$. For the descent, let $\pi_\Ps(\varphi)=(\hat\varphi,a)$. By Proposition~\ref{prop:gaugefixing}, $V(\psi^*\varphi)=\psi^*V(\varphi)$, so that $\pi_\Ps(\psi^*\varphi)=(\psi^*\hat\varphi,\psi^*a)$. Moreover $V(\varphi^g)=g^{-1}\cdot V(\varphi)$, whose boost component is $\alpha_{V(\varphi)}-\alpha_g$, so that $\pi_\Ps(\varphi^g)=(\hat\varphi,a-\alpha_g|_{\partial\mathscr N})$. Combining, $\pi_\Ps\big((\psi^*\varphi)^g\big)=(\psi^*\hat\varphi,\psi^*a-\alpha_g|_{\partial\mathscr N})=(\hat\varphi,a)\cdot\Phi(\varphi,\psi,g)$.

(iii) The Hamiltonian property and the equivariance of $J_\Ps$ are Theorem~\ref{thm:fluxmap}. For the descent of $\mu$, recall that $\epC$ is invariant under boosts  and shifts, and that $H_X=\check V^*H_X-\oint\epC\,X[\alpha_V]$ exactly on $\K$, where $H_X=-\langle J,X\rangle$ (remark after Theorem~\ref{thm:fluxmap}). On $\Kz$ the cuts are $k$-horizontal, so that $\langle J,X\rangle=\C[X]-\oint\epC\,\pi_aX^a$ there. Hence
\[
\langle\mu_\varphi,(\zeta,X)\rangle=\C[X]-\oint_{\partial\mathscr N}\epC\big((\hat\pi_a-\pp_aa)X^a+\alpha\big),
\]
with $(\hat\varphi,a)=\pi_\Ps(\varphi)$, which is $\langle J_\Ps(\hat\varphi,a),(X,\alpha|_{\partial\mathscr N})\rangle$ by \eqref{eq:JP}. Finally, differentiating $\pi_\Ps(t(\gamma))=\pi_\Ps(s(\gamma))\cdot\Phi(\gamma)$ of (ii) along a curve in the $s$-fibre through $1_\varphi$ with velocity $(\zeta(\varphi),X(\varphi))$ gives the pointwise identity $\dd\pi_\Ps\big(\rho(\zeta,X)_\varphi\big)=\rho_\Ps\big(X(\varphi),\alpha(\varphi)|_{\partial\mathscr N}\big)_{\pi_\Ps(\varphi)}$. If $(X,\alpha|_{\partial\mathscr N})$ is field independent, or more generally basic, $\rho(\zeta,X)$ is therefore $\pi_\Ps$-related to a vector field on $\Ps$; for field-independent parameters this is the generator of $(X,\alpha|_{\partial\mathscr N})$. Together with $\Omega=\pi_\Ps^*\Omega_\Ps$ (Theorem~\ref{thm:KTspace}), this shows that \eqref{eq:H1}--\eqref{eq:H2} for $\mathcal A_{\mathrm{tot}}$ descend to the momentum map and equivariance conditions for $(\mathcal G,J_\Ps)$.
\end{proof}

\appendix

\section{Reference for definitions and formulas}
\label{app:reference}
In an adapted chart $y^a = (u,x^A)$ on $\mathscr{N}$ such that the level surfaces $u=\mathrm{const}$ form a foliation transverse to $\ell$, with $\ell(u)>0$, the kinematical variables admit the parametrisation
\begin{align}\label{eq:coords}
    \ell^a \pp_a = e^\alpha (\pp_u + U^A \pp_A),\qquad
    k_a\dd y^a  = e^{-\alpha}\dd u + V_A F^A,\qquad
    h_{ab} \dd y^a\otimes \dd y^b  = q_{AB} F^A\otimes F^B,
\end{align}
where $F^A \doteq  \dd x^A - U^A \dd u$, $\alpha, U^A, V_A$ are smooth functions and $q_{AB}$ is a positive-definite metric on the leaves $u=\mathrm{const}$. The coframe $\{k,F^A\}$ is dual to the frame $\{\ell,G_A\}$, $G_A \doteq  \partial_A - V_A\ell$. Then
\begin{gather}
    h^{ab}\pp_a\otimes\pp_b=q^{AB}G_A\otimes G_B,\qquad
    \Fk=\tfrac12\,\dd k(G_A,G_B)F^A\wedge F^B,\\
    \epC=\sqrt q\,F^1\wedge F^2,\qquad
    \epN = e^{-\alpha}\sqrt{q}\, \dd u\wedge\dd x^1\wedge\dd x^2.
\end{gather}
In particular, if $V_A = 0$, then $k = e^{-\alpha}\dd u$ and $k$ is flat. In a given coordinate system, the free data associated to a ruled Carrollian structure are
\[
(h_{ab},\ell^a,k_a) \leftrightsquigarrow (q_{AB}, U^A, V_A, \alpha).
\]

Greek indices refer to $\mathscr M$, lower-case Latin indices to
$\mathscr N$, and capital Latin indices to two-dimensional cuts.
\begin{align*}
\mathscr M,g_{\mu\nu}
  &\qquad\text{(ambient spacetime)},\\
\mathscr N,h_{ab},\quad h=\iota_{\mathscr N}^{*}g
  &\qquad\text{(null hypersurface)},\\
\mathscr p:\mathscr N\to\mathscr S
  &\qquad\text{(ruling)},\\
\mathscr C \subset \mathscr N,\quad
q=\iota_{\mathscr C}^{*}h
  &\qquad\text{(cut and cut metric)},\\
\partial\mathscr N=\mathscr C^-\sqcup\mathscr C^+,\quad \oint_{\partial\mathscr N}=\int_{\mathscr C^+}-\int_{\mathscr C^-}
  &\qquad\text{(corners, Stokes orientation)},\\
h_{ab}\ell^b=0
  &\qquad\text{(null generator $\ell^a$)},\\
k_a\ell^a=1
  &\qquad\text{(Ehresmann connection $k_a$)},\\
V\mathscr N=\operatorname{span}(\ell)
  =\ker(\dd\mathscr p)
  &\qquad\text{(vertical distribution)},\\
H^{(k)}\mathscr N=\ker k
  &\qquad\text{(horizontal distribution)},\\
\Omega_H^\bullet(\mathscr N)
  =\{\eta:\iota_\ell\eta=0\}
  &\qquad\text{(horizontal forms)},\\
\Omega_k^1(\mathscr N)=\operatorname{span}(k)
  &\qquad\text{(vertical one-forms)}.
\end{align*}

\begin{align*}
q_a{}^b=\delta_a{}^b-k_a\ell^b
  &\qquad\text{(horizontal projector)},\\
k_a\ell^b
  &\qquad\text{(vertical projector)},\\
h_{ab}h^{bc}=q_a{}^c,\quad h^{ab}k_b=0
  &\qquad\text{(horizontal inverse $h^{ab}$)},\\
h^{ab}=(h+k\otimes k)^{-1\,ab}-\ell^a\ell^b
  &\qquad\text{(explicit formula)}.
\end{align*}
\begin{equation*}
q_a{}^cq_c{}^b=q_a{}^b,
\qquad q_a{}^b\ell^a=0,
\qquad q_a{}^bk_b=0.
\end{equation*}

\begin{align*}
h_{ab}=\delta_{IJ}e_a^Ie_b^J
  &\qquad\text{(horizontal coframe $e^I$)},\\
h^{ab}=\delta^{IJ}e_I^ae_J^b
  &\qquad\text{(dual frame $e_I$)},\\
e_a^Ie_I^b=q_a{}^b,\quad e_I^ae_a^J=\delta_I{}^J
  &\qquad\text{(duality of frames)},\\
\epC=\tfrac12\epsilon_{IJ}e^I\wedge e^J
  &\qquad\text{(cut area form)},\\
\epN=k\wedge\epC=\mathrm{vol}(h+k\otimes k)
  &\qquad\text{(null volume form)}.
\end{align*}
\begin{equation*}
\iota_\ell\epN=\epC,
\qquad \Lie_\ell\epN=\theta\epN,
\qquad \Lie_\ell\epC=\theta\epC,
\qquad \dd(F\epC)=(\Lie_\ell F+\theta F)\epN.
\end{equation*}
Here $F$ is a spacetime scalar, possibly a field-space form.

\subsection*{Ehresmann curvature and null kinematics}

\begin{align*}
b_a=(\Lie_\ell k)_a
  &\qquad\text{(boost form)},\\
\Fk=\dd k+b\wedge k
  &\qquad\text{(Ehresmann curvature)},\\
(\Fk)_{ab}
  &=2q_a{}^cq_b{}^dD_{[c}k_{d]},\\
\Theta_{ab}=\tfrac12\Lie_\ell h_{ab}
  &\qquad\text{(deformation tensor)},\\
\theta=h^{ab}\Theta_{ab}
  &\qquad\text{(expansion)},\\
\sigma_{ab}=\Theta_{ab}-\tfrac12\theta h_{ab}
  &\qquad\text{(shear)}.
\end{align*}
\begin{equation*}
\iota_\ell b=0,
\quad \iota_\ell\Fk=0,
\quad \Theta_{ab}\ell^b=0,
\quad h^{ab}\sigma_{ab}=0,
\quad \Theta_a{}^b=\sigma_a{}^b+\tfrac12\theta q_a{}^b.
\end{equation*}
$\Fk=0$ makes $H^{(k)}\mathscr N$ integrable. If also $b=0$, then $\dd k=0$.

\subsection*{Rigged connection and extrinsic data}

\begin{align*}
\Pi^\mu{}_{\nu}
  =\delta^\mu{}_{\nu}-\lb^\mu\ell_\nu
  &\qquad\text{(rigging projector, $\lb^\mu\ell_\mu=1$)},\\
D_uv=\Pi(\nabla_uv)=\nabla_uv+\Theta(u,v)\lb
  &\qquad\text{(rigged connection)},\\
\omega_a=k_bD_a\ell^b
  &\qquad\text{(rotation one-form)},\\
\kappa=\ell^a\omega_a=k_b\nabla_\ell\ell^b
  &\qquad\text{(inaffinity)},\\
\pi_a=q_a{}^b\omega_b
  &\qquad\text{(H\'aj\'\i\v{c}ek form)},\\
\Xi_{ab}=2q_a{}^cq_b{}^dD_{(c}k_{d)}
  &\qquad\text{(symmetric rigging tensor)},\\
W^a{}_b=D_b\ell^a
  &\qquad\text{(shape operator)},\\
W=W^a{}_a=\theta+\kappa
  &\qquad\text{(shape-operator trace)},\\
\mu=\kappa+\tfrac12\theta
  &\qquad\text{(dressing-time combination)}.
\end{align*}
\begin{align*}
\omega_a&=\kappa k_a+\pi_a,
&\pi_a\ell^a&=0,\\
D_ah_{bc}&=-2\Theta_{a(b}k_{c)},
&D_a\epN&=-\omega_a\epN,\\
D_a\ell^b&=\Theta_{ac}h^{cb}+\omega_a\ell^b,
&D_a\ell^a&=\theta+\kappa,\\
D_\ell k_a&=b_a-\omega_a,
&q_a{}^bD_\ell k_b&=b_a-\pi_a,\\
\epN D_av^a&=\dd(\iota_v\epN)+\omega_av^a\epN,
&\Dc_a\beta^a&=\operatorname{div}_{\epN}\beta .
\end{align*}
\begin{equation*}
D_ak_b=\tfrac12(\Fk)_{ab}
  +\tfrac12\Xi_{ab}+k_ab_b
  -2k_{(a}\pi_{b)}-\kappa k_ak_b.
\end{equation*}

\subsection*{Boosts, shifts and horizontal derivatives}

\begin{equation*}
\varphi^{(\alpha,\xi)}=\big(h,\ e^\alpha\ell,\ e^{-\alpha}(k+\xi),\ e^\alpha(\kappa+{\Lie_\ell\alpha}),\ \pi+\Theta\cdot\xi-\kappa\xi+q\cdot\dd\alpha-\xi{\Lie_\ell\alpha}\big),\qquad \iota_\ell\xi=0 .
\end{equation*}
For pure boosts, $\alpha=\beta$, $\xi=0$:
\begin{align*}
q'_a{}^b&=q_a{}^b,
&\Theta'_{ab}&=e^\beta\Theta_{ab},\\
\theta'&=e^\beta\theta,
&\sigma'_{ab}&=e^\beta\sigma_{ab},\\
\omega'_a&=\omega_a+\pp_a\beta,
&b'_a&=b_a+q_a{}^b\pp_b\beta,\\
\kappa'&=e^\beta(\kappa+\Lie_\ell\beta),
&\pi'_a&=\pi_a+q_a{}^b\pp_b\beta,\\
\Fk'&=e^{-\beta}\Fk,
&\epN'&=e^{-\beta}\epN,\qquad \epC'=\epC .
\end{align*}
For a horizontal boost tensor $T$ of weight $s$,
\begin{equation*}
\Dc_aT
=\bigl(\text{horizontal projection of }D_aT\bigr)-s\,b_aT
\quad\text{(boost-covariant derivative)}.
\end{equation*}
In particular, for a horizontal vector $v^a$ of weight $s$,
$\Dc_av^b=q_a{}^cq_d{}^bD_cv^d-s\,b_av^b$.

\subsection*{Foliation-adapted coordinates $y^a=(u,x^A)$}

\begin{align*}
e^\alpha=\ell(u)>0
  &\qquad\text{(generator scale $\alpha$)},\\
U^A=e^{-\alpha}\ell(x^A)
  &\qquad\text{(generator shift $U^A$)},\\
F^A=\dd x^A-U^A\dd u
  &\qquad\text{(horizontal coframe)},\\
k=e^{-\alpha}\dd u+V_AF^A
  &\qquad\text{(connection components $V_A$)},\\
G_A=\pp_A-V_A\ell
  &\qquad\text{(horizontal frame)},\\
q_{AB}=h(G_A,G_B)
  &\qquad\text{(cut metric)},\\
q_{AB}=\delta_{IJ}E_A{}^IE_B{}^J
  &\qquad\text{(zweibein $E_A{}^I$)}.
\end{align*}
\begin{align*}
\ell&=e^\alpha(\pp_u+U^A\pp_A),
&e^I&=E_A{}^IF^A,\\
h&=q_{AB}F^A\otimes F^B,
&k(G_A)&=0,\\
h^{ab}\pp_a\otimes\pp_b
  &=q^{AB}G_A\otimes G_B,
&F^A(G_B)&=\delta^A_B,\\
\Fk&=\tfrac12\dd k(G_A,G_B)\,F^A\wedge F^B.
\end{align*}
\begin{align*}
\epC=\sqrt q\,F^1\wedge F^2
  &\qquad\text{(coordinate cut area form)},\\
\epN=e^{-\alpha}\sqrt q\,
  \dd u\wedge\dd x^1\wedge\dd x^2
  &\qquad\text{(coordinate null volume form)}.
\end{align*}

\subsection*{Constrained field-space variations}

\begin{align*}
A=k_a\delta\ell^a
  &\qquad\text{(vertical generator variation)},\\
\beta^a=q_b{}^a\delta\ell^b
  &\qquad\text{(horizontal generator variation)},\\
\rho_a=q_a{}^b\delta k_b
  &\qquad\text{(horizontal connection variation)},\\
\gamma_{ab}=q_a{}^cq_b{}^d\delta h_{cd}
  &\qquad\text{(horizontal metric variation)},\\
\gamma=h^{ab}\delta h_{ab}
  &\qquad\text{(trace)},\\
\ogamma_a{}^b=\gamma_a{}^b-\tfrac12\gamma q_a{}^b
  &\qquad\text{(trace-free part)}.
\end{align*}
\begin{equation*}
\beta_a=h_{ab}\beta^b, \quad \Dc_a\beta^a=D_a\beta^a-\pi_a\beta^a,
\qquad \rho^a=h^{ab}\rho_b,
\qquad \gamma_a{}^b=\gamma_{ac}h^{cb}.
\end{equation*}
\begin{align*}
\delta\ell^a&=A\ell^a+\beta^a,
&\delta k_a&=-Ak_a+\rho_a,\\
\delta h_{ab}&=\gamma_{ab}-2k_{(a}\beta_{b)},
&\delta q_a{}^b&=-\rho_a\ell^b-k_a\beta^b,\\
\delta h^{ab}&=-\gamma^{ab}-2\rho^{(a}\ell^{b)},
&\delta A&=\rho_a\wedge\beta^a,\\
\delta\gamma&=2\rho_a\wedge\beta^a,
&\delta\beta^a&=A\wedge\beta^a-\delta A\,\ell^a,\\
\delta\rho_a&=-A\wedge\rho_a+\delta A\,k_a .
\end{align*}
\begin{align*}
\delta\epN
  &=(\tfrac12\gamma-A)\epN,
&\delta\epC
  &=\tfrac12\gamma\epC+\iota_\beta\epN,\\
\delta\theta
  &=\tfrac12\Lie_\ell\gamma
    +A\theta+\Dc_a\beta^a, &
q_a{}^cq_b{}^d\delta\Theta_{cd}
&=\tfrac12\Lie_\ell\gamma_{ab}
 +A\Theta_{ab}+\Dc_{(a}\beta_{b)}.
\end{align*}
Writing $\beta^a \partial_a=\beta^AG_A$ and $\rho_a \dd y^a=\rho_AF^A$,
\begin{align*}
A&=\delta\alpha+e^\alpha V_A\delta U^A,
&\beta^A&=e^\alpha\delta U^A,\\
\rho_A&=\delta V_A+AV_A,
&\gamma_{AB}&=\delta q_{AB}+2\beta_{(A}V_{B)},\\
\delta F^A&=\beta^A(V_BF^B-k),
&\delta G_A&={-}V_A\beta^BG_B-\rho_A\ell .
\end{align*}

\subsection*{Stress components and vacuum constraints}

\begin{align*}
\tau_a=\pi_a-\theta k_a
  &\qquad\text{(Brown--York covector)},\\
\tau_a{}^b=\sigma_a{}^b
  -(\kappa+\tfrac12\theta)q_a{}^b
  &\qquad\text{(horizontal stress tensor)},\\
\tau^{ab}=h^{ac}\tau_c{}^b
  &\qquad\text{(raised tensor)},\\
\Tc_a{}^b
  =D_a\ell^b-\delta_a{}^bD_c\ell^c
  &\qquad\text{(null Brown--York tensor)}.
\end{align*}
\begin{equation*}
\Tc_a{}^b=\tau_a{}^b+\tau_a\ell^b=W^b{}_a-W\delta_a{}^b.
\end{equation*}
\begin{align*}
\Ray
 =\Lie_\ell\theta+\tfrac12\theta^2
   -\kappa\theta+\sigma_a{}^b\sigma_b{}^a
   &\qquad\text{(Raychaudhuri constraint)},\\
\D_a
 =q_a{}^b(\Lie_\ell+\theta)\pi_b
   -\theta b_a+q_a{}^cD_b\tau_c{}^b -\pi_b \tau_a{}^b
   &\qquad\text{(Damour constraint)},\\
C_a=D_b\Tc_a{}^b=-\Ray k_a+\D_a
   &\qquad\text{(constraint covector)}.
\end{align*}
\begin{align*}
\xi^a=f\ell^a+Y^a,\quad\delta\xi^a=0
  &\qquad\text{(smearing vector)},\\
f=k_a\xi^a
  &\qquad\text{(vertical smearing)},\\
Y^a=q_b{}^a\xi^b,\quad k_aY^a=0
  &\qquad\text{(horizontal smearing)},\\
\C[\xi]
 =\int_{\mathscr N}\epN \xi^aC_a=-\int_{\mathscr N}\epN f\Ray
  +\int_{\mathscr N}\epN Y^a\D_a
  &\qquad\text{(smeared constraint)},\\
\eta^a=q_b{}^a\delta Y^b
  &\qquad\text{(horizontal smearing variation)}.
\end{align*}
\begin{equation*}
\delta f=-fA+Y^a\rho_a,
\qquad \eta^a=-f\beta^a,
\qquad \delta Y^a=-\ell^aY^b\rho_b+\eta^a.
\end{equation*}

\subsection*{Additional corner geometry}

\begin{align*}
\tau_\mu=\nabla_\mu T
  &\qquad\text{(spacelike foliation covector)},\\
n_\mu=-(-g^{\alpha\beta}\tau_\alpha\tau_\beta)^{-1/2}
  \tau_\mu
  &\qquad\text{(spacelike unit normal)},\\
\tilde g_{\mu\nu}=g_{\mu\nu}+n_\mu n_\nu
  &\qquad\text{(spacelike induced metric)},\\
s^\mu s_\mu=1,\quad n^\mu s_\mu=0
  &\qquad\text{(corner normal $s_\mu$)},\\
q_{\mu\nu}=\tilde g_{\mu\nu}-s_\mu s_\nu
  &\qquad\text{(corner metric)},\\
\tilde K_{\mu\nu}
  =\tilde g_\mu{}^\alpha\tilde g_\nu{}^\beta
   \nabla_\alpha n_\beta
  &\qquad\text{(spacelike extrinsic curvature)},\\
\ell_\mu=-f\nabla_\mu\Phi,\quad f>0
  &\qquad\text{(null normal one-form)},\\
\lb^\mu\ell_\mu=1,\quad
  g_{\mu\nu}\lb^\mu\lb^\nu=0
  &\qquad\text{(null rigging)},\\
\lambda=\log(-\sqrt2\,n_\mu\ell^\mu)
  &\qquad\text{(corner rapidity)},\\
\lambda_\nu=\log\nu(\ell),\quad \ker\nu=T\partial\mathscr N
  &\qquad\text{(rapidity relative to a conormal $\nu$)}.
\end{align*}

\subsection*{Constrained variation of intrinsic and extrinsic Carrollian data}

{In this section we compute the variations of the constrained quantities defining a ruled Carrollian structure. We have\footnote{Note that $\delta h^{ab}\neq \pm h^{aa'}h^{bb'}\delta h_{a'b'}$.}
\begin{definition}\label{def:variations}
    \begin{align}
    \delta h^{ab} = - \gamma^{ab}- 2 \rho^{(a}\ell^{b)},\qquad
    \delta q_a{}^b  = -\rho_a \ell^b - k_a \beta^b,
\end{align}
where $\rho^a\doteq h^{ab}\rho_b$ and $\gamma^{ab}\doteq h^{aa'}h^{bb'}\gamma_{a'b'}$.  We also introduce
\begin{align}
    \gamma_a{}^b \doteq  \gamma_{ac}h^{cb} = \delta h_{ac}h^{cb}+k_a\beta^b,\qquad
    \gamma \doteq  \gamma_a{}^a = h^{ab}\delta h_{ab},\qquad
    \ogamma_a{}^b \doteq  \gamma_a{}^b - \frac12 \gamma\, q_a{}^b .
\end{align}
\end{definition}

\begin{lemma}\label{lem:variations}
The variations of the integration measures are
\begin{align}\label{eq:deltaeps}
     \delta \varepsilon_\mathscr{N} =  \left(\frac\gamma2-A\right)\varepsilon_\mathscr{N}
     \quad\text{and}\quad
     \delta\varepsilon_\mathscr{C} = \frac12 \gamma \varepsilon_\mathscr{C} + \iota_\beta \varepsilon_\mathscr{N}.
\end{align}
The second variations of the basis $1$-forms are
\begin{align}
    \delta A  = \rho_a \wedge \beta^a,\quad
    \delta \gamma  = 2\delta A,\quad
    \delta \beta^a  =  A\wedge \beta^a - \delta A\, \ell^a, \quad
    \delta \rho_a  = - A \wedge \rho_a + \delta A\, k_a .
\end{align}
In particular, $A$, $\beta$, $\rho$ and $\gamma$ are neither closed nor exact.
\end{lemma}
\begin{proof}
First, $\delta \varepsilon_\mathscr{N} = \delta k \wedge \varepsilon_\mathscr{C} + k \wedge \epsilon_{IJ}\delta e^I \wedge e^J = - A\varepsilon_\mathscr{N} + k \wedge \epsilon_{IJ}(q_a{}^b\delta e^I_b ) \wedge e^J$, where $q_a{}^b\delta e^I_b = e_a^K e_K^b \delta e^I_b =  - e_a^K  e^I_b \delta e_K^b$. Then $\delta \varepsilon_\mathscr{N} = - A\varepsilon_\mathscr{N} - (e^I_b \delta e_I^b)\varepsilon_\mathscr{N} = - A\varepsilon_\mathscr{N} + (e_I^b \delta e^I_b) \varepsilon_\mathscr{N}$ and $\gamma = h^{ab}\delta h_{ab} = 2 e_I^b \delta e^I_b$. The second formula follows from $\epC=\iota_\ell\epN$.

Moreover, to find the variations of the basis of field-space one forms we observe
\begin{align*}
\delta A &=\delta k_a\wedge\delta\ell^a=(-Ak_a+\rho_a)\wedge(A\ell^a+\beta^a)=\rho_a\wedge\beta^a, \\
\delta\gamma &=\delta h^{ab}\wedge\delta h_{ab}=(-\gamma^{ab}-2\rho^{(a}\ell^{b)})\wedge(\gamma_{ab}-2k_{(a}\beta_{b)})=2\rho_a\wedge\beta^a,
\end{align*}
using $\gamma^{ab}\wedge\gamma_{ab}=0$. The other formulas are analogous.
\end{proof}

We will also need the variation of the deformation tensor, which follows from $2\delta\Theta=\Lie_{\delta\ell}h+\Lie_\ell\delta h$:
\begin{equation}\label{eq:deltaTheta}
q_a{}^cq_b{}^d\delta\Theta_{cd}=\tfrac12\Lie_\ell\gamma_{ab}+A\,\Theta_{ab}+\Dc_{(a}\beta_{b)},\qquad
\delta\theta=\tfrac12\Lie_\ell\gamma+A\,\theta+\Dc_a\beta^a .
\end{equation}
Here $\beta^a$ has boost weight $1$ and, using Equation \eqref{Dlk} and Equation \eqref{eq:divergence-identity},
\begin{equation}\label{eq:scrDbeta}
\Dc_a\beta^a = D_a\beta^a-\pi_a\beta^a = \operatorname{div}_{\epN}\beta,
\qquad\text{where}\quad \dd(\iota_\beta\epN)=:(\operatorname{div}_{\epN}\beta)\,\epN.
\end{equation}
Thus $\Dc_a\beta^a$, as well as $\Dc_{(a}\beta_{b)}=\tfrac12(\Lie_\beta h)^{\mathrm{hor}}_{ab}-b_{(a}\beta_{b)}$, is intrinsic: it depends neither on $\kappa,\pi$ nor on $\Xi$.

In the coordinates Equation \eqref{eq:coords} (Appendix \ref{app:reference}), writing $\beta^a \partial_a=\beta^AG_A$ and $\rho_a \dd y^a=\rho_AF^A$,
\begin{subequations}\label{eq:beta-rho-A-coords}
\begin{gather}
A  = \delta \alpha + e^\alpha V_A \delta U^A ,\qquad
\beta^A =  e^\alpha \delta U^A ,\qquad
\rho_A = \delta V_A + A V_A,\qquad
\gamma_{AB} = \delta q_{AB} + 2\beta_{(A}V_{B)},\\
\delta F^A = \beta^A ( V_B F^B - k), \qquad \delta G_A = -V_A \beta^B G_B - \rho_A \ell .
\end{gather}
\end{subequations}

This means that if one could fix e.g.\ $V_A=0$, a number of things would simplify considerably: $\rho=0$, $A = \delta \alpha$, $\beta^A = e^\alpha \delta U^A$, and also $\Fk=0$, $k = e^{-\alpha} \dd u$. In Section~\ref{sec:presymplectic} we show that the freedom to choose $V_A$, and in particular to choose it equal to zero, is a consequence of presymplectic reduction. This parallels the freedom to fix the shift vector in the canonical analysis of GR on a spacelike hypersurface (ADM). The corresponding freedom of fixing the lapse is paralleled by the freedom of fixing $\alpha$; however, contrary to the ADM case, the freedom to fix $\alpha$ is restricted at the corners.}

\section{Proof of Proposition \ref{prop:dressing}}\label{app:dressing}

Let $g=(\alpha,\xi)$ be field dependent and write $\varphi'=\varphi^{g(\varphi)}$. We compute the integrand of $(\check g^*\vartheta)(\X)=\vartheta_{\varphi'}(\dd\check g(\X))$ in the form Equation \eqref{eq:null-vartheta-constrained}, written as $\epN[\tfrac12\sigma^{ab}\delta h_{ab}-\tfrac12\mu\,h^{ab}\delta h_{ab}-\pi_a\beta^a+\theta A]$. Primes denote quantities at $\varphi'$ evaluated on the pulled-back variation; note that $\delta h'_{ab}=\delta h_{ab}$, since $h$ is invariant. By Lemma~\ref{lem:transformations}:
\begin{itemize}
    \item $\sigma'^{ab}\delta h_{ab}=e^\alpha\big(\sigma^{ab}\delta h_{ab}+2\sigma_{ab}\xi^a\beta^b\big)$, using $h'^{ab}=h^{ab}-2\xi^{(a}\ell^{b)}+|\xi|^2\ell^a\ell^b$ and $\ell^a\delta h_{ab}=-\beta_b$;
    \item $\gamma'\doteq h'^{ab}\delta h_{ab}=\gamma+2\xi_a\beta^a$, and $\mu'=e^\alpha(\mu+{\Lie_\ell\alpha})$;
    \item $\delta\ell'=e^\alpha\big((\delta\alpha+A)\ell+\beta\big)$, whence $A'=\delta\alpha+A+\xi_a\beta^a$ and $\beta'=e^\alpha(\beta-(\xi_a\beta^a)\ell)$;
    \item $\pi'_a\beta'^a=e^\alpha\big(\pi_a\beta^a+\Theta_{ab}\xi^a\beta^b-\kappa\,\xi_a\beta^a+\beta[\alpha]-\xi_a\beta^a\,{\Lie_\ell\alpha}\big)$, and $\theta'=e^\alpha\theta$, $\epN'=e^{-\alpha}\epN$.
\end{itemize}
Collecting, the terms in $\xi_a\beta^a$ and $\Theta_{ab}\xi^a\beta^b$ cancel: $\sigma_{ab}\xi^a\beta^b-\Theta_{ab}\xi^a\beta^b=-\tfrac12\theta\,\xi\cdot\beta$, and $(-\mu+\kappa+\theta-\tfrac12\theta)\xi\cdot\beta=0$; the terms $\pm{\Lie_\ell\alpha}\,\xi\cdot\beta$ cancel as well. We are left with
\[
\vartheta_{\varphi'}(\dd\check g\,\cdot)=\vartheta+\int_{\mathscr N}\epN\Big(-\tfrac12{\Lie_\ell\alpha}\gamma-\beta[\alpha]+\theta\,\delta\alpha\Big).
\]
By Equation \eqref{eq:deltaeps}, $\tfrac12\gamma\epN=\delta\epN+A\epN$, and $A{\Lie_\ell\alpha}+\beta[\alpha]=\delta\ell^a\pp_a\alpha$. Thus the integrand equals
\[
-{\Lie_\ell\alpha}\delta\epN-\epN\delta\ell^a\pp_a\alpha+\theta\delta\alpha\,\epN
=-\delta\big(\epN{\Lie_\ell\alpha}\big)+\epN\big(\ell[\delta\alpha]+\theta\delta\alpha\big)
=-\delta\big(\epN{\Lie_\ell\alpha}\big)+\dd(\epC\delta\alpha),
\]
by Equation \eqref{eq:epsilon-identities}. Integrating gives Equation \eqref{eq:theta-dressing}. The shift parameter $\xi$ has dropped out entirely, even when it is field dependent.

\section{Proof of Theorem~\texorpdfstring{\ref{thm:kernel}}{the kernel theorem}}\label{app:kernel}

The proof has three parts. We first decompose $\Omega$ into terms of definite horizontal tensor type (Proposition~\ref{prop:Omega}). We then integrate by parts the term containing $A$, which isolates the corner contribution to $\Omega$ (Lemma~\ref{lem:Omega0II}). Finally, we analyse $\II_\X\Omega=0$ by isolating the coefficients of the independent field variations.

\begin{proposition}\label{prop:Omega}
The presymplectic form decomposes as $\Omega=\Omega^{[2]}+\Omega^{[1]}+\Omega^{[0,\mathrm I]}+\Omega^{[0,\mathrm{II}]}$, where
\begin{align}
    \Omega^{[2]} & = \frac14\int_\mathscr{N} \varepsilon_\mathscr{N}  \left(\mathcal{L}_\ell \ogamma_{a}{}^b  + \gamma \sigma_a{}^b + 2(\Dc_a\beta^b)^{TF} \right) \wedge \ogamma_b{}^a\\
    \Omega^{[1]} & = - \int_\mathscr{N} \varepsilon_\mathscr{N} \left(  \delta\pi_a +\frac12 \gamma\pi_a  -\Theta_a{}^b \rho_b +\kappa \rho_a
    \right)\wedge\beta^a \\
    \Omega^{[0,\text{I}]} & =  -\frac18\int_\mathscr{N} \varepsilon_\mathscr{N} \left(4\delta\kappa+ \mathcal{L}_\ell \gamma  + 2\Dc_a\beta^a\right) \wedge \gamma\\
    \Omega^{[0,\text{II}]} & = \frac12 \int_\mathscr{N} \varepsilon_\mathscr{N} \left(-\kappa\gamma + \mathcal{L}_\ell \gamma +  \gamma \theta + 2\Dc_a\beta^a\right)  \wedge A. \label{Omega0II}
\end{align}
Here $(\Dc_a\beta^b)^{TF}$ denotes the trace-free part, and $\Theta_a{}^b\doteq \Theta_{ac}h^{cb}$. The decomposition holds at the level of the integrands.
\end{proposition}

The decomposition is clearly not unique: we have organised the terms according to their horizontal tensor type --- or equivalently, their spin under local frame rotations on the cuts --- which is convenient for the computation of the kernel.

\begin{proof}
Since $\tau_a{}^b$ is horizontal,
\begin{align}
    \tau^{ab}\delta h_{ab}
    = \tau_a{}^b \gamma_b{}^a
    = \Theta_a{}^b \gamma_b{}^a - (\kappa + \theta) \gamma
    = \Theta_{ab}\gamma^{ab} - (\kappa + \theta)\gamma.
\end{align}
Denote by $\hat H$ the projection of a covariant $2$-tensor onto its horizontal part, $\hat H(T)_{ab}=q_a{}^cq_b{}^dT_{cd}$. From $2\delta\Theta_{ab}=\Lie_{\delta\ell}h_{ab}+\Lie_\ell\delta h_{ab}$, Equation \eqref{eq:Dh} and Equation \eqref{ThetaintoDl},
\begin{align}
    \hat H(2\delta \Theta_{ab})
    & = \hat H\big(
        \delta \ell^c D_ch_{ab}
        + 2 h_{c(a}D_{b)}\delta \ell^c
        + \mathcal{L}_\ell \gamma_{ab}
        - 2 \mathcal{L}_\ell(k_{(a} \beta_{b)})
    \big)\notag\\
    &= \hat H\big(
        \mathcal{L}_\ell \gamma_{ab}
        + 2A \Theta_{ab}
        + 2h_{c(a}D_{b)}\beta^c
        - 2 \beta_{(a} \mathcal{L}_\ell k_{b)}
    \big),
\end{align}
which proves Equation \eqref{eq:deltaTheta}. Using the second variation $\delta(\gamma_a{}^b) = \gamma_a{}^c\wedge \gamma_c{}^{b} - \beta_a \wedge \rho^b + \rho_a \wedge \beta^b  + \gamma_a{}^c\wedge \rho_c \ell^b - k_a \beta^c \wedge\gamma_c{}^{b}$, one finds $\hat H(\delta \gamma^{ab}) = 2\rho^{(a}\wedge\beta^{b)}$. Whence
\begin{align}
    \delta(\Theta_{ab}\gamma^{ab})
    & = \frac12\big(
        \mathcal{L}_\ell \gamma_a{}^b
        - (\mathcal{L}_\ell h^{bb'}) \gamma_{ab'}
        + 2A \Theta_a{}^b
        + 2(D_a-\mathcal{L}_\ell k_a)\beta^b
    \big)\wedge \gamma_b{}^a
    + 2\Theta_{ab} \rho^{(a}\wedge \beta^{b)}
    \notag\\
    & = \frac12\big(
        \mathcal{L}_\ell \gamma_a{}^b
        + 2A \Theta_a{}^b
        + 2\Dc_a\beta^b
    \big)\wedge \gamma_b{}^a
    + 2\Theta_{ab} \rho^{(a}\wedge \beta^{b)},
\end{align}
where we used the definition of $\Dc$ and that $(\mathcal{L}_\ell h^{bb'}) \gamma_{ab'}\wedge \gamma_b{}^a$ vanishes by symmetry, $\gamma_{a(b'}\wedge\gamma_{b)}{}^a \equiv 0$. Decomposing into trace and trace-free parts,
\begin{align}
    \delta(\Theta_{ab}\gamma^{ab})
    & = \frac12\big(
        \mathcal{L}_\ell \ogamma_a{}^b
        + 2A \sigma_a{}^b
        + 2(\Dc_a\beta^b)^{TF}
    \big)\wedge \ogamma_b{}^a
    \notag\\
    &\quad+ \frac14\big(
        \mathcal{L}_\ell \gamma
        + 2 A \theta
        + 2 \Dc_a\beta^a
    \big)\wedge \gamma
    + 2\Theta_{ab} \rho^{(a}\wedge \beta^{b)} .
\end{align}
The second term is $\frac{1}{2}\delta\theta\wedge \gamma$, since
\begin{align}
    \delta\theta
     = \delta(h^{ab}\Theta_{ab})
     = \frac12 h^{ab}\hat H(2\delta\Theta_{ab})
    - \gamma^{ab}\Theta_{ab}
     = \frac12\big(
        \mathcal{L}_\ell \gamma
        + 2A \theta
        + 2\Dc_a\beta^a
    \big),
\end{align}
where we used $h^{ab}\Lie_\ell\gamma_{ab}=\Lie_\ell\gamma+2\gamma^{ab}\Theta_{ab}$. Putting everything together,
\begin{align}
    \delta\big(\Theta_{ab}\gamma^{ab} - (\kappa+\theta)\gamma\big)
    & = \frac12\big(
        \mathcal{L}_\ell \ogamma_a{}^b
        + 2A \sigma_a{}^b
        + 2(\Dc_a\beta^b)^{TF}
    \big)\wedge \ogamma_b{}^a
    \notag\\
    &\quad
    - \Big(\delta\kappa +\frac12 \delta \theta\Big)\wedge \gamma
    + 2 \Theta_a{}^b \rho_b\wedge \beta^a
    - 2 (\kappa+\theta)\rho_a\wedge \beta^a .
\end{align}
Next, since $\tau_a\delta\ell^a=\pi_a\beta^a-\theta A$,
\begin{align}
    \delta\big(\tau_a\delta \ell^a\big)
     = (\delta\pi_a + A\pi_a - \theta\rho_a)\wedge\beta^a
    + A \wedge \delta\theta .
\end{align}
Finally, using Equation \eqref{eq:deltaeps},
\begin{align}
    \frac{\delta\big(\epN(\tfrac12\tau^{ab}\delta h_{ab}-\tau_a\delta\ell^a)\big)}{\varepsilon_\mathscr{N}}
    &=
    \frac12
    \delta\Bigl(
        \Theta_{ab}\gamma^{ab}
        -(\kappa+\theta)\gamma
    \Bigr)
    -\delta\big(\tau_a\delta\ell^a\big)
    \notag\\
    &\quad+\Bigl(\frac12\gamma-A\Bigr)
    \wedge
    \Bigl(
        \frac12\sigma_a{}^b\ogamma_b{}^a
        -\frac12\mu\gamma
        -\pi_a\beta^a
        +\theta A
    \Bigr)
    \notag\\[0.6em]
    &=
    \frac14
    \Bigl(
        \mathcal{L}_\ell\ogamma_a{}^b
        +\gamma\sigma_a{}^b
        +2(\Dc_a\beta^b)^{TF}
    \Bigr)
    \wedge\ogamma_b{}^a
    \notag\\
    &\quad-\Bigl(
        \delta\pi_a
        +\frac12\gamma\pi_a
        -\Theta_a{}^b\rho_b
        +\kappa\rho_a
    \Bigr)
    \wedge\beta^a
    \notag\\
    &\quad
    +\frac12
    \Bigl(
        -\delta\kappa+(\kappa-\theta)A
    \Bigr)
    \wedge\gamma
    +\frac12
    \Bigl(
        \mathcal{L}_\ell\gamma
        +2\Dc_a\beta^a
    \Bigr)
    \wedge
    \Bigl(
        A-\frac14\gamma
    \Bigr).
\end{align}
Regrouping, $\tfrac12(-\delta\kappa+(\kappa-\theta)A)\wedge\gamma+\tfrac12(\Lie_\ell\gamma+2\Dc_a\beta^a)\wedge(A-\tfrac14\gamma)$ equals the integrand of $\Omega^{[0,\mathrm I]}+\Omega^{[0,\mathrm{II}]}$, which proves Proposition~\ref{prop:Omega}.
\end{proof}


\begin{lemma}\label{lem:Omega0II}
Integrating by parts, $\Omega^{[0,\mathrm{II}]}$ can be rewritten as the sum of a bulk term and a corner term,
\begin{align}
    \Omega^{[0,\text{II}]} &= \frac12 \int_\mathscr{N} \varepsilon_\mathscr{N}  \bigg( \left(\mathcal{L}_\ell + \kappa\right) A \wedge \gamma + 2\,\pp_aA \wedge \beta^a \bigg) + \oint_{\partial\mathscr{N}} \delta\varepsilon_\mathscr{C}\wedge A .
    \label{eq:Omega0II-bis}
\end{align}
\end{lemma}
\begin{proof}
By Equation \eqref{eq:epsilon-identities}, $\varepsilon_\mathscr{N} ( \mathcal{L}_\ell \gamma \wedge A) = \dd(\varepsilon_\mathscr{C}\gamma\wedge A ) - \varepsilon_\mathscr{N}(\gamma\wedge \mathcal{L}_\ell A + \theta \gamma \wedge A)$, while by Equation \eqref{eq:scrDbeta} and Equation \eqref{eq:divergence-identity}, and since $\beta^a\omega_a=\beta^a\pi_a$,
\[
\varepsilon_\mathscr{N}\Dc_a \beta^a\wedge  A = \dd(\iota_\beta\varepsilon_{\mathscr{N}}\wedge A ) - \varepsilon_\mathscr{N}\beta^a \wedge \pp_aA,
\]
where we used $\dd A\wedge\iota_\beta\epN=\epN\,\beta^a\wedge\pp_aA$. The expression has the correct boost weight: $A$ and $\pp_aA$ have weight zero, while the weights of $\epN$ and $\beta^a$ cancel. Substituting in Equation \eqref{Omega0II} gives the bulk terms of Equation \eqref{eq:Omega0II-bis} and the corner term $\tfrac12\oint(\epC\gamma+2\iota_\beta\epN)\wedge A=\oint\delta\epC\wedge A$ by Equation \eqref{eq:deltaeps}.
\end{proof}

We are now ready to prove Theorem~\ref{thm:kernel}.

\begin{proof}[Proof of Theorem~\ref{thm:kernel}]
By Corollary~\ref{cor:boostcharge} and Equation \eqref{eq:infinitesimal-action}, vectors of the form $\boldsymbol{\rho}(\alpha,\xi)$ with $\alpha|_{\partial\mathscr N}=0$ satisfy Equation \eqref{kernel conditions} and are in the kernel. Conversely, let $\X\in\ker\Omega_\varphi$. We use the decomposition of Proposition~\ref{prop:Omega}, with $\Omega^{[0,\mathrm{II}]}$ in the form of Lemma~\ref{lem:Omega0II}, and analyse $\II_\X\Omega=0$ by isolating the coefficients of independent field variations. The variations of $(h,\ell,k,\kappa,\pi)$ are parametrised by $(A,\beta^a,\rho_a,\gamma_{ab},\delta\kappa,q_a{}^b\delta\pi_b)$, which are independent and unconstrained, both in the bulk and at $\partial\mathscr N$ (note that $\ell^a\delta\pi_a=-\pi_a\beta^a$ is not independent). We first consider variations supported in the interior of $\mathscr N$, and then general ones.

\emph{Step 1.} Since $\kappa$ is extrinsic, $\delta\kappa$ is an independent variation, and it only appears in $\Omega^{[0,\mathrm I]}$, through $-\tfrac12\int\epN\delta\kappa\wedge\gamma$. Its coefficient in $\II_\X\Omega$ is $\tfrac12\epN\gamma(\X)$, whence $\gamma(\X)=0$.

\emph{Step 2.} Similarly, $q\cdot\delta\pi$ only appears in $\Omega^{[1]}$, through $-\int\epN\delta\pi_a\wedge\beta^a$, whence $\beta^a(\X)=0$. It follows that $\delta\epC(\X)=0$ by Equation \eqref{eq:deltaeps}.

\emph{Step 3.} The trace-free variation $\ogamma$ only appears in $\Omega^{[2]}$. Using Steps 1--2,
\[
\II_\X\Omega^{[2]}=\tfrac14\int_{\mathscr N}\epN\Big(\Lie_\ell\ogamma_a{}^b(\X)\,\ogamma_b{}^a-\big(\Lie_\ell\ogamma_a{}^b+\gamma\sigma_a{}^b+2(\Dc_a\beta^b)^{TF}\big)\ogamma_b{}^a(\X)\Big).
\]
Integrating by parts with Equation \eqref{eq:epsilon-identities} the term $\Lie_\ell\ogamma_a{}^b\,\ogamma_b{}^a(\X)$, the coefficient of $\ogamma_b{}^a$ is $\tfrac14\epN(2\Lie_\ell+\theta)\ogamma_a{}^b(\X)$ in the bulk and $-\tfrac14\epC\,\ogamma_a{}^b(\X)$ at $\partial\mathscr N$. Therefore
\[
\left(\mathcal{L}_\ell +\tfrac12\theta\right)\ogamma_a{}^b(\X)  = 0 \ \text{in }\mathscr{N},\qquad
\ogamma_a{}^b(\X) = 0 \ \text{at }\pp\mathscr{N}.
\]
By Assumption~\ref{ass:topology} every null generator meets $\partial\mathscr N$, and the transport equation implies $\ogamma(\X)=0$ along every generator. Together with Step 1, $\gamma_{ab}(\X)=0$, and therefore $\X(h_{ab})=\gamma_{ab}(\X)-2k_{(a}\beta_{b)}(\X)=0$.

\emph{Step 4.} The coefficient of $\beta^a$ receives contributions from $\Omega^{[1]}$ and from the term $\int\epN\pp_aA\wedge\beta^a$ of Equation \eqref{eq:Omega0II-bis}; all other contributions are proportional to $\gamma(\X)$, $\ogamma(\X)$ or $\beta(\X)$, which vanish. This gives
\[
-\big(\X(\pi_a)-\Theta_a{}^b\rho_b(\X)+\kappa\rho_a(\X)\big)+\pp_a\big(A(\X)\big)=0\quad\text{on horizontal vectors},
\]
i.e.\ the second line of Equation \eqref{kernel conditions}. Since $\ell^a\X(\pi_a)=-\pi_a\X(\ell^a)=-A(\X)\pi_a\ell^a=0$, this determines $\X(\pi)=q\cdot\X(\pi)$ completely.

\emph{Step 5.} The coefficient of $\gamma$ receives contributions from $\Omega^{[0,\mathrm I]}$ and from the term $\tfrac12\int\epN(\Lie_\ell+\kappa)A\wedge\gamma$ of Equation \eqref{eq:Omega0II-bis}, all others being proportional to vanishing quantities. This gives $\tfrac12\big(-\X(\kappa)+(\Lie_\ell+\kappa)A(\X)\big)=0$.

\emph{Step 6.} The coefficients of $A$ and $\rho_a$ are proportional to $\gamma(\X)$, $\beta(\X)$, and vanish. Finally, after Steps 1--5, the only surviving corner contribution comes from the corner term of Equation \eqref{eq:Omega0II-bis}: $\II_\X\oint\delta\epC\wedge A=-\oint A(\X)\,\delta\epC$. Since $\delta\epC|_{\partial\mathscr N}$ is arbitrary (e.g.\ through $\gamma|_{\partial\mathscr N}$), $A(\X)|_{\partial\mathscr N}=0$.

Hence $\X$ satisfies Equation \eqref{kernel conditions}, and comparing with Equation \eqref{eq:infinitesimal-action}, $\X$ is the infinitesimal action of the element $\big(A(\X),\rho_a(\X)\big)$ of $\gs_0$. Conversely, the conditions Equation \eqref{kernel conditions} set every bulk and corner coefficient of $\II_\X\Omega$ to zero.
\end{proof}

\section{Variation of the constraints along the kernel}\label{app:constraints}

In this appendix we prove Proposition~\ref{prop:constraints-kernel}. Let $\X\in\ker\Omega$, and write $A\equiv A(\X)$, $\rho_a\equiv\rho_a(\X)$. By Theorem~\ref{thm:kernel}, $\X(h_{ab})=0$, $\X(\ell^a)=A\ell^a$, $\X(k_a)=-Ak_a+\rho_a$, $\X(\kappa)=(\Lie_\ell+\kappa)A$ and $\X(\pi_a)=(\Theta_a{}^b-\kappa q_a{}^b)\rho_b+q_a{}^b\pp_bA$. Hence
\begin{align*}
    \X(\Theta_{ab}) &=\frac12 \Lie_{A\ell}h_{ab} =  A\, \Theta_{ab}, &
    \X(h^{ab}) &= -2\rho_c h^{c(a}\ell^{b)} ,\\
    \X(\theta) &= A\,\theta, &
    \X(\sigma_a{}^b) &= A\,\sigma_a{}^b - \ell^b\sigma_a{}^c \rho_c,\\
    \X(b_a) &= q_a{}^b \pp_b A + (\Lie_\ell \rho)_a, &
    \X(\omega_a)&=\pp_aA+\Theta_a{}^b\rho_b,\\
    \X(\tau_a{}^b) &= A\, \tau_a{}^b -\tau_a{}^c\rho_c\ell^b - \Lie_\ell A\; q_a{}^b, &
    \X(\tau_a) &= \tau_a{}^b\rho_b +q_a{}^b\pp_bA ,
\end{align*}
and therefore
\begin{equation}\label{eq:X(scrT)}
    \X(\Tc_a{}^b) = A\,\Tc_a{}^b +\pp_aA\,\ell^b -\delta_a{}^b\,\Lie_\ell A .
\end{equation}
This is the infinitesimal version of the transformation of $\Tc$ in Lemma~\ref{lem:transformations}; it is independent of $\rho$, i.e.\ $\Tc$ is shift invariant.

\parhead{Raychaudhuri.} Directly from Equation \eqref{raychaudhuri},
\[
\X(\Ray)=A\Lie_\ell\theta+\Lie_\ell(A\theta)+A\theta^2-(\Lie_\ell+\kappa)A\,\theta-\kappa A\theta+2\sigma_a{}^b(A\sigma_b{}^a-\ell^a\sigma_b{}^c\rho_c)=2A\,\Ray .
\]

\parhead{Variation of the connection.} The rigged connection depends on the extrinsic data $(\kappa,\pi,\Xi)$. The kernel prescribes the variations of $\kappa$ and $\pi$ but not of $\Xi$; nevertheless, the components of $K^a{}_{bc}\doteq \X(\Gamma^a{}_{bc})$ that we need are determined. Indeed $[\X,D_a]T=K\cdot T$ for any tensor $T$, with $K^a{}_{bc}=K^a{}_{cb}$ by torsion-freeness. From $\X(D_ah_{bc})=\X(-2\Theta_{a(b}k_{c)})$ and $\X(h)=0$ one finds $K^d{}_{a(b}h_{c)d}=\Theta_{a(b}\rho_{c)}$, whose unique solution symmetric in the lower indices is $h_{cd}K^d{}_{ab}=\Theta_{ab}\rho_c$, i.e.
\begin{equation}
q_d{}^cK^d{}_{ab}=\Theta_{ab}\,\rho^c .
\end{equation}
From $\X(D_a\ell^b)=D_a(A\ell^b)+K^b{}_{ac}\ell^c$ and, independently, $\X(D_a\ell^b)=\X(\Theta_{ac}h^{cb}+\omega_a\ell^b)=AD_a\ell^b+\pp_aA\,\ell^b$ (using the formulas above), one finds
\begin{equation}
K^b{}_{ac}\ell^c=0 .
\end{equation}

\parhead{Damour.} We have $\X(D_b\Tc_a{}^b)=D_b\X(\Tc_a{}^b)+K^b{}_{bd}\Tc_a{}^d-K^d{}_{ba}\Tc_d{}^b$. By Equation \eqref{eq:X(scrT)} and torsion-freeness, $(D_bD_aA)\ell^b=D_a\Lie_\ell A-(D_a\ell^b)\pp_bA$, so that
\[
D_b\X(\Tc_a{}^b)=A\,D_b\Tc_a{}^b+\pp_bA\big(D_a\ell^b-\delta_a{}^bD_c\ell^c\big)-(D_a\ell^b)\pp_bA+\pp_aA\,D_b\ell^b=A\,D_b\Tc_a{}^b .
\]
Next, $K^b{}_{bd}=(q_c{}^b+k_c\ell^b)K^c{}_{bd}=\Theta_{bd}\rho^b$, and, since $\tau_d\ell^bK^d{}_{ba}=0$ and $\tau_d{}^b=q_d{}^c\tau_c{}^b$,
\[
K^b{}_{bd}\Tc_a{}^d-K^d{}_{ba}\Tc_d{}^b=\rho^c\big(\Theta_{cd}\tau_a{}^d-\Theta_{ab}\tau_c{}^b\big)=0,
\]
because $\Theta_{cd}\tau_a{}^d=\sigma_{cd}\sigma_a{}^d+(\tfrac12\theta-\mu)\sigma_{ac}-\tfrac12\theta\mu h_{ac}$ is symmetric in $(a,c)$. Thus $\X(C_a)=A\,C_a$, and since $\X(\epN)=-A\epN$, $\X(\epN C_a)=0$. Finally, $\X(\D_a)=\X(q_a{}^c)C_c+q_a{}^c\X(C_c)=-\rho_a\ell^cC_c+A\,\D_a=\rho_a\Ray+A\,\D_a$.

\section{Diffeomorphism generator and Noether charge}\label{app:dif-gen}

We compute $H_X\doteq \II_{\rho(X)}\vartheta$ for a field-independent vector field $X$ on $\mathscr N$, with $\rho(X)h_{ab}=X^cD_ch_{ab}+2h_{c(a}D_{b)}X^c$ and $\rho(X)\ell^a=X^bD_b\ell^a-\ell^bD_bX^a$. The terms containing derivatives of $X$ are
\[
\tau^{ab}h_{cb}D_aX^c+\tau_a\ell^bD_bX^a=(\tau_c{}^a+\tau_c\ell^a)D_aX^c=\Tc_c{}^aD_aX^c,
\]
where we used $\tau^{ab}h_{cb}=\tau_c{}^a$ (which follows from the symmetry of $\tau_{ab}\doteq \tau_a{}^ch_{cb}$). By Equation \eqref{eq:divergence-identity},
\[
\epN\,\Tc_c{}^aD_aX^c=\dd\big(\iota_{X\cdot\Tc}\epN\big)+\epN\big(\omega_a\Tc_c{}^aX^c-X^cD_a\Tc_c{}^a\big),\qquad (X\cdot\Tc)^a\doteq X^c\Tc_c{}^a .
\]
The remaining terms are $X^c\big(\tfrac12\tau^{ab}D_ch_{ab}-\tau_aD_c\ell^a\big)$. The first vanishes by Equation \eqref{eq:Dh} and $\tau^{ab}k_b=0$; for the second, by Equation \eqref{divell}, $-\tau_aD_c\ell^a=-\Theta_c{}^a\pi_a+\theta\omega_c$. Altogether, the non-derivative terms multiplying $X^c$ are
\[
\omega_a\Tc_c{}^a-\Theta_c{}^a\pi_a+\theta\omega_c
=\pi_a\tau_c{}^a+\kappa\tau_c-\Theta_c{}^a\pi_a+\theta\kappa k_c+\theta\pi_c
=\pi_c\big(-\mu-\tfrac12\theta+\kappa+\theta\big)=0 .
\]
Therefore
\begin{equation}\label{eq:noether-final}
H_X=\II_{\rho(X)}\vartheta=\oint_{\partial\mathscr N}\iota_{X\cdot\Tc}\,\epN-\int_{\mathscr N}\epN\,X^cD_a\Tc_c{}^a
=\oint_{\partial\mathscr N}\iota_{X\cdot\Tc}\,\epN-\C[X].
\end{equation}
Thus the bulk generator is given by the pullback of the Einstein equations, while the corner charge is the flux of the null Brown--York tensor through the corner. In terms of the shape operator, $\Tc_c{}^a=W^a{}_c-W\delta_c{}^a$, which resembles the ADM momentum, the extrinsic curvature being a particular case of a shape operator.

\begingroup
\sloppy
\printbibliography
\endgroup

\end{document}